\documentclass[11pt,a4paper]{amsart}

\pdfoutput=1

\usepackage[authoryear,round]{natbib}
\usepackage{fullpage}
\usepackage{graphicx}
\usepackage{caption}
\usepackage{amsmath,amsthm,amssymb,amsfonts}
\usepackage{booktabs}
\usepackage{enumitem}
\usepackage{url}
\usepackage{float}
\usepackage{multirow}
\usepackage{array}
\usepackage{xcolor}
\usepackage{tikz}
\usepackage{adjustbox,etoolbox}
\usepackage[colorlinks=true,linkcolor=blue,citecolor=blue,urlcolor=blue]{hyperref}

\newcommand{\bfzero} {\boldsymbol{0}}

\newcommand{\E}{\mathbb{E}}

\newcommand{\Cov}{\operatorname{Cov}}

\newcommand{\normal}{\mathsf{N}}

\newcommand{\Var}{\operatorname{Var}}
\newcommand{\ind}{\mathbf 1}
\newcommand{\calE}{\mathcal E}

\newcommand{\TabularAdjustBegin}{\begin{adjustbox}{max width=\linewidth}}
\newcommand{\TabularAdjustEnd}{\end{adjustbox}}
\BeforeBeginEnvironment{tabular}{\TabularAdjustBegin}
\AfterEndEnvironment{tabular}{\TabularAdjustEnd}
\newtheorem{theorem}{Theorem}[section]
\newtheorem{lemma}[theorem]{Lemma}
\newtheorem{proposition}[theorem]{Proposition}
\newtheorem{assumption}{Assumption}[section]
\newtheorem{corollary}{Corollary}[section]
\theoremstyle{definition}

\newtheorem{remark}[theorem]{Remark}
\theoremstyle{plain}

\begin{document}

\title[Polygon--Network Activity Spaces]{Polygon--Network Activity Spaces: Estimating Time Use and Daily Activity Patterns from GPS Data}\thanks{CONTACT A. Dobra. Email: adobra@uw.edu}

\author{Haoyang Wu, Yen-Chi Chen and Adrian Dobra}
\address{Department of Statistics, University of Washington, Seattle, WA, USA}

\begin{abstract}
Where people spend their time is shaped by the places and roads around them, yet many existing GPS-based estimators of activity spaces ignore this structure or count records instead of time. We develop a statistical framework for polygon--network activity spaces, which report the proportions of a person's time spent in the polygons and road segments of a GIS map. The framework provides a time-weighted estimator for irregularly sampled records and a finite-sample error bound that separates the effects of GPS location error, sampling gaps, and day-to-day variability. It also provides a method for identifying recurring daily activity patterns, based on a measure of how different two days are: the amount of dwell time that must be added or removed to turn one day's ordered sequence of places and routes into the other's. This measure distinguishes days that differ only in the order of visits. In simulations, time weighting reduces error by an order of magnitude under irregular sampling, and the estimated activity spaces recover travel corridors between anchor locations that kernel density and grid-based activity spaces capture only in part. GPS data from one study participant illustrate the framework.

\end{abstract}

\maketitle

\date{\today}

\tableofcontents

\section{Introduction} 

This article is concerned with the statistical estimation of human activity spaces, defined as spatial domains in which individuals are directly exposed to contacts and interactions during routine daily activities \citep{entwisle2007putting,golledge-stimson-1997}. Activity spaces provide a quantitative representation of individual spatial behavior by characterizing lived experience through empirically observed location choices \citep{golledge-1999}. People spend most of their time in a small number of anchor locations and a small part of it moving between them along habitual travel corridors. A summary of an activity space should recover both the anchor locations and the travel corridors that connect them, without spreading over areas that are never visited. The polygon--network activity spaces developed in this article are designed to meet this requirement.

The requirement follows from how people use space. Consistent with time-geographic theory, human mobility is structured rather than random \citep{hagerstrand-1970}. Heterogeneity in preferences, needs, knowledge, and mobility constraints leads individuals to allocate a disproportionate share of their visits to one or more anchor locations that function as primary origins and destinations. Such anchor locations may have material or symbolic importance and commonly include the home, workplace, a child’s school, frequently visited markets and grocery stores, leisure and entertainment venues, and transportation hubs such as airports. The probability of visiting any given location generally decreases with increasing distance from these anchor locations and is further conditioned by the location’s position relative to the habitual travel corridors. Consequently, the geometry, internal structure, and spatial extent of an individual’s activity space are jointly determined by the configuration of anchor locations and the routes connecting them \citep{schonfelder-axhausen-2003}.

Time-use surveys quantify this structure. In the National Human Activity Pattern Survey, respondents in the United States spent 87\% of their time indoors, about two thirds of the day at home, and less than 6\% in a vehicle \citep{klepeis2001nhaps}. The corresponding Canadian survey reports 89\% and 5\% \citep{matz2014chaps2}, and the time spent traveling is close to 1.1 hours per day across countries and decades \citep{schafer2000future}. Studies of mobile phone records give the same picture. Individuals return repeatedly to a few highly frequented locations \citep{gonzalez2008understanding}, their movements are highly regular \citep{song2010limits}, and the home and the workplace can be identified as anchor locations from positioning data \citep{ahas2010using}.

Recent advances in global positioning system (GPS)–enabled wearable and mobile devices (e.g., smartphones) have spurred research on quantifying environmental exposures across populations \citep{RN143,RN144,RN146,RN149,RN145,zenk2011activity,RN147,wiehe2013adolescent,entwisle2007putting}. \citet{mazimpaka2016trajectory} review over 100 studies across 20 disciplines using time-stamped, person-level GPS data. These data help characterize the spatiotemporal contexts of daily activities and their links to socioeconomic outcomes, crime victimization, and physical and mental health. Improved tracking and analytics now enable fine-grained inference on mobility patterns \citep{wang_urban_2018}. Some studies show that activity spaces often extend beyond residential neighborhoods and that interacted-with neighborhoods may differ from where people live \citep{jones_redefining_2014}. Such extra-residential travel to schools, workplaces, and recreation creates inter-neighborhood connectivity and interaction \citep{phillips_social_2021}. Relating these exposures to the built environment requires a summary that states in which mapped places, and on which roads, a person's time is spent.

Current GPS-based activity-space estimators each leave out part of what a built-environment summary of time use requires. Early methods delineated activity spaces using ellipsoidal regions between anchor locations \citep{sherman2005suite, newsome1998urban} or the convex hull of the observed locations of an individual \citep{buliung2006urban, fan2008urban}. These regions do not report how time is distributed within them. Kernel density estimation (KDE) in a two-dimensional Cartesian framework \citep{schonfelder-axhausen-2003,schonfelder-axhausen-2004} and density ranking \citep[e.g.,][]{chen2020measuring} provide estimators with statistical guarantees, with an inferred extent that is sensitive to the bandwidth. Grid-based estimators \citep{Adrianpaper} measure time in raster cells and have a separate sensitivity to cell size and to the modifiable areal unit problem \citep{maup-2008}. None of these estimators reports time in the places and road segments that a GIS map records.

Network-based approaches follow the view of \citet{golledge-1999} that representations of activity spaces should reflect the actual structure of the network. Shortest-path spanning trees \citep{schonfelder-axhausen-2003,schonfelder-axhausen-2004} match the observed locations with the road network, connect the origin-destination pair of each trip by the shortest route, and identify anchor locations and commonly used road segments by visitation and traversal frequencies. They model only road networks, miss time at anchor locations and off-network activities, and their statistical properties are largely untested. Map-matching methods \citep{newson2009hidden,lou2009map-matching} recover the route traveled on a road network but do not summarize time use. Linear-network point-pattern methods \citep[e.g.,][]{NKDEBook,baddeley-et-2021} treat GPS locations as point-process realizations and estimate intensity via KDE. The number of GPS locations recorded on a road segment depends on the sampling behavior of the device as well as on the time spent there. Applied to GPS records without time weights, these methods reflect sampling behavior as well as time allocation.

\begin{figure}[htbp]
	\centering
    \includegraphics[width=\linewidth]{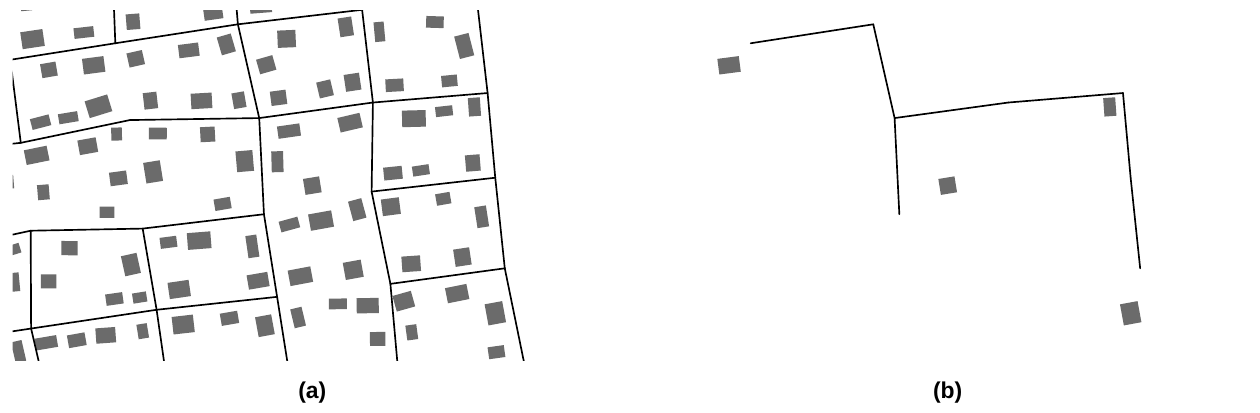}
	\caption{Illustration of the polygon--network representation (a) and a corresponding activity space (b), drawn on a synthetic map.}
	\label{fig:map}
\end{figure}

We propose an integrated framework for estimating activity spaces that models mobility as a probabilistic distribution of time across two built-environment entities: spatial polygons and road networks. This representation aligns with the time-geographic perspective of \citet{hagerstrand-1970}, which views mobility as the configuration of activity locations (polygons) and the routes (networks) connecting them. The framework is motivated by evidence that mobility is shaped by features of the built-environment rather than an undifferentiated 2D plane \citep{PhysRevE.80.021136,HANDY200264,HONG2014}. Figure~\ref{fig:map} illustrates the basic polygon--network representation on a synthetic map: panel (a) shows a spatial window in which the shaded polygons stand for areas where activities take place, such as buildings, parks or parking lots, and the lines stand for road segments, and panel (b) shows an example polygon--network activity space consisting of selected polygons and road segments within the same window. The proposed methodology estimates this integrated polygon--network activity space from GPS data.

This article develops a statistical framework for polygon--network activity spaces and makes several key contributions. The primary one is statistical. We define the polygon--network activity space of an individual through the proportions of time spent in GIS-defined polygons and road segments, we propose a time-weighted estimator of these proportions that accommodates the irregular sampling of GPS records, and we establish a finite-sample probability bound on its error. The bound has separate terms for the variance and the bias of entity assignment under GPS measurement error, for sampling gaps, and for day-to-day variability. It shows which features of the map, the device and the sampling design control each source of error, and it is not a confidence interval. Further contributions build on this representation. A map-augmented movement model represents a day as an ordered sequence of polygons and road segments with their dwell times. We use it as a descriptive representation of a day and do not fit it as a parametric model. A dwell-time--weighted edit dissimilarity measures how different two days are by the least amount of dwell time that must be added or removed to turn one day's sequence into the other's. We use it for exploratory clustering of days into recurring activity patterns.

Simulations with a known time allocation, reported in Appendix~\ref{supp:simulationexperiments}, show that time weighting reduces the estimation error by an order of magnitude relative to equal weighting under irregular sampling. They also show that the composed polygon--network activity space captures most of the travel time between anchor locations, which kernel density and grid-based activity spaces capture only in part. GPS data from one participant in a longitudinal study illustrate the framework. In this application, the time spent in polygons is concentrated in a small number of anchor locations, the selected road segments trace the travel corridors between them, and the days form two recurring patterns and six singleton days. The estimator applied to these data uses weights and assignments that differ from those covered by the theorem, and Section~\ref{sec:real-data} states the differences.

This article builds on our earlier framework \citep{wu2025statisticalframeworkanalyzingactivity}, which models daily GPS observations as noisy measurements of a random latent trajectory, estimates a time-weighted GPS density in the plane, and derives anchor locations and activity spaces from that density. Here we replace the planar density with the time allocated to polygons and road segments, we derive a finite-sample error bound for the resulting estimator, we embed the simple movement model of that framework in the polygon--network space, and we compare days through their ordered sequences of entities instead of their location densities.

The paper is organized as follows: Section \ref{sec:data} describes the GPS data that motivate and illustrate our methodological developments. Section~\ref{sec: mobility pattern} introduces the polygon--network framework, presents the time-weighted estimator with its error bound, and summarizes the simulation experiments, which are reported in full in Appendix~\ref{supp:simulationexperiments}. The appendices also contain the construction of the polygon--network space of the application, additional results for the application, the proofs, and extensions of the theory. Section~\ref{sec:SMM-map} builds on the polygon--network framework and develops a movement model along with methods to cluster daily activity trajectories. Section~\ref{sec:real-data} illustrates our methodological framework with the GPS data described in
Section \ref{sec:data}. Section~\ref{sec:conclusion} concludes with a discussion of the main findings and future research directions.

\section{Motivating application}\label{sec:data}

We analyze GPS data recorded for a single individual from a longitudinal study of exposure to a cognitive-impairing substance. Participants in this study were recruited from several cities in a major metropolitan area in the US. The data collected comprise one month of GPS tracking using a GPS-enabled smartphone carried by each study participant. Smartphone location data were securely transmitted to a server-hosted study database using encrypted cellular or wireless connections. The data set contained time-stamped records with anonymized device identifiers, latitude–longitude coordinates, and accuracy metadata (e.g., satellite connectivity indicators). The protocol was approved by relevant biomedical ethics committees and all participants provided their written informed consent. Participants were asked to follow their usual daily routines. The study participant whose GPS locations are used to illustrate our methodology was randomly selected from the study cohort, which comprises more than 100 individuals. This participant was reliably observed on $n=25$ days, which are used for the statistical analysis. These days contain 7,218 GPS observations (mean $\approx 289$ observations/day).

Our objective is to quantify and characterize the mobility patterns of this study participant in relation to the built environment encountered in daily activities. Specifically, we are interested in estimating the activity space of this study participant and identifying recurring patterns in their daily activity trajectories. These questions matter for the parent study because exposure depends on where, and for how long, a participant spends time. A summary expressed in mapped places and roads allows that time to be related to features of the built environment.

\begin{figure}[htbp]
	\centering
	\includegraphics[width=0.45\linewidth]{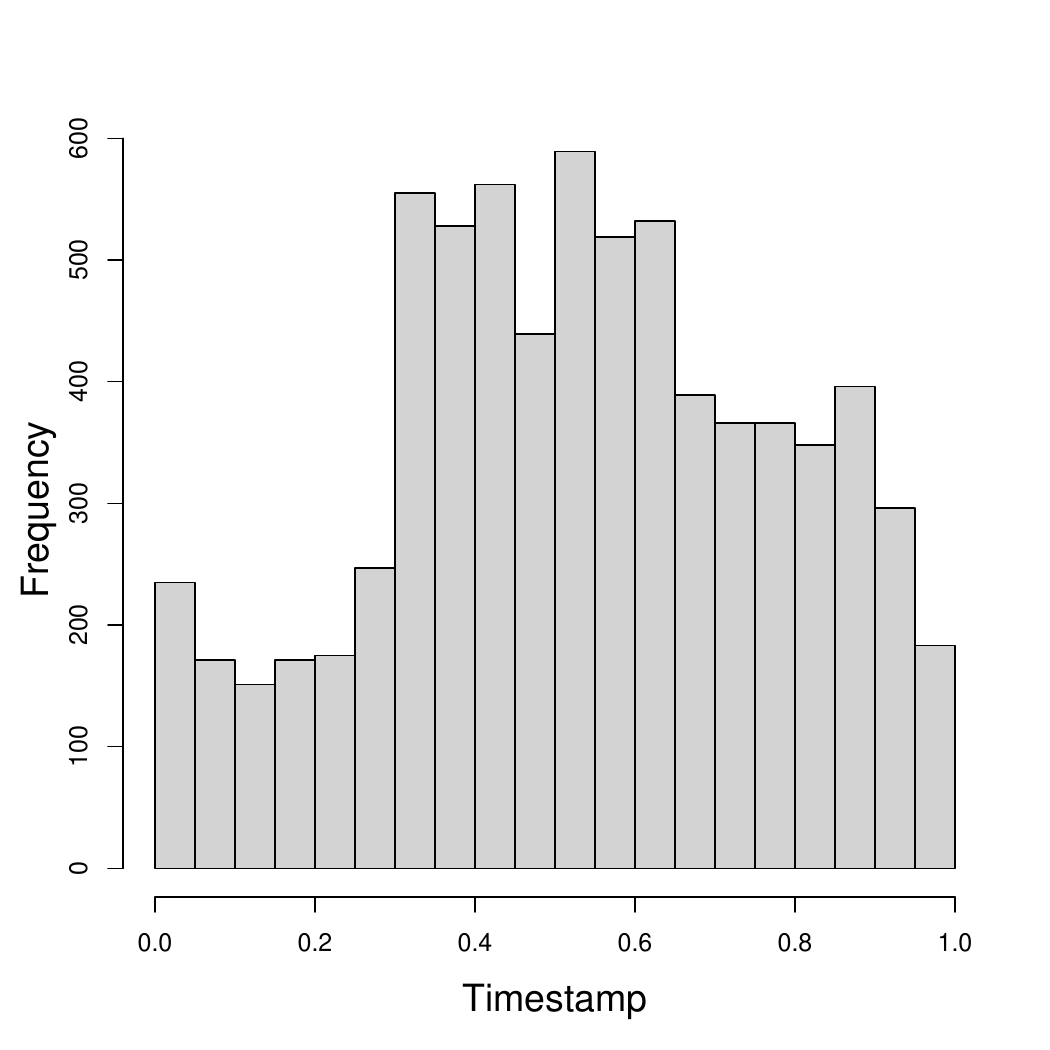}	\includegraphics[width=0.45\linewidth]{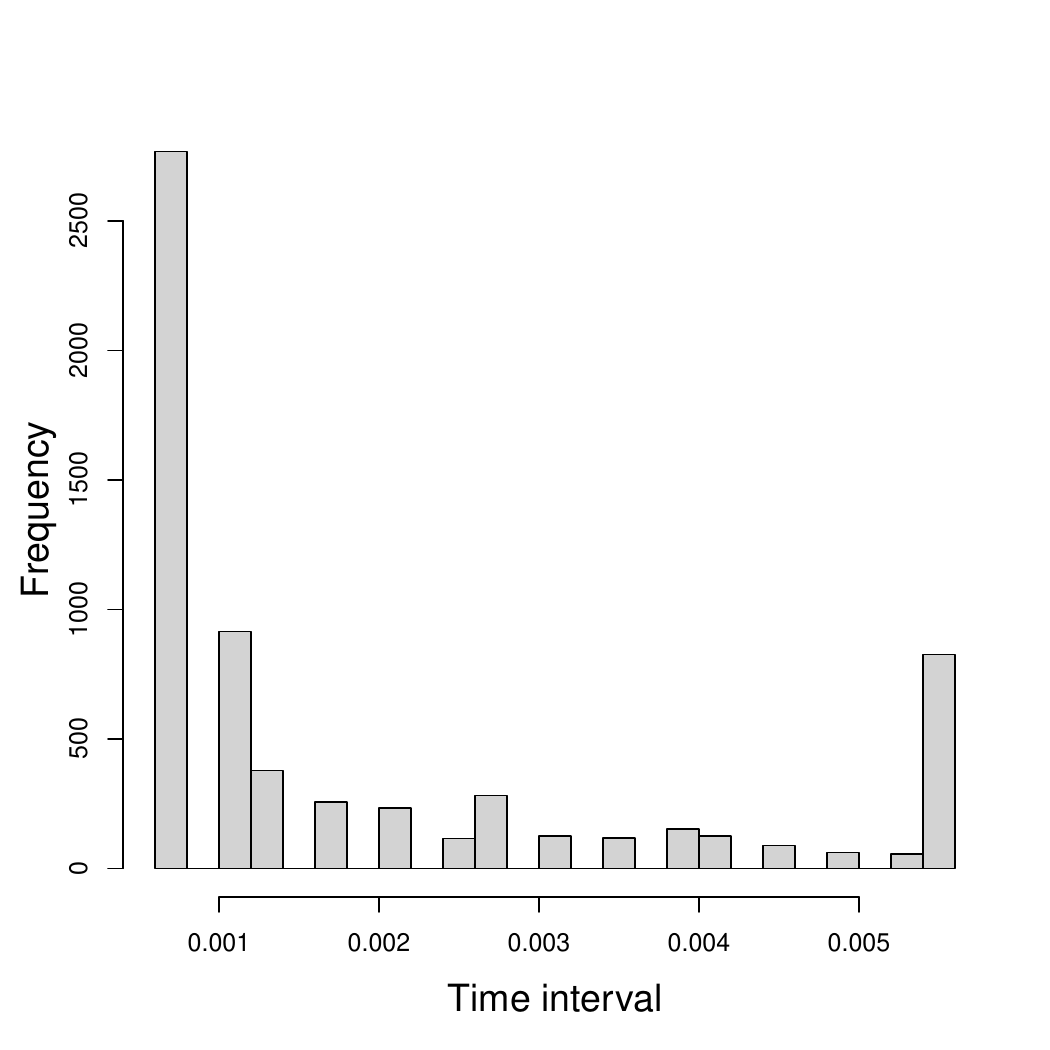}
	 
	\caption{Summary of the GPS sampling design: observation times (left) and inter-observation intervals (right). Timestamps have been rescaled so that the beginning and end of each day are mapped to $0$ and $1$. Accordingly, the intervals in the right panel are fractions of a day.}
	\label{fig:example_summary}
\end{figure}

A key methodological challenge is the nonuniform temporal spacing of GPS timestamps. Figure~\ref{fig:example_summary} summarizes the sampling design for the selected participant. The left panel shows the distribution of observation times within the day, with timestamps rescaled so that each day runs from $0$ (start) to $1$ (end). The right panel shows the intervals between consecutive observations, truncated at the 90th percentile to highlight typical sampling and reduce the impact of extreme gaps. Both the density of observations over the day and the length of the intervals between them vary substantially. The median interval between consecutive observations on the same day is 1.3 minutes and the 90th percentile is 8 minutes, but 1.4\% of the intervals exceed 30 minutes and the longest is 379 minutes. The unobserved period at the start or the end of a day can be longer still, and it reaches 547 minutes on one day. The number of observations per day ranges from 59 to 672. Methods that count observations, or that assume regular sampling, are not appropriate for such data. The estimator in Section~\ref{sec:estimation} weights each observation by the time it represents.

To protect the privacy of the selected study participant, we removed identifying location details and report the time of day in relative units. All analyses used the original GPS records and high-resolution GIS data with unmodified polygons and road-network segments. The derived measures (e.g., nearest-feature linkages, time-use proportions, activity-space metrics and clustering) were computed from these original representations.

To reduce the risk that the study area is identified, the maps of the application are altered before display, and we refer to the result as the protected display. They show only the polygons and road segments with a positive estimated time share, in a randomly distorted coordinate system: the displayed geometry results from a smooth random non-linear deformation combined with an undisclosed change of orientation and scale. The displayed GPS locations are also perturbed by random displacements, polygons are shown as symbols of equal size at perturbed centroid locations, and the maps carry no coordinates, scale bars, street or place names. The illustrations of the polygon--network representation in Figure~\ref{fig:map} and of the processing of the GIS data in Appendix~\ref{supp:sec:gps-issues} are drawn on synthetic maps. These display operations do not alter computations, estimates, or interpretations. Additional GIS processing details are provided in Appendix~\ref{supp:sec:gps-issues}. The display operations do not constitute a formal anonymity guarantee. Because the GPS records could identify the participant, they cannot be shared. The code for the analysis is provided without the GIS information of the study area and without the code that prepares the maps.

\section{Our modeling framework}\label{sec: mobility pattern}

This section defines the polygon--network activity space of an individual from the distribution of daily trajectories on a GIS map, proposes a time-weighted estimator of the time-use proportions that determine it, and bounds the error of this estimator (Theorem~\ref{thm:1}). We consider GPS data collected from a single individual during \(n\) non-overlapping time periods of equal length.  We treat one period as a day. Our methodology applies unchanged to coarser intervals (e.g., weeks, weekdays, weekends) or finer intervals (e.g., 07:00-17:00). We represent the individual's GPS data as random spatial locations recorded at fixed timestamps $(X_{i,j},\, t_{i,j}) \ \in\  \mathbb{R}^{2}\times [0,1]$, for $i = 1,\dots,n$ and $j = 1,\dots,m_{i}$. Here \(X_{i,j}\) is the planar spatial coordinate of the \(j\)-th observation on day \(i\), \(m_{i}\) is the total number of observations on day \(i\), and \(t_{i,j}\) is the timestamp of the observation, rescaled to map the beginning and end of each day to 0 and 1, respectively. The timestamps satisfy $0 \leq t_{i,1} < t_{i,2} < \ldots < t_{i, m_i} \leq 1$, for $i=1,\dots,n$.

The observed locations are assumed to be within a rectangular spatial observation window \(\mathcal{W}\subset\mathbb{R}^{2}\). Within \(\mathcal{W}\), we consider a finite collection of polygons \(\mathcal{A}=\{a_1,\ldots,a_{n_A}\}\) and a road network \(\mathcal{L}\), which is represented, following \citet{NKDEBook}, as a planar network of undirected line segments \(\{\ell_1,\ldots,\ell_{n_L}\}\) that intersect only at their endpoints. Each polygon \(a_k\) and each road segment \(\ell_k\) is contained in \(\mathcal{W}\). We define the set of spatial entities as \(\mathcal{E}=\mathcal{A}\cup\mathcal{L}\), consisting of polygons and network segments. The individual is assumed to carry out activities of daily living within the polygonal regions \(\mathcal{A}\) and travel between them along the road network \(\mathcal{L}\). We denote the polygon--network (PN) domain by \(E=A\cup L\subset \mathbb{R}^2\), where \(A = \bigcup_{k=1}^{n_A} a_k\) and \(L=\bigcup_{k=1}^{n_L} \ell_k\) represent the planar regions occupied by the polygons and by the road segments, respectively. In Figure~\ref{fig:map}(a), $E$ is the union of the shaded polygons and the road network. We note that $\mathcal{A}$, $\mathcal{L}$, and $\mathcal{E}$ denote collections of entities, whereas $A$, $L$, and $E$ refer to their corresponding spatial supports. 

Choosing the spatial entities included in $\mathcal{E}$ is a key modeling decision, because $\mathcal{E}$ defines the quantity that is estimated. Merging or subdividing entities changes the inferential target itself, so estimates obtained under different entity systems are not estimates of the same quantity and are not comparable. When activity spaces are compared across time periods for the same person, or across participants, all of them should be estimated under the same $\mathcal{E}$, and $\mathcal{E}$ should not be adapted to an individual's level of mobility, the number of locations visited, or the distance traveled in a given period. When the aim is to describe the mobility of a single individual, as in Section~\ref{sec:real-data}, $\mathcal{E}$ can be constructed from the GIS features that the individual's GPS records indicate were visited. $\mathcal{E}$ can also be specified at the study-design stage to match the scientific objectives. For example, it could focus on locations and pathways believed to involve high exposure to health hazards, such as areas with a high prevalence of infectious diseases (disease exposure), a high density of alcohol outlets (alcohol exposure) or increased violence and crime (crime exposure). This capacity to adapt the definition of $\mathcal{E}$ to the research purpose is a key advantage of our framework.

In every case, $\mathcal{E}$ should include the polygonal and linear features defined by GIS within \(\mathcal{W}\) (e.g., buildings, parks, parking lots, roads, alleys) in which the individual spends most of their time. Including relevant omitted locations can improve coverage. A finer partition is not uniformly beneficial, because it can split an activity across entities and increase sensitivity to positioning noise. Simulations with coarse, reference and fine maps, and a sensitivity analysis for the application, are reported in Appendices~\ref{supp:sec:granularity-simulation} and~\ref{supp:subsec:polygon_aggregation}.

\subsection{Polygon--network latent trajectory}
\label{subsec:trajectory}

In the proposed framework, an individual can occupy only locations in the PN space \(E\). Movement on day \(i\in\{1,2,\ldots,n\}\) is represented by a mapping \(S_i:[0,1]\to E\), called the latent trajectory for day \(i\). The daily trajectories \(S_1,\ldots,S_n\) are assumed to be independent and identically distributed (IID) draws from a probability law \(P_{\mathcal{S}}\) defined on \(\mathcal{S}\), the space of piecewise-continuous functions from \([0,1]\) into \(E\) with finitely many discontinuities. A discontinuity represents a transition between entities whose supports do not touch, such as leaving a polygon for a nearby road segment. On each day, the individual follows a random path consistent with \(E\), independent of the paths that are followed on other days.

The IID assumption is a reference case, and two departures from it can be accommodated. Daily mobility patterns may vary systematically between weekdays and weekends. This heterogeneity can be incorporated by estimating time-use proportions separately by day type and then aggregating these estimates using the empirical or population frequencies of each day type. Dependence across days may remain after controlling for day-type effects. Under the stationarity and covariance-summability assumptions stated in Appendix~\ref{supp:sec:dependence}, such dependence changes neither the form of the estimator nor the convergence rates, and the day-level averaging error remains of stochastic order \(n^{-1/2}\), with the IID variance constant replaced by the corresponding long-run variance.

Our theory also assumes that the full daily trajectory of each individual lies in \(E\). In the application, the participant sometimes leaves the observation window \(\mathcal{W}\), which changes the target of the time-use maps in Section~\ref{sec:real-data}. Their target is the mean within-window share of each entity, and not the mean full-day proportion defined in Section~\ref{sec:activity-space}. The time spent outside the window is reported separately. The clustering analysis in Section~\ref{sec:real-data} gives observations outside \(\mathcal{W}\) a single outside label and analyzes full days. Appendix~\ref{supp:sec:scope} states which parts of the theory carry over to the within-window target.

Observed GPS measurements are modeled as noisy realizations of the latent trajectory \citep{ranacheret-2016}:
\[
X_{i,j} \;=\; S_i(t_{i,j}) + \varepsilon_{i,j}, \qquad j=1,\ldots,m_i,\; i=1,\ldots,n.
\]
Measurement errors \(\varepsilon_{i,j}\) are modeled as bivariate Gaussian with zero mean and variance that depends on the entity in which the true location lies:
\[
\varepsilon_{i,j}\mid S_i\ \sim\ \normal_2(\bfzero,\sigma_{\Lambda_i(t_{i,j})}^2 I_2),
\]
where $I_2$ is the $2\times2$ identity matrix, $\Lambda_i(t)$ denotes the true entity label at time $t$ under the latent trajectory $S_i$, and \(\sigma_e^2\) is the error variance for locations in entity \(e\). This specification allows for spatially varying measurement quality (e.g., open sky vs. urban canyons) while maintaining local isotropy. An example of the data-generating mechanism appears in Appendix~\ref{supp:sec:DGP}.

Conditional on all daily paths $S_1,\ldots,S_n$, the measurement errors $\{\varepsilon_{i,j}\}$ are independent, and the conditional distribution of each $\varepsilon_{i,j}$ depends only on its own daily path $S_i$. Their conditional distributions need not be identical. The observation times are fixed, so they need not appear in the conditioning notation. This conditional independence is a simplification. Positioning errors from Global Navigation Satellite Systems (GNSS) can be correlated over short time spans (seconds to tens of seconds) because of satellite geometry and multipath \citep{park2013dgps, lapadat2021sensors}, and extending the theorem to such dependence would require conditional covariance terms.

The error-free location at time \(t_{i,j}\) is \(X^{\mathrm{true}}_{i,j}=S_i(t_{i,j})\). Overlaps and distance ties are resolved by a fixed entity-label rule, unless the time spent in overlapping regions is zero. In either case, each instant of the day is attributed to exactly one entity. The theory applies to a prespecified entity system, or to one constructed independently of the measurement errors being analyzed. It gives no guarantee when the entity system is selected from the same noisy GPS records, as it is in Section~\ref{sec:real-data}.

\subsection{Polygon--network activity space}\label{sec:activity-space}

Let $S_i\sim P_{\mathcal{S}}$ be the individual's latent trajectory on a generic day $i$, and let $G\subseteq E$ be a measurable subset. For a realized path $s$, the proportion of the day spent in $G$ is $\int_0^1 \mathbf 1\{s(t)\in G\}\,dt$. Equivalently, if \(U\sim  {\sf Uniform}[0,1]\) is independent of the latent trajectory \(S_i\), this proportion is the probability of finding the individual in $G$ at a uniformly chosen time:
\begin{eqnarray*}
    \Pr\bigl\{S_i(U)\in G\mid S_i=s\bigr\} &=& \int_0^1 \mathbf 1\bigl\{ s(t)\in G \bigr\}\, dt.
\end{eqnarray*}
The mean proportion of time spent in $G$ over days is
\begin{eqnarray}
\Pr\bigl\{S_i(U)\in G\bigr\} & = & \mathbb{E}_{S_i}\bigl(\Pr\bigl\{S_i(U)\in G \mid S_i\bigr\}\bigr),\nonumber \\ 
&=&\int_{s\in \mathcal{S}}\int_0^1 \mathbf 1\bigl\{s(t)\in G\bigr\}\, dtdP_{\mathcal{S}}(s). 
\label{eq:avepnasdistribution}
\end{eqnarray}

The individual's activity space relative to the PN space $E$ is called the polygon--network (PN) activity space. It is determined by the distribution in Eq.~\eqref{eq:avepnasdistribution}. Writing the collection of all polygons and road segments as $\mathcal{E}=\mathcal{A}\cup\mathcal{L}=\{ e_1,e_2,\ldots,e_{n_A+n_L}\}$, let
\begin{eqnarray}
    T_e&=\Pr\bigl\{\Lambda_i(U)=e\bigr\}=&\mathbb{E}_{S_i}\bigl(\Pr\bigl\{\Lambda_i(U)=e\mid S_i\bigr\}\bigr)
    \label{eq:meantimespententity}
\end{eqnarray}
denote the mean proportion of time attributed by the fixed label rule to an entity $e\in \mathcal{E}$. The PN activity space is the set of entities with positive mean time, $\{e\in \mathcal{E}:T_e>0\}$. For a coverage level $\gamma\in(0,1]$, the level-$\gamma$ PN activity space, denoted by $\mathcal{AS}_{\gamma}$, is defined as the subset of entities with the smallest number of elements in which an individual spends at least $100\gamma \%$ of their time. Denote $\mathcal{Q}_{\gamma}=\left\{ Q\subseteq \mathcal{E}:\sum\limits_{e\in Q}T_e\ge \gamma\right\}$. Then $\mathcal{AS}_{\gamma}$ is the element of $\mathcal{Q}_{\gamma}$ such that $\mathrm{card}(\mathcal{AS}_{\gamma})\le \mathrm{card}(Q)$ for all $Q\in \mathcal{Q}_{\gamma}$. If multiple subsets of $\mathcal{E}$ in \(\mathcal{Q}_{\gamma}\) have the same minimal cardinality, we select the one with the maximum total time-use proportion \(\sum_{e\in Q} T_e\). 

Our primary activity-space definition treats polygons and road segments as separate layers. People typically spend much more time in polygons than on road segments. If polygons and roads are pooled and ranked according to the time spent, the resulting level-$\gamma$ PN activity space may be dominated by polygons, which limits inference about network movement. To summarize anchor locations and the main travel corridors between them on comparable scales, we normalize time-use proportions within polygons and within road segments separately. Let \(T_{\mathcal{A}}=\sum_{a\in\mathcal{A}}T_a\) and \(T_{\mathcal{L}}=\sum_{\ell\in\mathcal{L}}T_\ell\) denote the total mean proportions of time spent in polygons and road segments, respectively. For the polygon-based activity space, assuming $T_{\mathcal{A}}>0$, we define the rescaled polygon time-use proportions as \(T^{\mathcal{A}}_a=\frac{T_a}{T_{\mathcal{A}}}\), for \(a\in\mathcal{A}\), which ensures that $\sum_{a\in\mathcal{A}}T^{\mathcal{A}}_a=1$. The level-$\gamma$ polygon-based activity space, denoted $\mathcal{AS}^{\mathcal{A}}_{\gamma}$, is then defined as the smallest subset of polygons in which the individual spends at least $100\gamma\%$ of their total polygon time. Analogously, assuming $T_{\mathcal{L}}>0$, we define \(T^{\mathcal{L}}_\ell=\frac{T_\ell}{T_{\mathcal{L}}}\), for \(\ell\in\mathcal{L}\), which gives $\sum_{\ell\in\mathcal{L}}T^{\mathcal{L}}_\ell=1$. The level-$\gamma$ road activity space, denoted $\mathcal{AS}^{\mathcal{L}}_{\gamma}$, is the smallest subset of road segments on which the individual spends at least $100\gamma\%$ of their total time on road segments. 

The \emph{composed activity space} is the union
$\mathcal{AS}^{\mathcal{A}}_{\gamma}\cup\mathcal{AS}^{\mathcal{L}}_{\gamma}$,
with ties in each layer broken as above, using the normalized proportions. It contains the anchor locations and the main travel corridors without letting polygons dominate.

The definition extends to nonnegative entity weights \(w_e\) (e.g., polygon areas or network-segment lengths). The weighted level-\(\gamma\) PN activity space, denoted \(\mathcal{AS}^{w}_\gamma\), is the element of \(\mathcal{Q}_\gamma\) with minimum total weight, that is, \(\sum_{e\in \mathcal{AS}^{w}_\gamma} w_e\le\sum_{e\in Q} w_e\) for all \(Q\in \mathcal{Q}_\gamma\). With areas as weights for polygons, or lengths for road segments, it is the part of that layer with the smallest total area, or length, in which the individual spends at least \(100\gamma\%\) of their time. We do not use this extension in what follows.

\subsection{Estimation of time spent in entities}\label{sec:estimation}

We estimate the mean proportion of time $T_e$ in Eq.~\eqref{eq:meantimespententity} by weighting each GPS observation by the time it represents and adding the weights of the observations assigned to entity $e$. For each day $i=1,\ldots,n$ and each $j=1,\ldots,m_i$, we assign a weight $W_{i,j}$ to the observation $(X_{i,j},t_{i,j})$ to indicate the time spent at the location $X_{i,j}$. For $m_i\ge2$, we divide the interval between two consecutive observations equally between them. The time attributed to $X_{i,j}$ is then half the elapsed time since the previous observation plus half the time until the next observation on the same day. The first and last observations of a day also receive the unobserved time before the first record and after the last record. This yields the quadrature weights
\begin{equation}\label{eq:quadrature-weights}
W_{i,j}=\begin{cases}
\frac{t_{i,1}+t_{i,2}}{2}, & j=1,\\
\frac{t_{i,j+1}-t_{i,j-1}}{2}, & 1<j<m_i,\\
1-\frac{t_{i,m_i-1}+t_{i,m_i}}{2}, & j=m_i.
\end{cases}
\end{equation}
These weights satisfy $\sum_{j=1}^{m_i} W_{i,j}=1$. The equal split is a convention. The error bound below keeps the same order when each gap is divided between its two neighboring observations in any fixed proportion, and in the application, allocating each gap entirely to the observation on its left or on its right changes the estimated within-window time-use profile by about 0.2 percentage points in total variation. Alternative gap allocations and the implemented endpoint convention are examined separately in Appendix~\ref{supp:sec:sensitivity}.

Let $\operatorname{dist}(x,e)$ denote the Euclidean distance from a point $x$ to the nearest point of entity $e$ \citep{pebesma-bivand-2023}, which equals zero when $x$ lies inside a polygon $e$. We assign each GPS location $(X_{i,j},t_{i,j})$ to its nearest entity $\widehat\Lambda_{i,j}\in \mathcal{E}$, that is, \(\operatorname{dist}\left(X_{i,j},\widehat\Lambda_{i,j}\right) \;\le\; \operatorname{dist}\left( X_{i,j},e\right)\) for all \(e\in \mathcal{E}\), with ties broken by the fixed rule of Section~\ref{subsec:trajectory}. We estimate the time an individual spends in entity $e\in \mathcal{E}$ on a given day as the sum of the weights of the GPS observations recorded that day and assigned to $e$. An estimate $\widehat{T}_e$ of the mean proportion of time $T_e$ an individual spends in $e$ is the average proportion of time spent in $e$ across all days:
\begin{align}
	\widehat{T}_{e}
	\;=\;
	\frac{1}{n}\sum_{i=1}^{n}\sum_{j=1}^{m_i}
	W_{i,j}\,    
	\mathbf 1\{\widehat\Lambda_{i,j}=e\}.\label{esti:Tk}
\end{align}
Throughout, $\sum_{i,j}$ and $\max_{i,j}$ run over $i=1,\ldots,n$ and $j=1,\ldots,m_i$.

The error of $\widehat T_e$ has three sources. GPS measurement error can assign an observation to an incorrect entity, the weighted sum approximates the time spent in an entity only through the observation times, and only $n$ days are observed. Theorem~\ref{thm:1} below bounds the contribution of each source. To state it, we need three quantities that are defined from the unobserved path: the true label of each observation, the number of visits to an entity, and the set of sampled changes in membership. The true label of observation $(i,j)$ is $\Lambda_{i,j}=\Lambda_i(t_{i,j})$, which is the entity that contains the true location $X^{\mathrm{true}}_{i,j}=S_i(t_{i,j})$.

A \emph{visit} to entity \(e\) is a maximal interval of positive length over which the true label satisfies \(\Lambda_i(t)=e\), and the interval may abut a day endpoint. Labels are taken to be right-continuous at internal transition times and left-continuous at time one. Let \(V_{i,e}\) denote the number of visits to \(e\) on day \(i\), and define \(V_e=\sum_{i=1}^n V_{i,e}\). The pairs of consecutive observations between which the true membership in $e$ changes form the set
\[
\mathcal I_{e,n}=\{(i,j):2\le j\le m_i,\
\mathbf1\{\Lambda_{i,j-1}=e\}\ne\mathbf1\{\Lambda_{i,j}=e\}\}.
\]
These pairs are a sample of the changes in membership, and they do not enumerate boundary crossings that occur between observations without changing the sampled membership. Each visit can generate at most two sampled membership changes. A visit that touches a day endpoint may generate only one, and a visit spanning the entire day generates none. Consequently, \(\mathrm{card}(\mathcal I_{e,n})\le 2V_e\). Neither $V_e$ nor $\mathcal I_{e,n}$ is observable, and both appear only in the error bound.
    
The bound and its rate are stated under the following detectability and bounded-average-visits assumptions.

\begin{assumption}
\label{ass:visits}
The entity system and the pointwise assignment rule are assumed to be fixed. For the baseline theorem, the daily paths are modeled as IID. 
Conditional on $S_1,\ldots,S_n$, measurement errors are independent, and the conditional distribution of each $\varepsilon_{i,j}$ depends only on $S_i$, as specified in Section~\ref{subsec:trajectory}. Observation times are fixed, and each day has at least two observations. 
It is also assumed that:
\begin{enumerate}[label=\textnormal{(\arabic*)}]
\item \textbf{Detectability.} Almost surely, each daily label path has finitely many constant runs, and every run of every label contains at least one observation time with that true label.
\item \textbf{Bounded average visits.} As $n\to\infty$, with the observation times allowed to change with $n$,
$n^{-1}\sum_{e\in\mathcal E}V_e=O_p(1)$ and $W_{\max}=\max_{i,j}W_{i,j}\to0$.
\end{enumerate}
\end{assumption}

Assumption~\ref{ass:visits} places two requirements on the data. Detectability requires that every visit to an entity contain at least one observation, so that no visit falls entirely between two consecutive observations. The bounded-average-visits condition requires a limited number of distinct visits per day on average, however often the device records, and it requires that no single record represent a large share of the day. Long recording gaps, such as those described in Section~\ref{sec:data}, work against the latter requirement and enlarge component (c) of the bound below. Under the IID-path assumption, a finite expected daily visit count is sufficient for the condition on visits. Almost-sure finiteness of each day's visit count alone is not sufficient. Detectability sharpens the sampling term but is not needed for the rate. Without it, the sampling error remains bounded by $2\Delta_nV_e/n$, where $\Delta_n$ is the largest gap between consecutive observation times defined below, as shown in Remark~\ref{supp:rem:roles} of Appendix~\ref{supp:sec:proof}.

For each GPS observation \((X_{i,j}, t_{i,j})\), we define the conditional misclassification probability for entity assignment as the probability that the entity nearest to \(X_{i,j}\) is not identical to the entity nearest to \(X^{\mathrm{true}}_{i,j}\):
\[ \pi_{i,j}
\;=\;
\Pr\bigl\{
\widehat\Lambda_{i,j}\neq \Lambda_{i,j}\mid  S_i
\bigr\}.\]
The joint conditional model also gives $\Pr\{\widehat\Lambda_{i,j}\ne \Lambda_{i,j}\mid S_1,\ldots,S_n\}=\pi_{i,j}$, which is used when bounding the error of the average across days.
This probability depends on GPS measurement error, the spatial configuration of the entities $\mathcal{E}$, and the proximity of the true locations \(X^{\mathrm{true}}_{i,j}\) to the entities' boundaries. For each entity \(e\in\mathcal{E}\), let its decision cell (with the fixed tie rule) be
\[
D_e=\{x\in\mathbb R^2:\text{the fixed nearest-entity rule assigns }x\text{ to }e\}.
\]
Let \(d_{i,j}\) denote the distance from the true location \(X^{\mathrm{true}}_{i,j}\) to the boundary of the decision cell of its true nearest entity. Misclassification can only occur if the measurement error is large enough to push the observed location across this boundary, which gives
\(
\pi_{i,j}
\;\le\;
\Pr\!\bigl\{\|\varepsilon_{i,j}\|\ge d_{i,j}\mid  S_i\bigr\}
\).
Let $r_{i,j,0.95}$ denote a conditional 95\% horizontal accuracy radius, so that $\Pr\{\|\varepsilon_{i,j}\|\le r_{i,j,0.95}\mid S_i\}=0.95$. The indices allow this radius to vary with the entity-specific error scale. Then $d_{i,j}\ge r_{i,j,0.95}$ implies $\pi_{i,j}\le0.05$. See Appendix~\ref{supp:sec:misclassification} for additional details.

Under the Gaussian error model in Section~\ref{subsec:trajectory}, the bound takes the explicit form
\(
\pi_{i,j}\le \exp\!\left(-\frac{d_{i,j}^2}{2\sigma_{\Lambda_i(t_{i,j})}^2}\right)
\).
The bound is small for locations well inside a decision cell, where \(d_{i,j}\) is large relative to the GPS error scale. It is uninformative at the boundary of a cell, where it equals one.

For the sampling term, consider
\[
R_{e,n}=\frac1n\sum_{(i,j)\in\mathcal I_{e,n}}(t_{i,j}-t_{i,j-1}),\qquad
\Delta_n=\max_{i,1\le j\le m_i+1}(t_{i,j}-t_{i,j-1}),
\]
where $t_{i,0}=0$ and $t_{i,m_i+1}=1$ define endpoint gaps, not fictitious GPS observations. Under detectability, the error made by replacing the time integral with the weighted sum of true labels is at most $R_{e,n}$:
\[
\Bigl|\frac1n\sum_{i,j}W_{i,j}\mathbf 1\{\Lambda_{i,j}=e\}-\frac1n\sum_{i=1}^n\int_0^1\mathbf 1\{\Lambda_i(t)=e\}\,dt\Bigr|\le R_{e,n}\le\frac{2\Delta_nV_e}{n}.
\]
Only gaps across which the membership in $e$ changes contribute, and each contributes at most its length. Moreover, $\Delta_n\le2W_{\max}\le3\Delta_n$, so the largest gap and the largest weight vanish together. Under the bounded-average-visits condition, it follows that \(R_{e,n}=O_p(\Delta_n)\).

The main result gives the convergence rate of the estimation error.

\begin{theorem}
\label{thm:1}
 Denote
\[
a_n=\frac1n\sqrt{\sum_{i,j}W_{i,j}^{2}\pi_{i,j}},\qquad
b_n=\frac1n\sum_{i,j}W_{i,j}\pi_{i,j}.
\]
Under the IID, conditional-measurement, and detectability conditions stated in Assumption~\ref{ass:visits}, for any $0<\eta<1/2$, the following statement holds with probability at least $1-2\eta$:
\begin{equation}\label{eq:thm1 res}
|\widehat T_e-T_e|\le \underbrace{a_n/\sqrt\eta}_{(a)}+\underbrace{b_n}_{(b)}+\underbrace{R_{e,n}}_{(c)}+\underbrace{\sqrt{T_e(1-T_e)/(n\eta)}}_{(d)}.
\end{equation}
Let $(\alpha_n)_{n\in\mathbb{N}}$, $(\beta_n)_{n\in\mathbb{N}}$, and $(\delta_n)_{n\in\mathbb{N}}$ be deterministic sequences such that $a_n=O_p(\alpha_n)$, $b_n=O_p(\beta_n)$, and $\Delta_n=O(\delta_n)$. Under Assumption~\ref{ass:visits}, it follows that
$|\widehat T_e-T_e|=O_p(\alpha_n+\beta_n+\delta_n+n^{-1/2})$.
\end{theorem}
Theorem~\ref{thm:1} applies to the estimator in Eq.~\eqref{esti:Tk} with the weights in Eq.~\eqref{eq:quadrature-weights}. The simulation and the application use variants of these weights, and Appendix~\ref{supp:sec:sensitivity} gives the corresponding transfer bounds.

Each term of the bound corresponds to one source of error and to the feature of the data that controls it.
\begin{itemize}
\item {\bf Component (a), stochastic GPS assignment error}, is governed by $a_n$. Because
\(
\sum_{i,j}W_{i,j}^2\pi_{i,j}\le W_{\max}\sum_{i,j}W_{i,j}\pi_{i,j}=nW_{\max}b_n
\),
with \(W_{\max}=\max_{i,j}W_{i,j}\), we have $a_n\le\sqrt{W_{\max}b_n/n}$. This component decreases with more days, with denser sampling, and with more accurate positioning. Because \(W_{\max}\le 1\) and \(b_n\le 1\), it never exceeds \(1/\sqrt{n\eta}\). It is thus at most of the order of component (d) when $0<T_e<1$, and it is of smaller order whenever \(W_{\max}b_n\to 0\). Under sampling that is evenly spaced in time with $m$ observations per day, \(W_{\max}\) is of order \(1/m\) and this component scales as \(\sqrt{b_n/(nm)}\).
\item {\bf Component (b), conditional assignment bias}, is bounded in absolute value by $b_n$, the weighted average misclassification probability. It is small when time is spent far from decision boundaries relative to the GPS error scale, and denser sampling alone does not reduce it. Because over-assignments and under-assignments to $e$ partly cancel, the realized bias can be smaller than $b_n$, and a value of $b_n$ that does not vanish does not, by itself, show that $\widehat T_e$ is inconsistent.
\item {\bf Component (c), irregular sampling and boundary-crossing effects}, is bounded by $R_{e,n}$. Long intervals between observations that span changes in entity membership enlarge it. Under the detectability and bounded-average-visits conditions, it is of the order of the largest sampling gap $\Delta_n$.
\item {\bf Component (d), inter-day variability (the term $O_p(n^{-1/2})$)}, reflects intrinsic day-to-day behavioral variation and decreases at the rate $n^{-1/2}$ as additional IID days are observed. Because $T_e(1-T_e)\le 1/4$, this component never exceeds $1/(2\sqrt{n\eta})$, and it is smaller for entities that account for a small share of time.
\end{itemize}
The probabilities $\pi_{i,j}$ depend on the latent paths, so $a_n$, $b_n$ and $R_{e,n}$ are random. This is why the theorem is stated as a bound that holds with a given probability, together with deterministic rates that bound these random quantities.

The bound is a structural decomposition of the estimation error and is not intended as a confidence interval. For a sample of $n=25$ days, as in Section~\ref{sec:real-data}, and $\eta=0.05$, the day-to-day term alone equals $0.45$ for an entity with $T_e=1/2$. The value of the theorem lies in identifying which features of the design and of the measurement process control each source of error.

We next specialize the bound to observation schedules that are evenly spaced in time, with \(m\) observations per day.

\begin{corollary}
\label{cor:even}
For sampling times \(t_{i,j}=j/(m+1)\), $j=1,\ldots,m$, that are evenly spaced in time and the same on every day, the quadrature scheme in Eq.~\eqref{eq:quadrature-weights} assigns endpoint weights \(3/[2(m+1)]\) and interior weights \(1/(m+1)\). Let \(S_{\pi,n}=\sum_{i,j}\pi_{i,j}\). Then the quantities \(a_n\), \(b_n\), and \(R_{e,n}\) satisfy the bounds
\[
a_n\le\frac{3\sqrt{S_{\pi,n}}}{2n(m+1)},\qquad
b_n\le\frac{3S_{\pi,n}}{2n(m+1)},\qquad
R_{e,n}\le\frac{2V_e}{n(m+1)}.
\]
Moreover, if \(S_{\pi,n}=O_p(s_n)\) and the bounded-average-visits assumption holds, then, as $n\to\infty$ with $m$ allowed to grow with $n$,
\[
|\widehat T_e-T_e|=O_p\!\left(\frac{\sqrt{s_n}}{nm}+\frac{s_n}{nm}+\frac1m+\frac1{\sqrt n}\right).
\]
\end{corollary}

In Corollary~\ref{cor:even}, the four terms are a stochastic assignment component of order $\sqrt{s_n}/(nm)$, an assignment bias component of order $s_n/(nm)$, a sampling component of order $1/m$, and a day-to-day component of order $n^{-1/2}$. Write $\bar\pi_n=S_{\pi,n}/(nm)$ for the average misclassification probability. The first two terms are then of order $\sqrt{\bar\pi_n/(nm)}$ and $\bar\pi_n$. The first of these rates never exceeds the fourth, because $S_{\pi,n}\le nm$. Which of the remaining three components leads depends on the error structure and the sampling regime, and each responds to a different remedy. Only better positioning accuracy, or a map whose decision boundaries lie far from where time is spent, reduces the bias component. Denser sampling reduces the sampling component, and more IID days reduce the day-to-day component. All four terms are upper bounds, and the realized error can be smaller. When the assignment-error components are asymptotically negligible relative to the other two, the bound for each fixed entity simplifies to $O_p(m^{-1}+n^{-1/2})$, and for general observation times to
\[
|\widehat T_e-T_e|=O_p(\Delta_n+n^{-1/2}).
\]

The estimated level-$\gamma$ activity space, denoted by $\widehat{\mathcal{AS}}_\gamma$, is obtained by applying the definition in Section~\ref{sec:activity-space} to the estimated proportions. We write $\widehat T^{\mathcal A}_a$ and $\widehat T^{\mathcal L}_\ell$ for the estimated proportions normalized within the polygon and road layers. Theorem~\ref{thm:1} bounds the error of the estimated proportions and does not bound the error of the estimated set directly. The estimated set coincides with the level-$\gamma$ activity space whenever the errors in the estimated proportions are small relative to three margins: the gap between the time-use proportions of the last entity included and the first entity excluded, and the distances between the cumulative proportion and the coverage level $\gamma$ on either side of the boundary of the set. When any of these margins is small, entities near the boundary can enter or leave the estimated set as data accumulate. Appendix~\ref{supp:sec:set-recovery} states this condition precisely. In computations, we sort the entities of a layer by decreasing estimated proportion, breaking ties by a fixed order of the entities, and add entities until the cumulative proportion first exceeds $\gamma$. When $\gamma=1$, all entities with positive estimated proportion are included. This rule differs from the definition, which requires a cumulative proportion of at least $\gamma$, only when a cumulative proportion equals $\gamma$ exactly.

Simulation experiments with a known time allocation, reported in Appendix~\ref{supp:simulationexperiments}, support three conclusions.

Time weighting matters under irregular sampling and costs nothing under regular sampling. We compare a time-weighted estimator of the form in Eq.~\eqref{esti:Tk} with a naive estimator that weights every GPS record equally, and with a variant that also applies a neighbor-consistency adjustment of the kind used in Section~\ref{sec:real-data}, over a range of numbers of days, daily sample sizes and GPS-noise levels. Under irregular sampling, which mimics the timestamp distributions of two participants in the study of Section~\ref{sec:data}, the mean integrated squared error of the weighted estimator (the squared error summed over entities and averaged over replicates) is an order of magnitude smaller than that of the naive estimator in every setting, because equal weights estimate observation frequency rather than time use. Under regular sampling the two estimators are comparable. The neighbor-consistency adjustment reduces the error substantially at the higher noise level. At the lower noise level it yields no gain, and slight losses in sparse designs.

Kernel density (density-ranking) and grid-based constructions computed from the same simulated records, with tuning parameters selected using the known truth, are at best about as accurate as the time-weighted PN estimators in recovering the time allocation. When the PN entities are ranked jointly over polygons and road segments, so that every construction covers both layers, the PN activity spaces are closer to the true ones at coverage levels 0.95 and 0.99, because the rankings of the other constructions favor time spent at one location over time spread along road segments. At coverage level 0.90, the ordinary grid estimator, which divides the time between consecutive records equally between them, is closer to the true activity space in a majority of settings, and the kernel density constructions are closer in a few settings at the higher noise level.

The composed activity space of Section~\ref{sec:activity-space} recovers the travel between anchor locations, which the other constructions capture only in part. On two synthetic maps and at coverage level 0.95, it captures 74--85\% and 89--95\% of the travel time, against at most 64\% and 75\% for the kernel density and grid regions, whether their tuning parameters are selected using the known truth or by standard default rules. At this level the composed activity space captures 95--97\% of the time spent at anchor locations, and the kernel density and ordinary-grid regions slightly more. Ranked jointly, the PN entities capture about as much of the travel time as the competitors, so the gain comes from normalizing the road layer separately.

Kernel density regions approach or exceed the travel-time share of the composed activity space only with bandwidths of about half the width of the map, at which at least two thirds of each region consists of locations that the simulated individual never visits. This behavior follows from the time-use pattern described in the Introduction and is not specific to the simulated maps. A region built from a density of locations is dominated by the anchor locations, and it reaches the travel corridors only by spreading over areas that the individual never visits. The composed activity space names the polygons and road segments in which time is spent and includes no other location. The code for these experiments and the data they use are provided in the code archive that accompanies the article.

In Appendices~\ref{supp:sec:dependence} and~\ref{supp:sec:sensitivity} we also develop extensions to serial dependence across days and examine the sensitivity to the weighting scheme. Procedures that modify the assignment rule, such as the neighbor-consistency adjustment, other smoothing or map-matching, as well as within-window and layer normalization and map selection based on the same dataset, require the additional scope conditions stated in Appendix~\ref{supp:sec:scope}.

\section{Daily activity patterns: the map-augmented simple movement model} \label{sec:SMM-map}

This section develops the second part of the framework, the identification of recurring daily activity patterns. The time-use proportions of Section~\ref{sec: mobility pattern} summarize where time is spent, but not the order in which places are visited. We describe each day by the ordered sequence of entities that the individual occupies and the time spent in each, and we define a dissimilarity between two days on this description. We call the description the map-augmented simple movement model (map-SMM). It embeds the stations and routes of our earlier simple movement model (SMM) \citep{wu2025statisticalframeworkanalyzingactivity}, which follows the space--time geography of \citet{hagerstrand-1970}, in the polygon--network space. The map-SMM serves two purposes. It is the description of a day on which the clustering in Section~\ref{subsec:clustering-trajectory} operates, and it is the data-generating mechanism in our simulation experiments. We do not fit a parametric model for the distribution of the pair $(B,Z)$ defined below.

In the map-SMM, a day is described by two vectors of the same length. The action vector $B=(b_1,\ldots,b_r)$ lists the entities occupied during the day in temporal order, with $b_h\in\mathcal{E}$ and $b_h\neq b_{h+1}$. The dwell-time vector $Z=(Z_1,\ldots,Z_r)$ gives the proportion of the day spent in each of them, with $Z_h>0$ and $\sum_{h=1}^{r}Z_h=1$. In the terminology of \citet{hagerstrand-1970}, each polygon in $B$ is a station, and each maximal run of consecutive road segments between two polygons is a route. The pair $(B,Z)$ is equivalent to the label path of Section~\ref{subsec:trajectory}: the label equals $b_h$ during the $h$-th of $r$ consecutive time intervals with lengths $Z_1,\ldots,Z_r$. It records which entities are occupied, in what order, and for how long, but not the position within an entity. Day-to-day variability is represented by a probability distribution over pairs $(B,Z)$. The distribution used in our simulations is described in Appendix~\ref{supp:sec:timestamp-generation}.

\subsection{A dwell-time--weighted dissimilarity between days}\label{subsec:clustering-trajectory}

We group days into recurring activity patterns by comparing their ordered sequences of entities. In mobile phone and travel survey data, a small number of daily configurations of visited locations describes most observed days \citep{schneider2013unravelling}, which suggests that a few groups may describe most of an individual's days. Such groups support the study of routines, of changes in behavior, and of differences in exposure between types of day.

Let $\{(X_{i,j},t_{i,j})\}_{j=1}^{m_{i}}$ be GPS observations on day $i$. We match each observation to its nearest entity $\widehat\Lambda_{i,j}\in\mathcal{E}$ (Section~\ref{sec:estimation}) and assign it the weight $W_{i,j}$ in Eq.~\eqref{eq:quadrature-weights}. We then collapse consecutive identical matches by scanning $(\widehat\Lambda_{i,1},\dots,\widehat\Lambda_{i,m_{i}})$ and merging adjacent records with $\widehat\Lambda_{i,j}=\widehat\Lambda_{i,j-1}$, summing their weights until no repeats remain. This produces an estimated action vector $\widehat B_{i}=(\widehat b_{i,1},\dots,\widehat b_{i,r_{i}})$ and an estimated dwell-time vector $\widehat Z_{i}=(\widehat Z_{i,1},\dots,\widehat Z_{i,r_{i}})$, where $\widehat b_{i,h}$ is the entity of the $h$-th block, $\widehat Z_{i,h}$ is its aggregated weight, and $\sum_{h=1}^{r_{i}} \widehat Z_{i,h}=1$. We compute $\bigl(\widehat B_{i},\widehat Z_{i}\bigr)$ for each $i\in\{1,\dots,n\}$ and cluster days with similar sequences.

We measure how different two days are by the least amount of dwell time that must be removed from one day's sequence and added to it to obtain the other day's sequence. This is an edit distance in which each operation is weighted by dwell time. The classical Levenshtein distance \citep{Levenshtein1966} between two strings is the minimum number of single-character insertions, deletions, or substitutions needed to transform one into the other. We treat the estimated action vector $\widehat B_{i}$ as a word of entity labels, and we charge the insertion or deletion of an entity its dwell share instead of a unit cost. A substitution is charged as a deletion followed by an insertion. Because the comparison follows the order of the entities, two days that visit the same entities for the same durations in a different order are at a positive dissimilarity, although their time-use proportions are identical. The dissimilarity uses no timestamps and no spatial penalties, so it does not depend on the time of day at which an entity is visited. Related measures use this additional information. The time-informed longest common subsequence (T-LCS) of \citet{Yang2025Sequence} aligns sequences using timestamps and gaps, and \citet{Zhai2019STWED} extend the edit distance with spatial and temporal penalties.

For sequences $(x_1,\ldots,x_r)$ and $(y_1,\ldots,y_s)$ with associated dwell shares $\{u_p\}_{p=1}^r$ and $\{v_q\}_{q=1}^s$, set $D_{0,0}=0$, $D_{p,0}=\sum_{k\le p}u_k$, and $D_{0,q}=\sum_{k\le q}v_k$. For $1\le p\le r$ and $1\le q\le s$, the dynamic programming recursion minimizes the cumulative dwell-time--weighted edit cost \citep{Levenshtein1966,Gusfield1997}:
\[
D_{p,q}=\min\{D_{p-1,q}+u_p,\ D_{p,q-1}+v_q,\
D_{p-1,q-1}+\mathbf 1\{x_p\ne y_q\}(u_p+v_q)\}.
\]
The dissimilarity between the two sequences is the terminal value \(D_{r,s}\). For two days $i$ and $i'$, the sequences are $\widehat B_i$ and $\widehat B_{i'}$, and the dwell shares are $\widehat Z_i$ and $\widehat Z_{i'}$. Because the dwell shares of each sequence sum to one, the dissimilarity lies between 0 and 2. It equals 2 when the two sequences have no entity in common, and it equals 0 when the two label sequences coincide. Matching two identical labels costs nothing even when their dwell shares differ, so two days with the same ordered labels and different durations are at dissimilarity 0. The dissimilarity is symmetric, but it is not a metric on label--duration pairs. It measures differences in the sequence of entities, and not all differences in time allocation.

We cluster the days by agglomerative hierarchical clustering of the dissimilarity matrix, which does not require a metric. We use single linkage because the aim is exploratory: to find groups of days connected by small differences between their sequences, while allowing substantial variation within a group. Section~\ref{sec:real-data} reports the sensitivity of the partition to the cutoff and to average and complete linkage. In the simulations of Appendix~\ref{supp:sec:competitor-simulation}, where the generating day types are known, this procedure separates day types that differ only in the order of visits, which summaries based on time-use proportions, kernel densities or grids cannot do. When day types differ in the places visited, it is more sensitive to GPS noise and irregular sampling than a time-weighted kernel density summary. A cluster is a group of days with similar entity sequences. Whether a group corresponds to a behavioral regime, such as a workday, and whether a singleton day is unusual, must be established with external information. Theorem~\ref{thm:1} concerns time-use proportions and gives no guarantee for the clustering.

In the application, the sequences are prepared in four ways, so that positioning noise and time outside the window do not produce spurious differences between days. The sequences are built from the adjusted assignments and the weights described in Section~\ref{sec:real-data}. Observations outside the observation window receive a separate outside label $o\notin\mathcal{E}$, so that each daily sequence takes values in $\mathcal{E}\cup\{o\}$ and covers the full day. Nearby polygons are grouped into aggregated polygons, so that movements among adjacent polygons do not produce distinct sequences. A loop filter collapses a fragment of the form $(e,f_1,\ldots,f_g,e)$ into the single entity $e$ when the total dwell share of the intervening entities falls below a threshold. The filter removes oscillations caused by positioning noise. With a large threshold it also absorbs genuine excursions, and days are then compared by their main sequence of locations. Appendix~\ref{supp:sec:gps-issues} gives the details.

\section{Analysis of GPS data}\label{sec:real-data}

This section applies the framework to the 25 days of GPS data described in Section~\ref{sec:data}. It shows what the polygon--network summaries report for one person: the polygons and road segments in which the participant's time is spent, the level-$\gamma$ activity spaces formed from them, and the recurring daily patterns in the ordered sequences of entities. The analysis is an illustration, and the estimator differs in stated ways from the one covered by Theorem~\ref{thm:1}.

\subsection{Estimation of time-use proportions and activity space}

\begin{figure}[htbp]
\centering
\includegraphics[width=\linewidth]{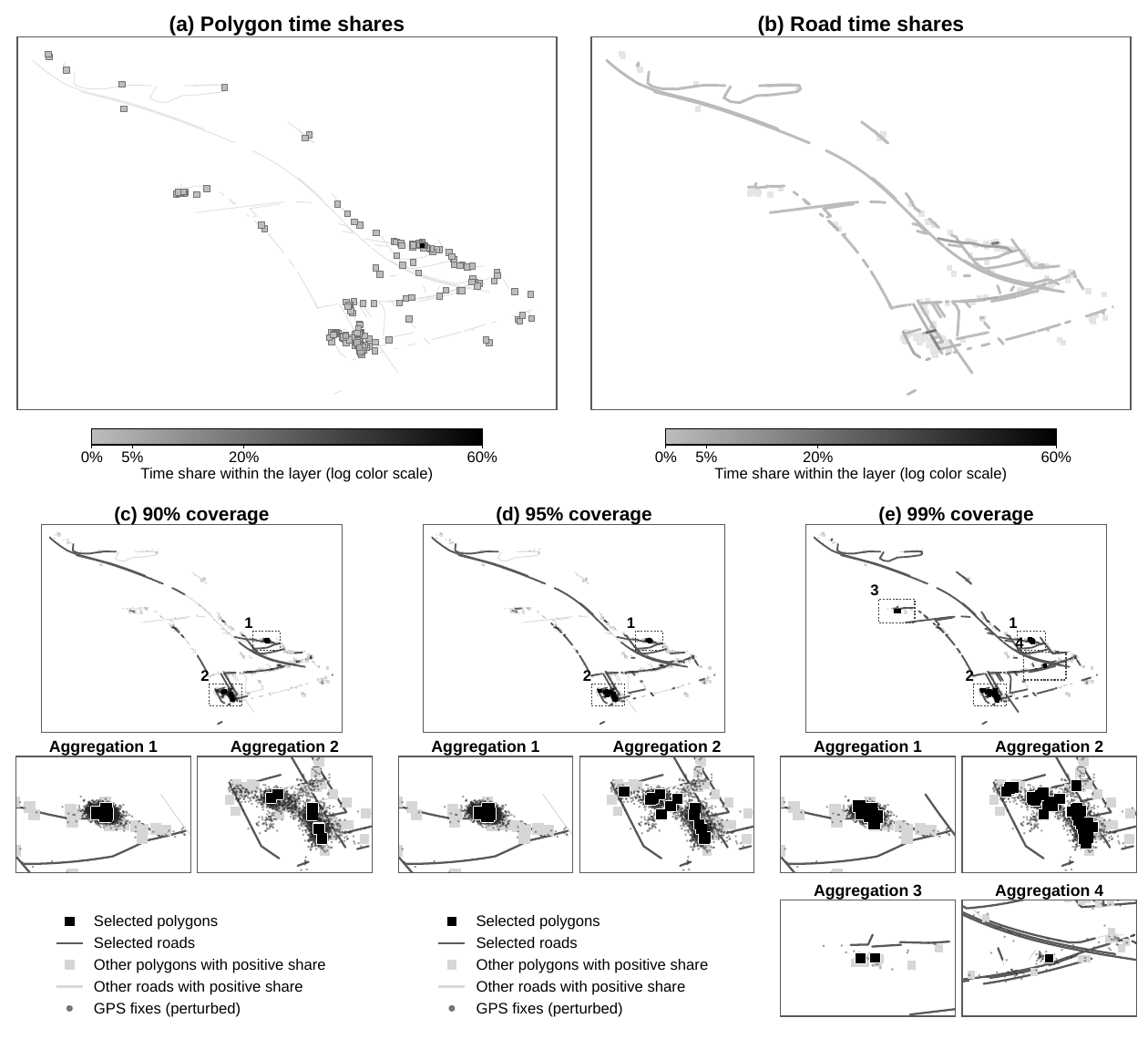}
\caption{Application time-use summaries in the protected display described in Section~\ref{sec:data}. Top row: estimated time shares on polygons (left) and road segments (right), shown as $\log(1+\widehat p^{J}_e)$, with the natural logarithm and on a common scale across panels, where $\widehat p^{J}_e$ is the estimated time share of entity $e$ within its layer $J$ (polygons or road segments). Darker shading indicates a larger share. Only entities with a positive share are drawn. Bottom row: composed activity spaces at $90\%$, $95\%$, and $99\%$ coverage within each layer, with enlarged views of four numbered areas. Black squares mark selected polygons, thick dark lines mark selected road segments, light symbols mark the other entities with a positive share, and small points mark GPS fixes at perturbed positions. The squares are display symbols of equal size and do not represent the shapes of the polygons or the assignment regions.}\label{fig:time_spent_maps}
\end{figure}

The entity system $\mathcal{E}$ is constructed from the GIS features that the participant's GPS records indicate were visited, as Section~\ref{sec: mobility pattern} allows when the aim is to describe one individual. It contains 331 polygons and 1,487 road segments. In this application, the polygons are the building footprints recorded in OpenStreetMap, and the road segments are OpenStreetMap road geometries. These GIS layers contain many more polygons and road segments than the participant could have used. The observation window is the rectangle of fixed size that contains the largest share of the participant's time. Within this window, a polygon is included in $\mathcal{A}$ only if it is the nearest polygon to at least one GPS observation and lies close to that observation.

The same rule cannot be applied to road segments. Consecutive GPS observations are separated by gaps in time, so a road segment that the participant traveled may contain no observation, and a network made only of the segments with observations would be disconnected. We include in $\mathcal{L}$ all segments of the arterial and residential road classes within the window, except the segments that lie entirely inside polygons. These classes lie within a short distance of nearly all of the GPS observations, and including all of their segments keeps the routes between visited locations intact. Of the 331 polygons, 163 are assigned at least one GPS observation. The other polygons are each the nearest polygon to some observation, but those observations are assigned to a closer road segment. Of the 1,487 road segments, 154 are assigned at least one GPS observation. For the clustering analysis and the sensitivity analyses, nearby polygons are grouped into 100 aggregated polygons, to reduce spatial fragmentation in high-density areas. The time-use maps use the individual polygons. Appendix~\ref{supp:subsec:GIS_info_select} gives the selection rules and thresholds, except for the size of the window, which is not reported, to protect confidentiality.

The data consist of 7,218 records over 25 days, of which 6,832 fall within the observation window. The estimator applied to them departs from Eq.~\eqref{esti:Tk} in four ways. It uses normalized truncated midpoint weights, which give the endpoint observations of each day only half of the unobserved time before the first record and after the last record. It applies a neighbor-consistency adjustment, which reassigns an observation to the other entity type (polygon or road) when both of its same-day neighbors within the window have that type and an entity of that type is nearby. Its target is the mean within-window share introduced in Section~\ref{subsec:trajectory}, because the time outside the window is not negligible: it is 2.46\% of the weight on average and 30.05\% on one day. Weights are computed for each complete day, each day's within-window profile is normalized, the normalized profiles are averaged over the 25 days, and the polygon and road layers are then normalized separately. All 25 days have a positive amount of within-window time, and the seven days with no estimated road time are included in the averages. The window and the entity system were derived from the same GPS records.

Theorem~\ref{thm:1} does not cover these departures directly. Appendices~\ref{supp:sec:gps-issues}, \ref{supp:sec:sensitivity} and~\ref{supp:sec:scope} define the weights and the adjustment rule, give transfer bounds that extend Eq.~\eqref{eq:thm1 res} to them, state the additional conditions needed for the within-window and layer normalization, and report the sensitivity of the estimated profiles to the choice of weights.

Figure~\ref{fig:time_spent_maps} shows the estimated time shares of the polygons and road segments (top row) and the composed activity spaces at coverage levels 0.90, 0.95 and 0.99 (bottom row). The insets enlarge four numbered areas, each of which is a group of neighboring polygons. From the underlying GIS map, area~1 appears to be residential, area~2 a daytime activity hub, area~3 a second hub of the same kind, and area~4 commercial. These contextual labels are based on visual inspection of the map and are kept coarse to preserve confidentiality. Because the maps are drawn in the protected display of Section~\ref{sec:data}, distances and directions in the figure are not those of the study area.

The estimated activity space consists of a small number of anchor locations and the travel corridors between them. On average over days, polygons account for 95.4\% of the participant's time inside the window and road segments for 4.6\%. This split agrees with time-use surveys, in which travel takes about 5\% of the day \citep{klepeis2001nhaps,matz2014chaps2}. The polygon time is concentrated. Area~1 holds 78.5\% of it, area~2 holds 19.9\%, and the ten leading polygons hold 90.5\%. The level-0.90, 0.95 and 0.99 polygon-based activity spaces contain 10, 18 and 44 of the 163 polygons with a positive share. The corresponding road-based activity spaces contain 50, 85 and 138 of the 154 road segments with a positive share, and the selected segments trace the corridors that connect the anchor locations. Because coverage is computed within each layer, these corridors enter the composed activity space although road segments carry less than 5\% of the time. Each selected entity is an identified feature of the GIS map, so the time spent in it can be related to the attributes of that feature.

Two points limit the interpretation. The selected polygons are estimated activity locations under the chosen map and assignment rule. They establish neither that every GPS observation is assigned correctly nor the purpose of a visit. In particular, 878 polygon-assigned observations fall within 20 m of a road, and nearest-entity matching can assign a location outside a polygon to that polygon. The road-based activity space is less stable than the polygon-based one. The road layer carries a small share of the total time, so its estimated profile is sensitive to how unobserved time at the start and end of a day is allocated. In our data, the ranking of the leading road segments changes with the endpoint-weight convention, whereas the polygon-based activity spaces are nearly unchanged. Appendices~\ref{supp:sec:sensitivity} and~\ref{supp:sec:application-comparisons} report this sensitivity analysis, which uses the aggregated polygons, together with the recorded time spans and repeated observations, alternative assignment rules that favor roads, and a comparison of the PN representation with kernel density, density-ranking and grid-based activity spaces for the same data.

\subsection{Clustering daily activity trajectories}

\begin{figure}[htbp]
\centering
\includegraphics[width=.94\linewidth]{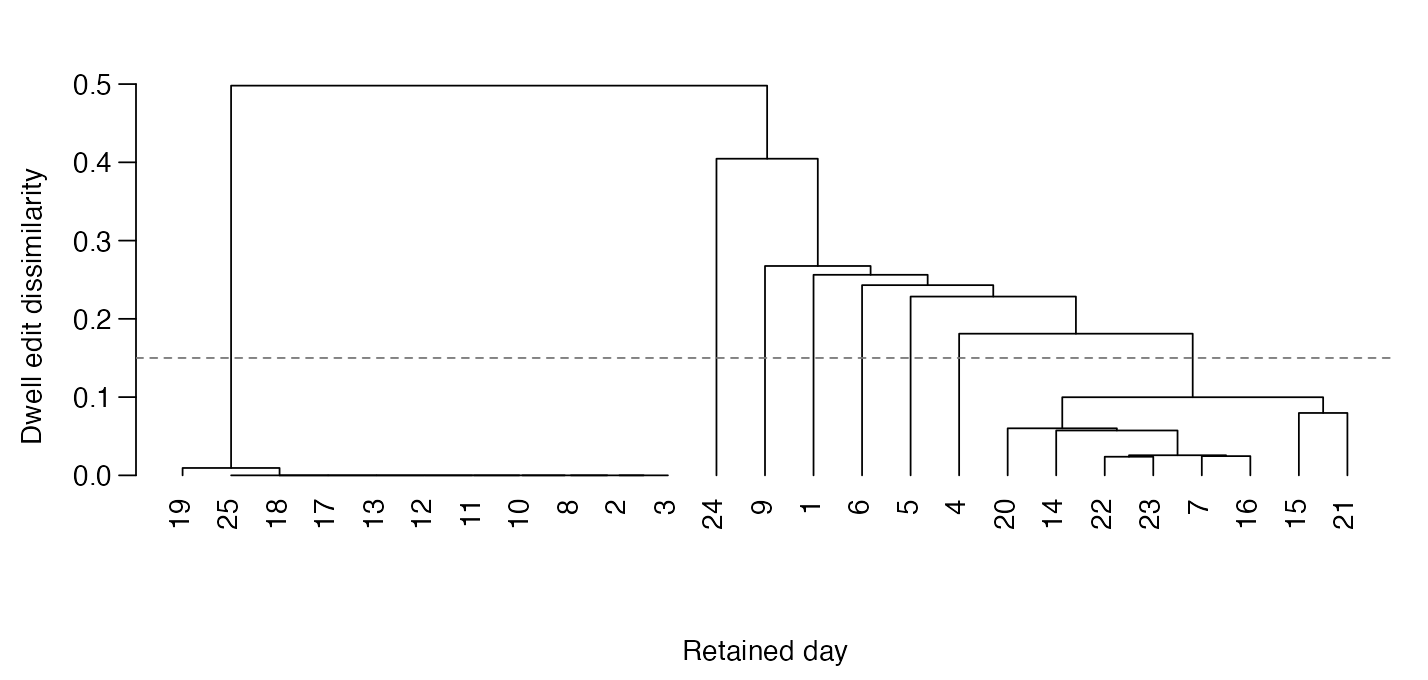}
\includegraphics[width=.9\linewidth]{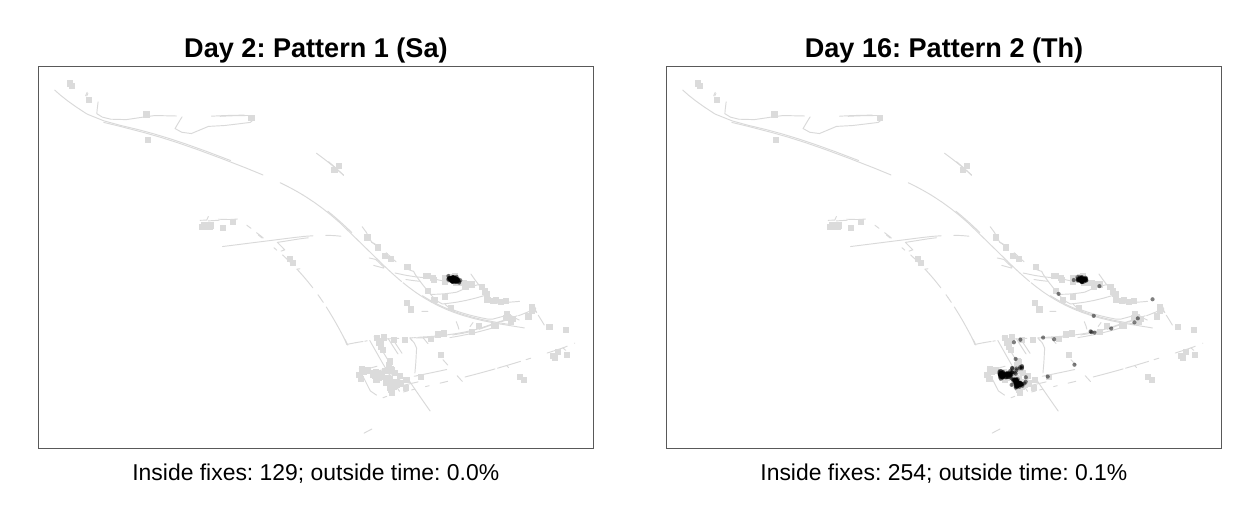}
\caption{Single-linkage clustering of consistency-adjusted full-day PN sequences using cutoff 0.15. Two main groups contain 11 and 8 days, and the remaining six days are singletons. Days 2 and 16 are representative members. Map panels show within-window GPS locations at perturbed positions in the protected display and the outside-time proportion.}\label{fig:clustering}
\end{figure}

The participant's 25 days form two recurring patterns and six singleton days (Figure~\ref{fig:clustering}). We computed the dwell-time--weighted edit dissimilarity of Section~\ref{subsec:clustering-trajectory} between the full-day entity sequences, prepared as described there, and applied single-linkage clustering with a cutoff of 0.15. Pattern~1 contains 11 days and Pattern~2 contains 8 days. The singleton days are days 1, 4, 5, 6, 9 and 24. On ten of the eleven Pattern-1 days, all within-window locations lie at a single site. On all eight Pattern-2 days, the locations lie at that site, at a second site, and along the roads between them. Four singleton days also divide their polygon time between these two sites. The clustering operates on the ordered entity sequences and not on these spatial distributions, so a similar distribution does not imply membership in the same cluster. Days 2 and 16 are shown as representative members of the two patterns. The map panels show the within-window GPS locations and the proportion of time spent outside the window, and they do not display the sequences themselves. Maps for all 25 days are provided in Appendix~\ref{supp:sec:application-linkages}.

The two patterns reflect mainly how each day's time is divided among entities, and less the order of visits. Clustering the days by the proportions of time they spend in each entity, which ignores the order, reproduces Pattern~1 and places six of the eight Pattern-2 days in one group with two of the singleton days. The partition is stable to the cutoff and to average linkage, and it is sensitive to the grouping of polygons. It is unchanged for single-linkage cutoffs between approximately 0.10 and 0.18, and average linkage reproduces it at its own cutoff, whereas complete linkage gives a partition that differs for some days. Across the distances at which nearby polygons are grouped, the number of daily groups ranges from 4 to 17. The loop threshold is 0.15 of a day. It is unrelated to the single-linkage cutoff, which is 0.15 on the dissimilarity scale. These comparisons are reported in Appendices~\ref{supp:sec:application-comparisons} and~\ref{supp:subsec:polygon_aggregation}.

The calendar supports a partial interpretation of the two patterns. All eight Pattern-2 days are weekdays, whereas Pattern~1 contains seven weekend days and four weekdays. Information on local events indicates that three of these four weekdays coincided with circumstances that may have affected usual activities, as discussed in Appendix~\ref{supp:sec:application-linkages}. Individual work schedules are not available, so we do not interpret the groups as workdays and non-workdays. Membership in a cluster means that the filtered entity sequences are close. Days 2 and 17, for example, have identical filtered sequences although their raw location traces differ, and the loop filter may have removed genuine short excursions. Membership does not establish that two days were behaviorally equivalent, and a singleton day is not, by itself, evidence of anomalous activity.

\begin{figure}[htbp]
\centering
\includegraphics[width=.95\linewidth]{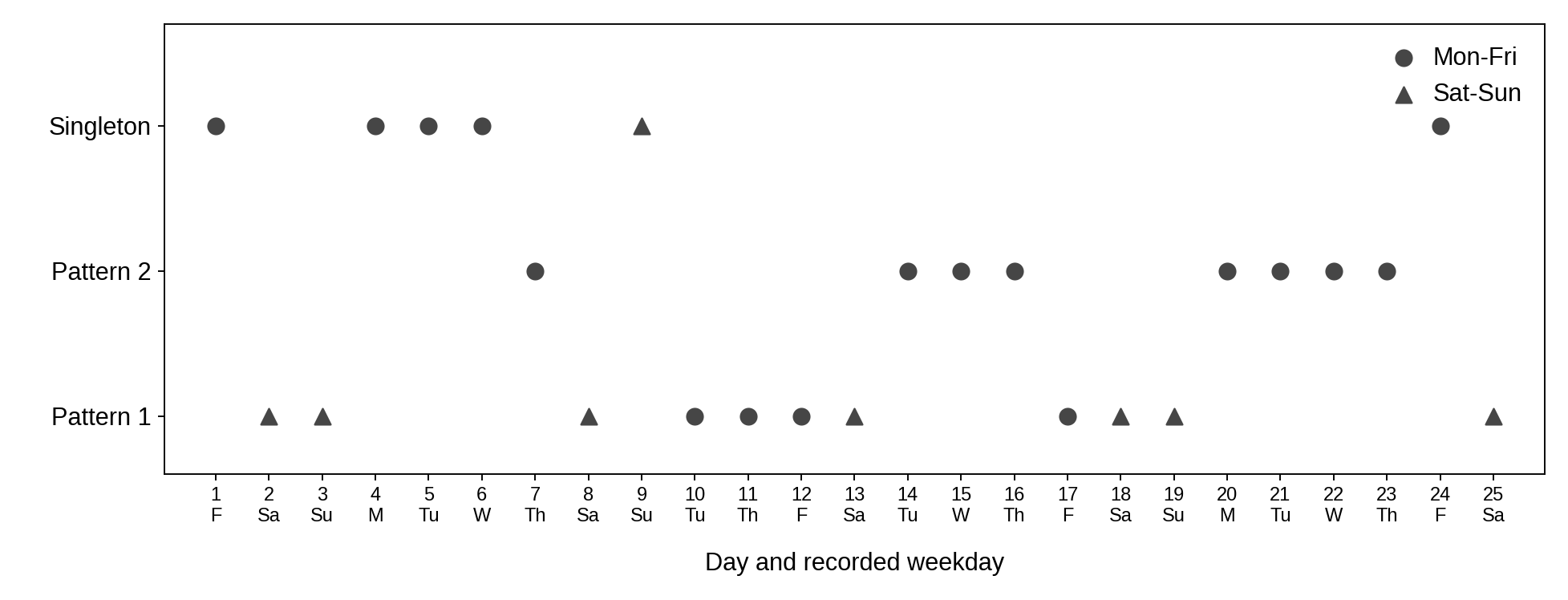}
\caption{Daily clustering labels for all 25 days, with weekday and weekend information. Patterns 1 and 2 contain 11 and 8 days, respectively, and the remaining six days form singleton clusters. Day indices enumerate the analysis days in temporal order and are not consecutive calendar dates.}\label{fig:patterns-calendar}
\end{figure}

Figure~\ref{fig:patterns-calendar} places these daily classifications in temporal order and shows their relationship to the recorded weekday and weekend labels. Five of the six singleton days occur among the first nine days. The daily trajectories of this participant may therefore not be identically distributed over the observation period, which is a further reason to regard the IID assumption of Theorem~\ref{thm:1} as a reference case.

\section{Conclusion and future research directions}\label{sec:conclusion}

The polygon--network activity space reports where a person's time is spent in the terms of a GIS map: the proportion of time $T_e$ in each polygon and on each road segment, and the smallest sets of polygons and of road segments that hold a given share of that time. Defining these sets separately for the two layers places anchor locations and travel corridors on comparable scales, although travel takes only about 5\% of a day. Around these targets we make several key contributions. The time-weighted estimator makes the proportions estimable from irregularly sampled GPS records. Its error bound (Theorem~\ref{thm:1}) shows what limits accuracy: the variance and the bias of entity assignment under positioning error, the sampling gaps at entries to and exits from an entity, and day-to-day variability. In our simulations, time weighting reduces the mean integrated squared error of the estimated proportions by an order of magnitude relative to equal weighting under irregular sampling. The map-augmented movement model describes a day as an ordered sequence of entities with dwell times. The dwell-time--weighted edit dissimilarity compares days on this description, so that days can be grouped into recurring patterns that reflect the order of visits as well as the allocation of time.

In the application, the estimated time in polygons concentrates in a small number of anchor locations, with ten polygons accounting for 90\% of it, and the selected road segments trace the travel corridors between them. The ranking of road segments is sensitive to how unobserved time at the start and end of a day is allocated. Clustering the daily entity sequences identifies two recurring activity patterns and six singleton days. Clustering the days by their time-use proportions alone reproduces most of this partition, so for this participant the two patterns differ mainly in how time is divided among entities and less in the order of visits.

The polygon--network activity space differs from kernel density and grid-based activity spaces in what it reports. Kernel density estimation and density ranking describe the spatial distribution of observed locations, and grid-based estimators measure time in raster cells. The polygon--network estimates apportion time to mapped polygons and road segments, and the composed activity space consists only of entities in which time is spent. The difference matters most for travel. People spend close to 90\% of their time indoors, most of it at home or at work, and about 5\% of it traveling \citep{klepeis2001nhaps,matz2014chaps2}. A ranking of locations or cells is thus dominated by the anchor locations and reaches the travel corridors only by enlarging the region. The enlarged region includes areas that were never visited, which overstates exposure to what those areas contain. In all simulation settings on two synthetic maps, the composed activity space captures more of the travel time between anchor locations than the kernel density and grid regions, and kernel density regions approach or exceed its share only with bandwidths at which they cover much of the map.

On other criteria the other methods do as well or better. Kernel density and grid regions capture slightly more of the time at anchor locations. A time-weighted kernel density estimate allocates time about as accurately as our estimator at the lower noise level, and at both noise levels on a map whose anchor polygons lie away from the roads. When polygons and road segments are ranked jointly, the ordinary grid is closer to the true activity space at coverage level 0.90 in a majority of settings, whereas the polygon--network activity spaces are closer at levels 0.95 and 0.99. The choice among these methods should follow from the scientific objective. The polygon--network activity space is suited to questions about time in mapped places and along the routes between them.

The application is an illustration for one participant. It does not characterize the study population, and the scientific questions of the parent study are left for future work. We have no external ground truth for this participant, such as verified visits or work schedules, so the cluster labels and the characterizations of locations are descriptive, and nearest-entity assignments near roads are estimated visits, not confirmed ones. The parent study is not named, because naming it would disclose the area in which its participants live.

The estimates depend on choices that we examine but do not eliminate. These are the spatial granularity of the polygon--network space, the weighting of unobserved time at the start and end of a day, which affects the road layer, and the grouping of polygons, the loop filter and the linkage criterion used in clustering. In the simulations, the sequence dissimilarity is more sensitive to GPS noise and irregular sampling than a time-weighted kernel density summary when day types differ in the places visited. The simulation comparisons use two synthetic maps, and the clustering comparison takes the number of day types as known.

The theory covers less than the analysis uses. Theorem~\ref{thm:1} assumes IID days, conditionally independent measurement errors, and an entity system chosen independently of the measurement errors. Appendix~\ref{supp:sec:dependence} relaxes the IID assumption under stationarity and summable covariance. Short-range dependence in GPS positioning errors remains outside the theorem, and there is no post-selection guarantee for a window and entity system derived from the same GPS records. The estimator applied to the data departs from the one covered by the theorem, as described in Section~\ref{sec:real-data}. Five of the six singleton days fall among the first nine days, which suggests that the participant's days may not be identically distributed. The error bound is not a confidence interval, and we provide no measure of uncertainty for the estimated proportions, activity spaces, or clusters.

Extensions follow from these limitations. Applying the framework to all participants in the study described in Section~\ref{sec:data} requires a polygon--network space suited to each purpose. For individual-level questions the space can be tailored to each participant's observed locations, whereas group-level comparisons need a shared space constructed from GIS data or specified at the design stage to target particular exposures, as discussed in Section~\ref{sec: mobility pattern}. Measures of uncertainty could be obtained from stochastic models that link built-environment attributes to GPS observations, in the spirit of map-matching and hidden-state trajectory models \citep{ranacheret-2016,newson2009hidden,lou2009map-matching}, so that measurement and model uncertainty propagate through time-use estimation, activity-space construction, and clustering. Population-level analogues of the time-use proportions and daily activity patterns would allow comparison across individuals and subgroups, and integration with contextual exposure assessment in health and social science research \citep{RN149,RN144,RN146}. The framework also expresses activity spaces in terms of the same GIS entities that network-oriented spatial statistics use \citep{NKDEBook,baddeley-et-2021}, which may help to connect the two areas.

\section*{Significance statement}
\leavevmode\par

Researchers in public health and the social sciences use smartphone location records to learn where people spend their days and what they encounter there. Most existing summaries describe regions of the plane, and regions large enough to include a person's routes also include areas that the person never visited. Our method reports how much of a person's time is spent in each mapped place and on each road segment, so the main places and the routes between them are identified and no other area is included. It accounts for the uneven timing of phone records, and we show how recording gaps, location error and day-to-day variation limit its accuracy. It also groups days with similar sequences of places and routes.

\section*{Data and code availability}
The GPS data cannot be shared, because they would disclose the locations of a study participant. The R and Python code for the simulation experiments, with the two synthetic maps and the daily time-of-day distributions of GPS timestamps from which the experiments draw their irregular sampling times, and the R code for the analysis of the GPS data are provided in a code archive that accompanies the article. For the same reason, the code for the analysis of the GPS data is provided without the GIS information of the study area and without the code that prepares the maps.

\section*{Funding}
H.~W. and Y.-C.~C. gratefully acknowledge the support of NSF DMS-2310578, NSF DMS-2141808 and NIH U24-AG072122. A.~D. gratefully acknowledges the support of NIH 1R01MH133488 and NIH 1R01MH131480. Sponsors had no role in the design of the study, the collection and analysis of data, the decision to publish, or the preparation of the manuscript.

\bibliographystyle{plainnat}

\appendix
\numberwithin{equation}{section}
\renewcommand{\thetable}{\thesection.\arabic{table}}
\renewcommand{\thefigure}{\thesection.\arabic{figure}}
\setcounter{table}{0}
\setcounter{figure}{0}

The appendices support the main text in four ways. Section~\ref{supp:sec:gps-issues} gives the rules used to construct the polygon--network (PN) space of the application, to assign GPS observations to entities and to prepare daily sequences for clustering, and it reports how the daily clustering changes with the grouping of polygons. Section~\ref{supp:sec:application-comparisons} reports additional results for the application: it compares the PN summaries with kernel density and grid summaries and reports the sensitivity of the daily clustering. Section~\ref{supp:simulationexperiments} evaluates the estimator, the activity spaces and the clustering against a known truth in simulation, including comparisons with kernel density and grid constructions (Sections~\ref{supp:sec:competitor-simulation} and~\ref{supp:sec:travel-simulation}). Section~\ref{supp:sec:proof} proves Theorem~\ref{thm:1}, and Sections~\ref{supp:sec:dependence}--\ref{supp:sec:scope} extend it to dependent days, to the weights used in the application and in the simulations, and to the preprocessing steps of the application.

\section{Construction of the polygon--network space and preprocessing}\label{supp:sec:gps-issues}
\setcounter{table}{0}\setcounter{figure}{0}

\subsection{Selection of the polygon--network space}

\begin{figure}[htbp]
	\centering
	\includegraphics[width=\linewidth]{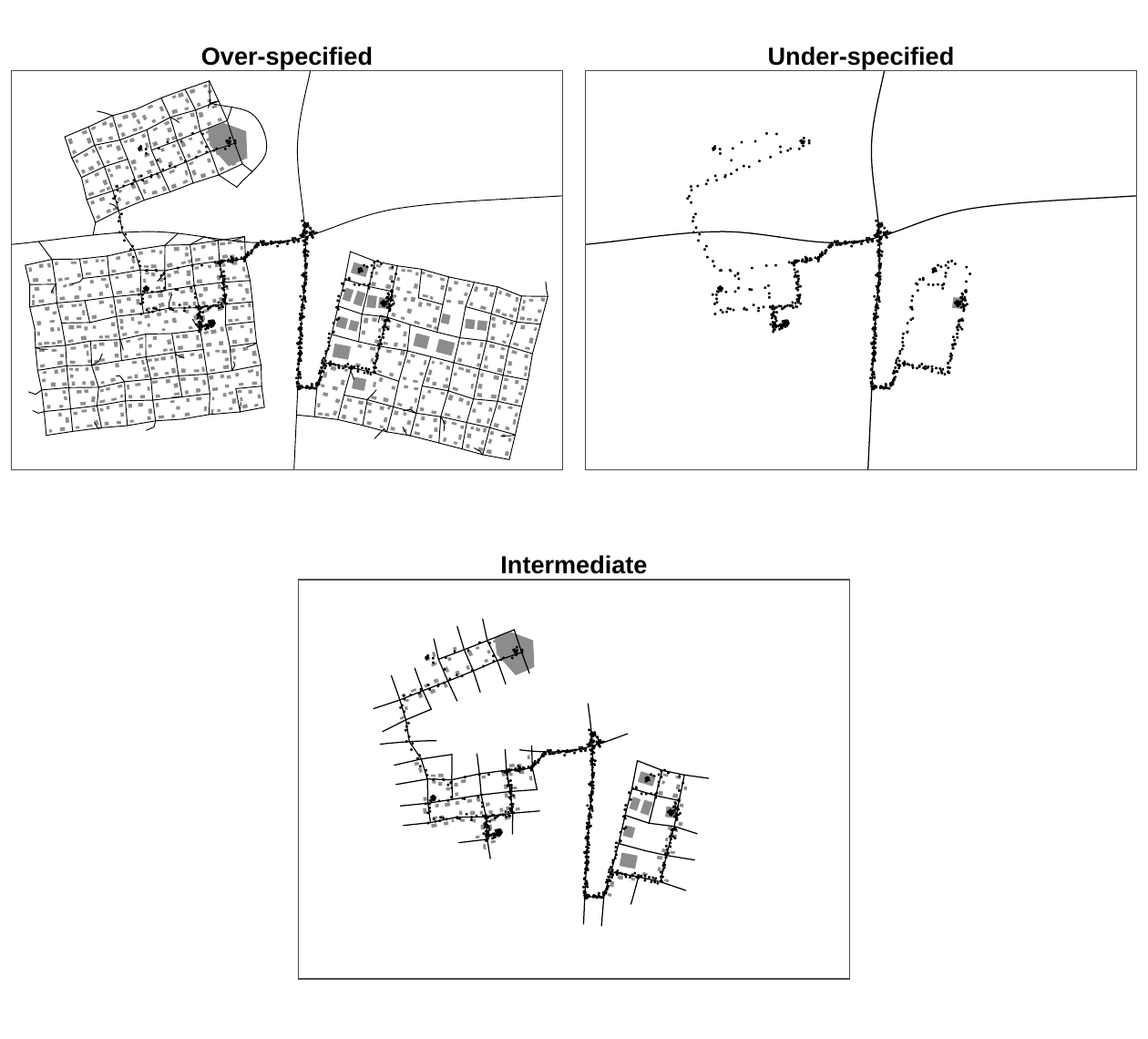}
\caption{Over-specified (top left), under-specified (top right), and intermediate (bottom) PN-space specifications relative to the GPS records, illustrated on a synthetic map with simulated GPS observations (points).}
	\label{supp:fig:dense_and_sparse}
\end{figure}

The PN space should contain the polygons and road segments that are relevant to routine activity, and the time spent outside the selected window should be recorded and reported rather than assumed negligible. Using the full GIS polygon--network (PN) feature set is feasible in rural regions, but often impractical in dense urban settings. Individuals spend little time near most entities of a dense PN space, so these entities increase storage, distance-calculation cost and computing time while reducing interpretability. Figure~\ref{supp:fig:dense_and_sparse} illustrates this trade-off on a synthetic map with simulated GPS observations: an over-specified PN space, an under-specified space that omits visited locations, and an intermediate space that captures the GPS trajectory. We delineate the PN space using two criteria: (1) we keep polygons and road segments covering most GPS locations and keep an explicit outside label before within-window conditioning, and (2) we remove road segments that lie entirely inside polygons. Together, these criteria balance computational tractability and interpretability.

Two limits of this selection should be stated. Figure~\ref{supp:fig:dense_and_sparse} concerns the omission of relevant locations, which differs from merging or subdividing the entities of a fixed support. It implies neither an optimal resolution nor invariance with respect to granularity, and Section~\ref{supp:sec:granularity-simulation} studies merging and subdivision separately in a simulation with coarse, reference and fine maps of the same support. In addition, the application relies on a window and an entity system derived from the same GPS records, and Theorem~\ref{thm:1} does not account for this selection. Section~\ref{supp:sec:scope} states what the theorem covers after such a selection.

\subsection{Pre-processing GIS data}\label{supp:subsec:GIS_info_select}

To focus analyses on the geographic context most relevant to human mobility, we define a compact observation window from the GPS observations. We then select road networks and polygons that intersect this region or lie within a small distance of the observed trajectories.

\subsubsection{Determining the observation window}

Let $(x_i,y_i)$ be the longitude and latitude of observation $i$, with the dwell-time weight $w_i \ge 0$. We define the observation window as the axis-aligned rectangle with side length $\theta$ (in degrees) that maximizes the total weight $\sum_i w_i$ of the points that it contains. Because the complete data set may not fit within a single $\theta \times \theta$ window, we approximate this maximizer by grid search, computing weighted point totals on a fine spatial lattice.

The size of the window and the resolution of the lattice are not reported, to protect the privacy of the participant. Of the 7,218 observations for the 25 days, 6,832 lie in this window. Using full-day weights computed before exclusion, mean outside-window time is 2.4596\%, with a maximum of 30.0541\% on one day. Accordingly, outside time is not assumed negligible. We keep an outside label for full-day clustering and condition daily profiles on their within-window time for the spatial comparisons.

\subsubsection{Selecting the road network}
The road layer consists of every segment of the arterial and residential road classes within the observation window, except the segments that lie entirely inside polygons. These classes lie within $d_0=150\,\text{m}$ of 98.8\% of the GPS observations (Table~\ref{supp:tab:coverageproportions}). We select whole road classes because the rule used for polygons (Section~\ref{supp:sec:polygon-selection}), which keeps only the polygons visited by the participant, is problematic for road segments. Consecutive GPS observations are separated by gaps in time, so a road segment that the participant traveled may contain no observation, and keeping only the segments with at least one observation would produce a disconnected road network.

OpenStreetMap (OSM) road geometries were extracted within the study-area bounding box for several road-network definitions to assess the trade-off between GPS coverage and network sparsity:

\begin{itemize}
	\item Primary/secondary only: \{primary, secondary\}
	\item Arterial set: \{motorway, trunk, primary, secondary, tertiary\}
	\item Arterial--local mix: \{motorway, trunk, primary, secondary, tertiary, residential\}
	\item All classes: \{highway = *\}
\end{itemize}

For each network, we computed the minimum distance from each GPS observation to the nearest road segment and defined coverage as the share of observations within $d_0=150\,\text{m}$ of the network. Distances were calculated in geographic degrees, with the threshold converted from metres. Coverage proportions are reported in Table \ref{supp:tab:coverageproportions}. The arterial--local mix provides near-complete coverage without the large density increase from including all minor paths, and it was used in the subsequent analyses.

\begin{table}
\begin{center}
	\begin{tabular}{c c c c}
		\hline
		Primary/secondary only & Arterial set & Arterial--local mix & All classes \\
		\hline
		0.647 & 0.655 & 0.988 & 1.000 \\
		\hline
	\end{tabular}
    \caption{Coverage proportions of road types.}
    \label{supp:tab:coverageproportions}
\end{center}
\end{table}

\subsubsection{Selecting the spatial polygons}\label{supp:sec:polygon-selection}

To reduce non-informative spatial features, we limited the polygons to those near observed mobility traces. We computed point--polygon distances, assigned each GPS observation to its nearest polygon, and kept the unique polygons whose minimum distance to any point was $\le d_0=150\,\text{m}$, converted to geographic degrees as for the road network. This yields a smaller, tractable set of candidate structures plausibly associated with visited locations.

\begin{figure}[htbp]
	\centering
	\includegraphics[width=\linewidth]{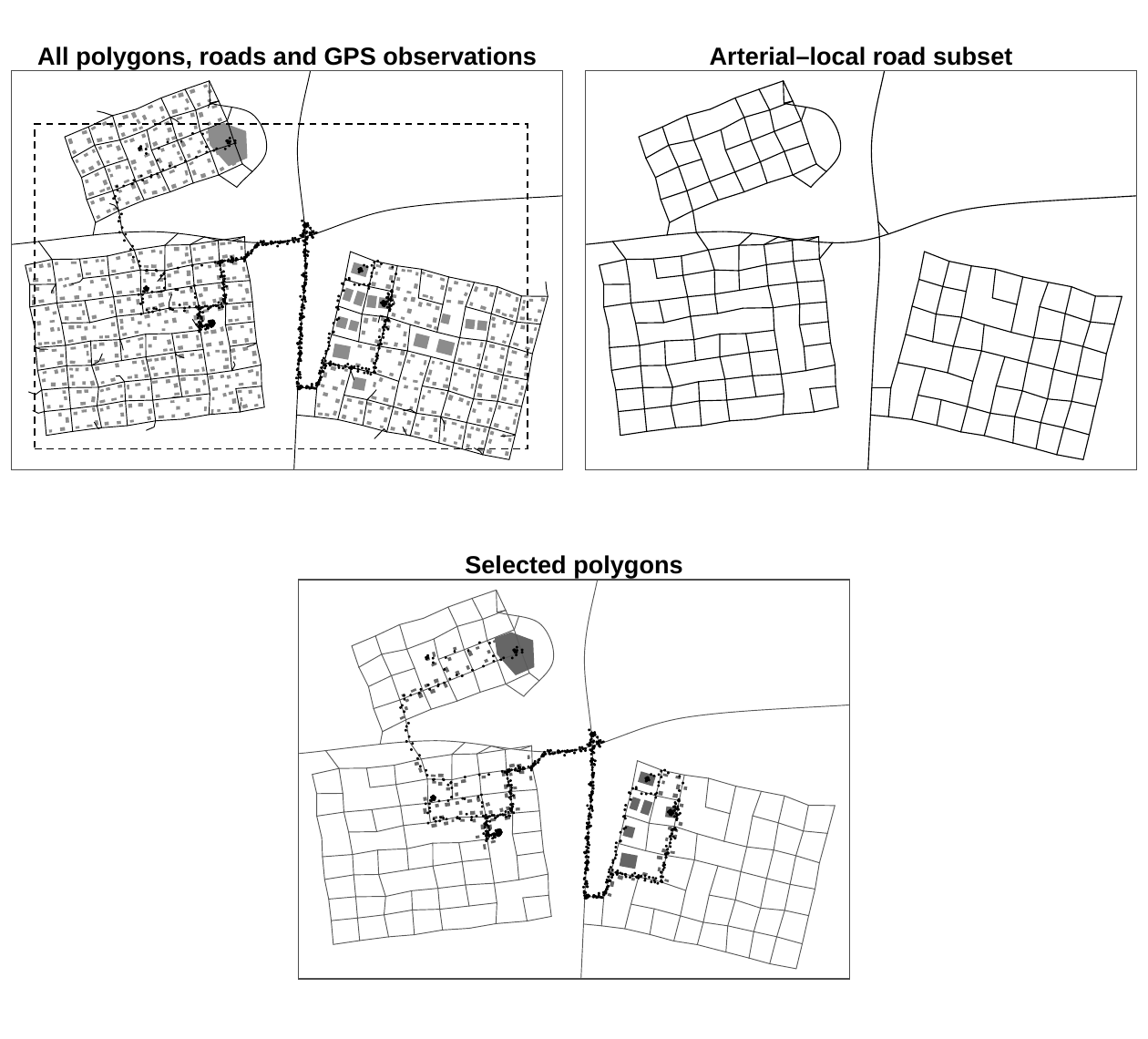}
	\caption{GIS selection steps used to define the application PN space, illustrated on a synthetic map with simulated GPS observations.}
	\label{supp:fig:gis_selection_triptych}
\end{figure}

Figure~\ref{supp:fig:gis_selection_triptych} illustrates the process on a synthetic map with simulated GPS observations. The top-left panel shows all polygons, road segments, and GPS observations, with the observation window as a dashed rectangle. The top-right panel shows the arterial--local road subset, which keeps nearly all observations within $d_0$ of the network while limiting density. The bottom panel shows the selected polygons overlaid with the road network and GPS observations.

\subsubsection{Aggregating the spatial polygons}\label{supp:subsec:polygon_aggregation}

In high-density residential areas, polygons such as those of individual buildings are often small and adjacent. Matching GPS points to individual polygons can fragment dwell-time estimates: GPS noise may cause consecutive observations within one functional place (e.g., a housing complex) to alternate between neighboring polygons, spreading residence time across multiple polygons and obscuring activity patterns.

To reduce this effect, we group nearby polygons into aggregated polygons for sequence clustering and for the sensitivity analyses of Sections~\ref{supp:sec:near-road} and~\ref{supp:sec:sensitivity}. The time-use maps use individual polygons. We cluster polygon centroids using single-linkage hierarchical clustering and merge polygons whose centroids are within a chosen distance threshold, grouping structures likely to represent one functional location.

 The primary polygon grouping uses a centroid single-linkage cutoff $D=0.001^\circ$. The threshold is expressed in geographic degrees, so its metric length differs between the east--west and north--south directions. For this reason, we report the degree threshold and assess the sensitivity to $D\in\{0,0.0005,0.001,0.0015,0.002\}$ degrees. Under the same consistency-adjusted assignment and clustering rules, these choices yield 17, 10, 8, 7 and 4 daily groups. Adjusted Rand indices relative to the primary partition are 0.526, 0.886, 1, 0.935 and 0.199. This sensitivity motivates selecting entities by scientific interpretation and holding the representation fixed, rather than claiming invariance to grouping.

\subsubsection{Within-window and layer-specific targets}\label{supp:sec:regional-targets}

The time-use maps of the application estimate the mean of the daily within-window time profiles, normalized afterwards within the polygon layer or the road layer. Let $\widehat T_{e,i}$ be the daily entity weight obtained from the full-day timestamps, and $\widehat Q_i$ its sum over inside-window entities. We calculate
\[
\widehat p_e=\frac1n\sum_{i=1}^n\frac{\widehat T_{e,i}}{\widehat Q_i},\qquad
\widehat p_e^{J}=\frac{\widehat p_e}{\sum_{f\in J}\widehat p_f},
\quad J\in\{\mathcal A,\mathcal L\}.
\]
Let $T_{e,i}$ denote the proportion of day $i$ spent in entity $e$, and let $Q_i$ denote the proportion of day $i$ spent inside the window. The population analogue is $\E(T_{e,i}/Q_i)$ followed by normalization of that mean within a layer, not $\E T_{e,i}/\E Q_i$. This target is well defined for every day, because the daily window masses are all positive (minimum estimated mass 0.69946). Days with zero road time are kept, because conditioning on road time each day would be undefined for seven days and excluding those days would alter the target. Full-day clustering keeps the outside label. A separate comparison of within-window clustering uses exactly the same records within the window as the kernel density estimation (KDE) and grid methods. Theorem~\ref{thm:1} does not cover data-selected windows, neighbor-coupled assignments (Section~\ref{supp:subsec:assignment-adjustment}), or these ratio targets. Sections~\ref{supp:sec:sensitivity} and~\ref{supp:sec:scope} give transfer bounds for the weights and for the adjusted assignments (Proposition~\ref{supp:prop:weights} and Eq.~\eqref{supp:eq:adjust}), and they state the conditions that a transfer to the ratio targets would require.

\subsection{Adjusting entity assignments for borderline GPS observations}
\label{supp:subsec:assignment-adjustment}

When applying the procedure to GPS data, observations near boundaries between polygons (e.g., building footprints) and adjacent road segments are often misassigned under the nearest-entity rule due to positioning error, geometric mismatch, or map-matching. In high-frequency data, this can create implausible oscillations (polygon $\rightarrow$ road $\rightarrow$ polygon) even when the person is stationary.

These local misclassifications distort time-allocation estimates: a single noisy middle point between two consistent labels inflates inferred road time and reduces polygon time, with larger effects for small entities and over long windows. Because direct polygon--road--polygon transitions within a few records are relatively rare, such patterns are more plausibly noise than true movement, especially where GPS accuracy is poor (e.g., urban canyons).

For the application, the observations are visited in temporal order. An observation is eligible only when it and its two neighbors, the preceding and the following observation, lie inside the observation window and belong to the same day. If the neighboring assigned \emph{types} agree (polygon or road) and differ from the middle type, the middle observation changes to that type when its distance from the nearest entity of the destination type is below $0.0003^\circ$. Its nearest destination-type entity ID is kept. The neighboring IDs do not need to agree. Updates are sequential, so this is a local heuristic with potentially propagated dependence. Outside labels and day endpoints are not updated. The simulation uses a simultaneous version of the type-based rule, with reassignment distance $2\sigma$. Neither version requires the two neighbors to be assigned to the same entity.

The difference between the adjusted and the unadjusted estimators is bounded by the weighted proportion of changed labels, as stated in Eq.~\eqref{supp:eq:adjust} of Section~\ref{supp:sec:scope}. The baseline theorem can then be transferred with an additional changed-weight term without assuming adjusted labels are conditionally independent. In the consistency-adjusted individual-polygon application, 181 assignments change and the bound is 0.018003 (1.8003 percentage points). This is a deterministic comparison bound, not an estimate of the actual assignment error or a proof of uniform improvement.
 
\subsection{Pre-processing loops in pattern clustering}\label{supp:sec:loop-filter}

Positioning noise can create brief oscillations (``jitter loops'') of the form \((e,f_1,\ldots,f_g,e)\), where the intermediate entities have negligible duration. For example, an individual is truly at home (\(\mathrm{P1}\)) from midnight to 11 a.m., but a transient assignment error assigns the 09:00 GPS record to the road segment \(\mathrm{S2}\), producing \(\mathrm{P1}\rightarrow\mathrm{S2}\rightarrow\mathrm{P1}\). The records at 08:57, 09:00 and 09:03 are matched to \(\mathrm{P1}\), \(\mathrm{S2}\) and \(\mathrm{P1}\). With timestamp weighting, the corresponding action-vector fragment and dwell-time proportions are
\[
(\mathrm{P1},\mathrm{S2},\mathrm{P1}),
\qquad
(359/960,\,1/480,\,79/960),
\]
so the middle state \(\mathrm{S2}\) lasts only \(1/480\) of a day and is bracketed by the same entity, forming a jitter loop.

Given a tolerance $\tau>0$, we collapse a repeated-entity fragment $(e,f_1,\ldots,f_g,e)$ when the sum of the \emph{intervening dwell shares}, rather than the entity labels, is below the threshold, transferring that time to the entity $e$. The filter is applied for sequence clustering only, and not for time-use estimation. The two thresholds used in this work serve different purposes. The simulations use $\tau=1/96$ day unless stated otherwise, which removes brief oscillations. The application uses $\tau=0.15$ day, which also removes genuine excursions, so that days are compared by their main sequence of locations. Both values are preprocessing choices, and the filter is not an automatic noise classifier.

\clearpage
\section{Additional results for the application}\label{supp:sec:application-comparisons}
\setcounter{table}{0}\setcounter{figure}{0}

This section reports results for the application that complement Section~\ref{sec:real-data}: the display used for the maps, the comparison of the PN activity spaces with kernel density and grid activity spaces, the clustering of the days under other summaries and other linkages, the maps of all 25 days, and the support of the data for the polygon assignments near roads.

\subsection{Privacy-preserving display of application maps}\label{supp:sec:privacy-display}
\label{supp:app:privacy_rendering}

Our analyses use high-resolution spatial data (road geometry, polygon boundaries, and GPS observations) that can remain identifiable even without addresses or place names. For this reason, we draw every figure of the application in a protected display. The protection applies only to the figures. The estimation inputs, entity boundaries, observation assignments, and the resulting time-use and activity-space estimates are computed from the original data.

The protected display combines the following operations. Only the polygons and road segments with a positive estimated time share are drawn. No other polygons or roads are shown, and the outline of the observation window is not drawn. All displayed layers are mapped by one common random transformation, which combines a smooth random non-linear deformation with an undisclosed change of orientation, scale and aspect. The same transformation is used in every figure, so the figures can be compared with each other, but distances, angles and directions in the figures are not those of the study area. The displayed GPS locations are perturbed by independent random displacements before the transformation. Each observation receives a single perturbation that is used in every figure, so the figures cannot be combined to average the perturbations out. Polygons are shown as squares of equal size centered at slightly perturbed centroid locations. Feature IDs are preserved to link the squares to the estimated time-use proportions and activity-space membership. The grid and KDE activity spaces of Section~\ref{supp:sec:application-kde-grid} are drawn as smoothed outlines rather than as cells of the computational lattice, and road segments and outlines that reach the edge of the observation window are shortened there by random amounts. The maps carry no coordinates, scale bars, basemap labels, street or place names. The parameters of these random operations are not disclosed.

The figures that illustrate the polygon--network representation (Figure~\ref{fig:map}), the selection of the PN space and of the GIS layers (Figures~\ref{supp:fig:dense_and_sparse} and~\ref{supp:fig:gis_selection_triptych}) and the data-generating mechanism (Figure~\ref{supp:fig:DGP}) are drawn on synthetic maps. The protected display reduces the risk of identifying the study area, but it is not a formal anonymity guarantee. For this reason, the GPS data and the GIS layers of the study area are not shared.

\subsection{Comparison with kernel density and grid activity spaces}\label{supp:sec:application-kde-grid}

\begin{figure}[htbp]
\centering
\includegraphics[width=\linewidth]{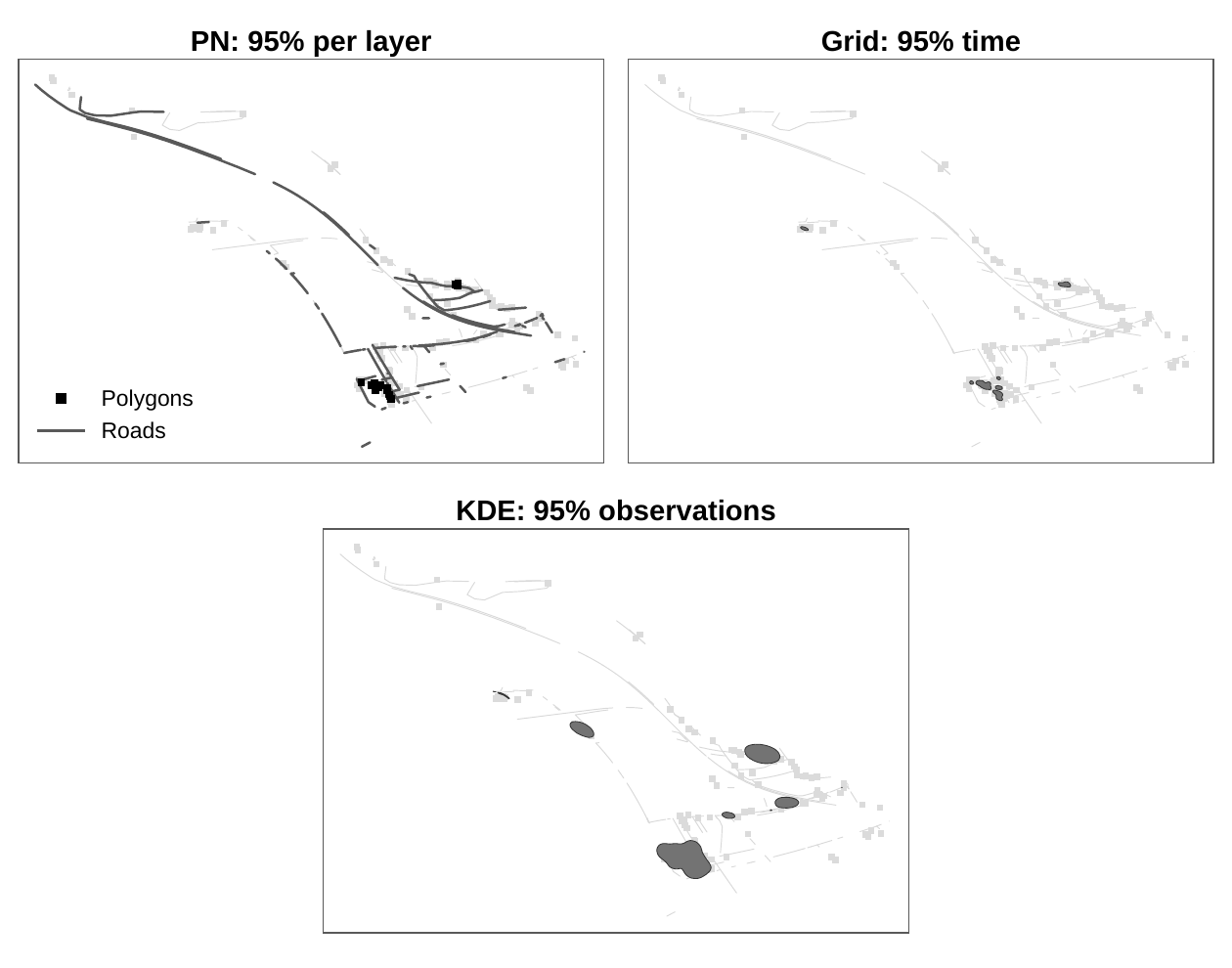}
\caption{Nominal 95\% activity-space comparison across PN, grid, and KDE representations, in the protected display of Section~\ref{supp:app:privacy_rendering}. Light symbols mark the polygons and road segments with a positive time share. Grid and KDE sets are drawn as smoothed outlines.}\label{supp:fig:baseline-spaces}
\end{figure}

On the application data, the PN, KDE and grid constructions summarize the same 6,832 within-window records in different terms. PN provides an explicit decomposition into anchor locations and travel corridors, while KDE and grid representations provide continuous spatial or cell-based summaries. Without ground-truth activity labels, these comparisons show differences in representation rather than comparative accuracy, and this limit applies to every comparison of this section. Section~\ref{supp:sec:competitor-simulation} compares the same constructions with a known time allocation in simulation. Figure~\ref{supp:fig:baseline-spaces} shows the nominal 95\% comparison, and Figures~\ref{supp:fig:comparison-90} and~\ref{supp:fig:comparison-99} show the 90\% and 99\% comparisons.

The competitors are ordinary, unweighted KDE followed by density ranking from \citet{chen2020measuring}, and the ordinary and conservative grid time-use estimators of \citet{Adrianpaper}. In the PN representation, polygon and road entities are ranked by estimated time share (conditional within each layer). The grid uses square cells of side 50 m. The ordinary grid estimator gives each observation half of the time between the preceding and the following observation and adds these times within each cell. The conservative grid estimator credits the time between two consecutive observations to a cell only when both observations fall in that cell. For both estimators, the cell times of each day are normalized to sum to one within the window and then averaged over days. The grid representation ranks cells by this time mass, and the KDE representation ranks locations by fitted observation density.

\subsubsection{Ordinary KDE and density ranking}

With the same $N=6832$ inside-window locations for every method, the fitted density is $\widehat f_h(x)=N^{-1}\sum_{j=1}^{N}h^{-2}K((x-X_j)/h)$, where $X_1,\ldots,X_N$ are the pooled locations, $K$ is the kernel and $h$ is the bandwidth. Its empirical density rank is
\[
\widehat\alpha(x)=\frac1N\sum_{j=1}^{N}\ind\{\widehat f_h(X_j)\le\widehat f_h(x)\}.
\]
The density-ranking level set at nominal coverage $\gamma$ is evaluated as $\{x:\widehat\alpha(x)\ge1-\gamma\}$ on a 25 m numerical grid, restricted to the observation window. The primary kernel is quartic with $h=200$ m. Quartic 100/400 m and Gaussian 200 m alternatives assess the sensitivity to the bandwidth and to the kernel. The implementation is unweighted: timestamp weights are used only to evaluate the resulting level set's time coverage. We do not claim to reproduce persistent-homology summaries from that paper.

\begin{figure}[htbp]
\centering
\includegraphics[width=\linewidth]{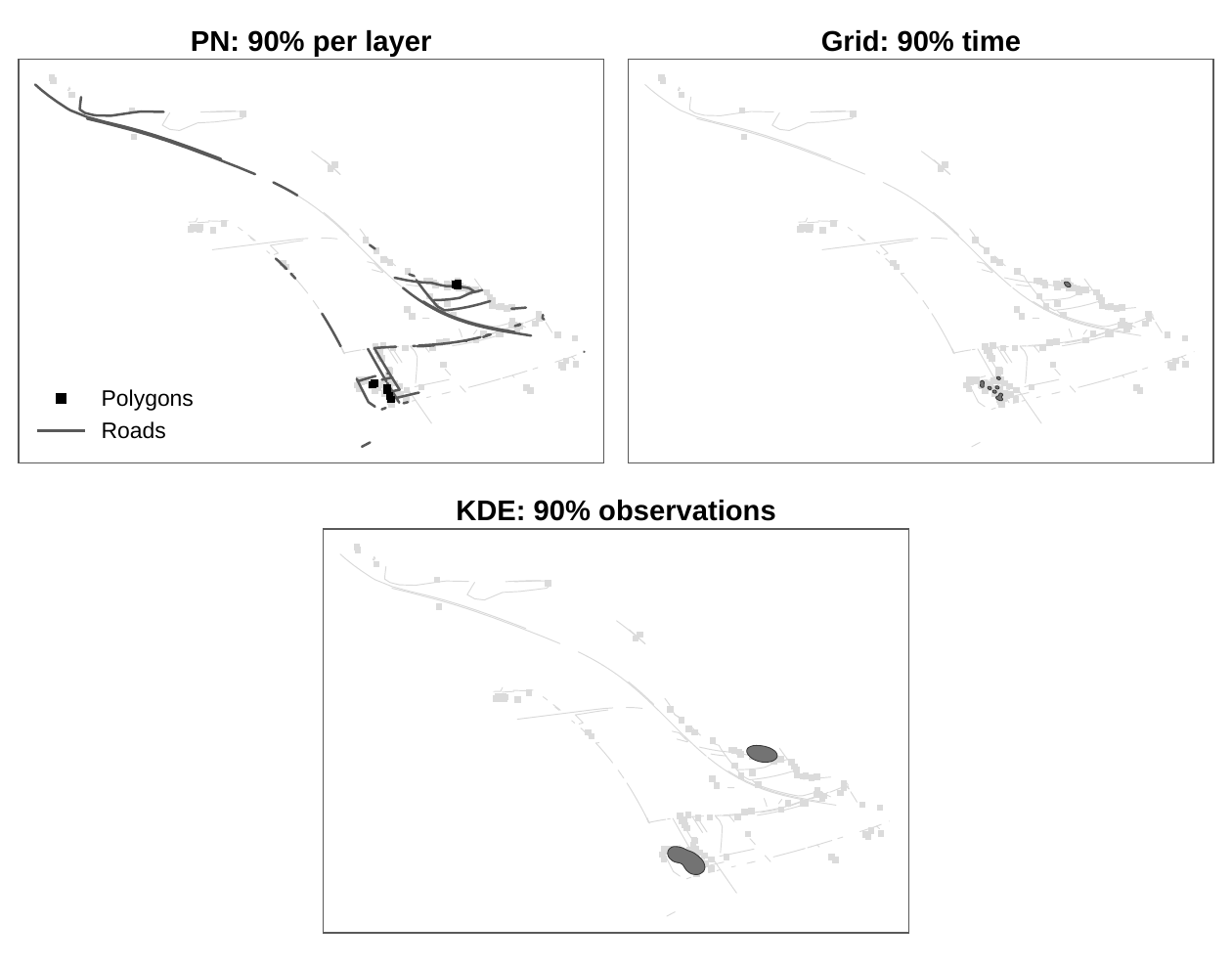}
\caption{Nominal 90\% activity-space comparison across PN, grid, and KDE representations, drawn as in Figure~\ref{supp:fig:baseline-spaces}.}\label{supp:fig:comparison-90}
\end{figure}

\begin{figure}[htbp]
\centering
\includegraphics[width=\linewidth]{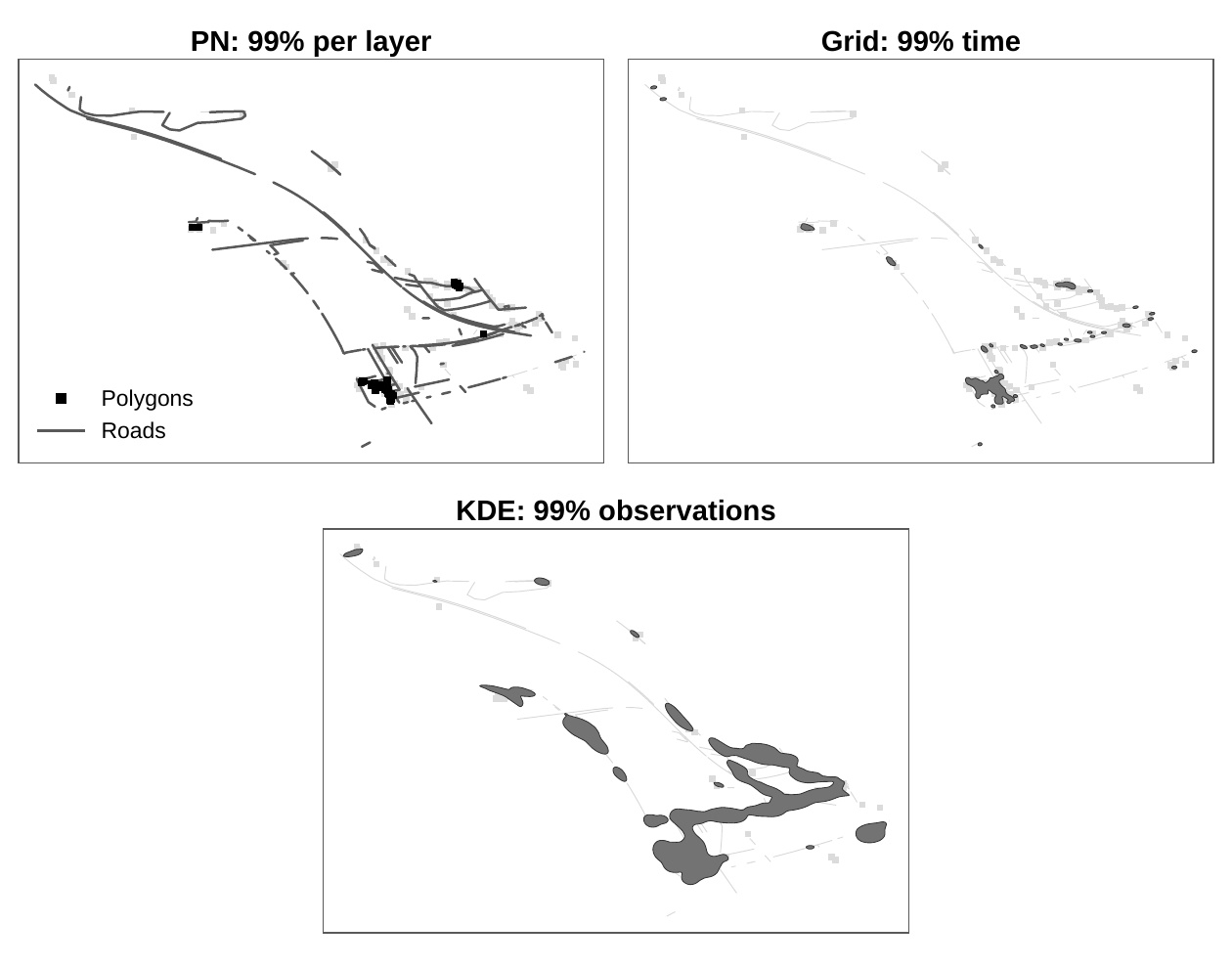}
\caption{Nominal 99\% activity-space comparison across PN, grid, and KDE representations, drawn as in Figure~\ref{supp:fig:baseline-spaces}.}\label{supp:fig:comparison-99}
\end{figure}

\begin{figure}[htbp]
\par\smallskip
\centering
\includegraphics[width=.8\linewidth]{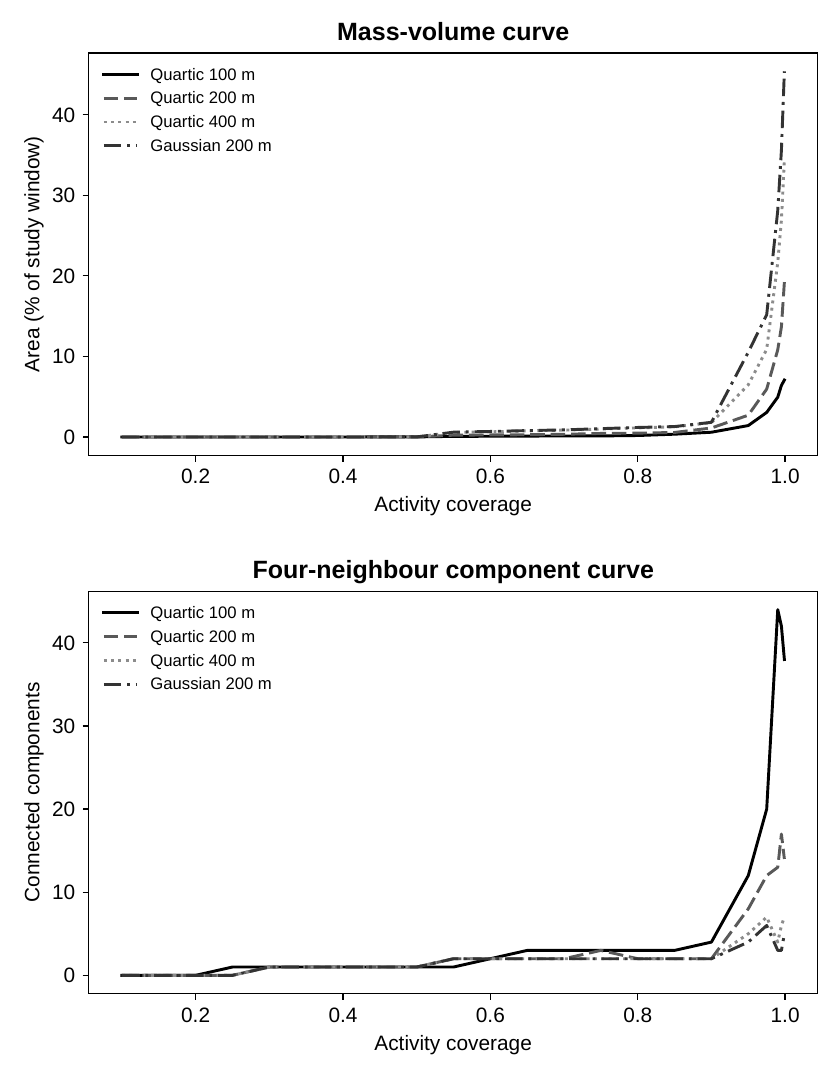}
\caption{KDE sensitivity diagnostics: area of the density-ranking level sets as a percentage of the area of the observation window (top) and number of four-neighbor components (bottom), against nominal coverage.}\label{supp:fig:kde-sensitivity}
\end{figure}

The nominal coverage of a density-ranking level set refers to records and not to time. The level sets at nominal coverage 0.90, 0.95 and 0.99 have mean daily time coverage 0.9586, 0.9869 and 0.9973, occupy 1.12\%, 2.71\% and 10.82\% of the window area, and consist of 2, 8 and 13 components (Table~\ref{supp:tab:kde-comparison}). Figures~\ref{supp:fig:comparison-90} and~\ref{supp:fig:comparison-99} compare the corresponding PN, grid and KDE sets at 0.90 and 0.99. Figure~\ref{supp:fig:kde-sensitivity} shows the sensitivity of KDE-derived summaries to the bandwidth and kernel choice.

\begin{table}[!htbp]
\centering
\begin{tabular}{rrrr}\toprule
Nominal coverage & Area (\% of window) & Components & Mean daily time coverage\\\midrule
0.90 & 1.12 & 2 & 0.9586\\
0.95 & 2.71 & 8 & 0.9869\\
0.99 & 10.82 & 13 & 0.9973\\\bottomrule
\end{tabular}
\caption{Quartic 200 m KDE density-ranking level sets. Area, as a percentage of the area of the observation window, and four-neighbor components are numerical grid summaries. Time coverage is evaluated separately using the daily window-conditional time weights. These are different quantities from nominal observation coverage.}\label{supp:tab:kde-comparison}
\end{table}

\subsection{Alternative daily clustering summaries}\label{supp:sec:clustering-comparators}

The comparisons of this subsection indicate that the time allocation across entities carries most of the separation between the two patterns of the main text, and that the order of visits affects the classification of four days. As descriptive comparators, we cluster daily KDE surfaces and ordinary grid time distributions using the Hellinger dissimilarity, $\{\frac12\sum_g(\sqrt{p_g}-\sqrt{q_g})^2\}^{1/2}$, where $p_g$ and $q_g$ are the masses that the two days assign to cell $g$ of a common evaluation support. This is our comparison construction, not a clustering method attributed to \citet{chen2020measuring} or \citet{Adrianpaper}. We also restrict PN sequences to the same 6,832 within-window observations to distinguish representation from support differences. To separate the information in the order of visits from that in the time allocation, we also cluster the daily PN time-use profiles (the share of each day's time allocated to each entity) over the same observations with the Hellinger dissimilarity. This summary uses the PN representation but not the order of visits, as in the simulation diagnostic of Section~\ref{supp:sec:competitor-simulation}. Single, average and complete linkage are compared for $k=2,\ldots,8$ groups. Table~\ref{supp:tab:clustering-comparators} reports the single-linkage comparison at $k=8$.

\begin{table}[!htbp]
\centering
\begin{tabular}{lrrr}\toprule
Representation & ARI to window PN & Silhouette & Singletons\\\midrule
PN, within window & 1.000 & 0.604 & 6\\
Daily KDE, Hellinger & 0.672 & 0.424 & 6\\
Daily grid, Hellinger & 0.807 & 0.344 & 4\\
Daily PN profiles, Hellinger & 0.942 & 0.468 & 5\\\bottomrule
\end{tabular}
\caption{Descriptive single-linkage comparisons at $k=8$. The adjusted Rand index (ARI) measures agreement with the common-window PN partition, not accuracy. Silhouettes are computed within each method's own dissimilarity and do not provide a common-scale superiority test. Full-day versus common-window PN has ARI 0.852, showing that support choice also matters. The PN-profile row uses the time allocation of the first row without the order of visits.}\label{supp:tab:clustering-comparators}
\end{table}

The profile partition is close to the sequence partition. At $k=8$ the two share the 12-day group, one day of the 7-day group becomes a singleton, and two singleton days form a pair (ARI 0.942). Across the three linkages and $k=2,\ldots,8$, the ARI ranges from 0.69 to 1.00. For full days with the outside label, the profile partition with eight groups reproduces Pattern~1 of the main text, places six of the eight Pattern-2 days in one group with two of the singleton days, and leaves the other two Pattern-2 days as singletons (ARI 0.783 with the partition of the main text).

\subsection{Linkages, daily displays and calendar interpretation}\label{supp:sec:application-linkages}

\begin{figure}[htbp]
\centering
\includegraphics[width=\linewidth]{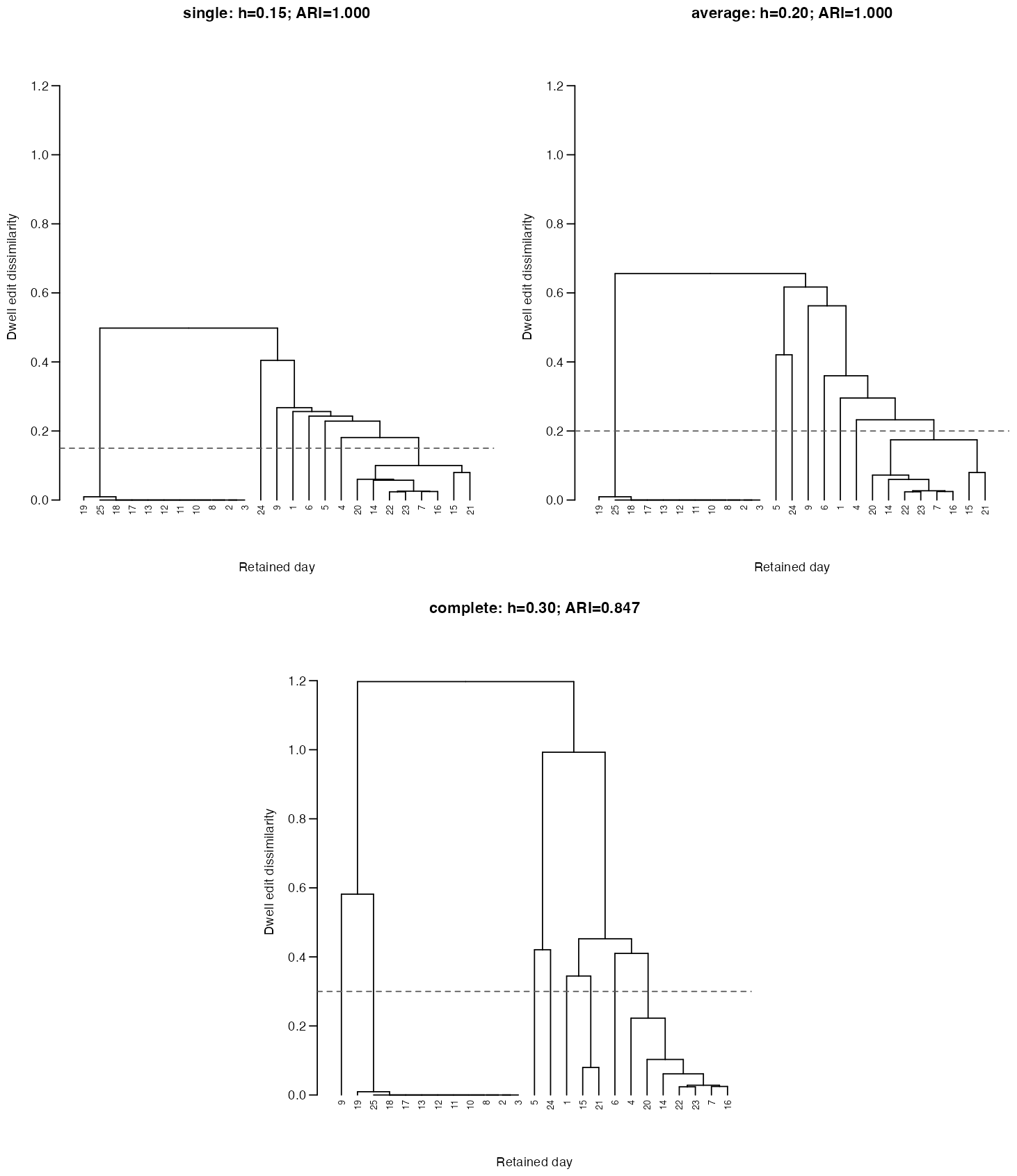}
\caption{Linkage-specific cutoffs for single, average and complete linkage, computed from the same consistency-adjusted dissimilarity matrix.}\label{supp:fig:linkage-sensitivity}
\end{figure}

Single and average linkage give the same primary partition at their respective cutoffs, and complete linkage changes it only for the Pattern-2 days and the singleton day~4. For the consistency-adjusted full-day PN sequences, single linkage at 0.15 and average linkage at 0.20 give the same partition. Their unchanged-partition height ranges are approximately $[0.09984,0.18104)$ and $[0.17438,0.23234)$, respectively. Complete linkage at 0.30 gives eight groups and has ARI 0.847 to the primary partition. Its maximum attainable agreement across all cuts is 0.895 with nine groups. This maximum is a descriptive agreement diagnostic, not a validated choice of cutoff. Linkage-specific thresholds do not remove this remaining sensitivity. Figure~\ref{supp:fig:linkage-sensitivity} displays the linkage-specific cutoffs for the same consistency-adjusted dissimilarity matrix.

The three linkages express different notions of similarity between two groups of days: the minimum, mean, and maximum pairwise dissimilarity, respectively. Single linkage emphasizes connectivity through locally similar daily trajectories, matching our exploratory aim of describing recurring activity configurations with day-to-day variation. It does not require every pair of days in a group to be similar and can produce chaining. Average linkage is less influenced by a single close pair. Complete linkage emphasizes the most dissimilar pair and may separate days sharing anchor locations but differing in routes or additional visits, so it assesses within-group homogeneity. The objects clustered are days, so homogeneity refers to trajectory dissimilarity, not to the geographic compactness of GPS locations.

The complete-linkage difference is concentrated in Pattern~2: six of its eight days are grouped with day~4, while days~15 and~21 form a separate group. The maximum pairwise dissimilarity within the eight-day Pattern-2 group is 0.261, below the complete-linkage cutoff of 0.30. However, day~4 first joins the six-day subgroup at height 0.222. Its dissimilarity to day~15 is 0.384, preventing their subsequent merger below 0.30. The observed difference reflects the maximum-pair criterion together with the sequence of agglomerations. At the single-linkage cutoff of 0.15, day~21 is the only neighbor connecting day~15 to the other Pattern-2 days. The agreement with the average linkage therefore does not rule out chaining.

Without verified daily activity labels, these comparisons describe how the primary grouping changes under different notions of similarity. They do not establish that complete linkage separates true patterns incorrectly, or that it is overly sensitive to brief excursions or measurement error.

The primary partition contains 11 Pattern-1 days, 8 Pattern-2 days, and six singleton days: 1, 4, 5, 6, 9 and 24. Days 2 and 17 have the same sequence after the 0.15-day loop filter. This explains their grouping without stating that their raw trajectories are identical. All days, including all singletons, are shown below. Pattern 2 occurs on eight weekdays. Pattern 1 occurs on four weekdays and seven weekend days. Of the six singleton days, five are weekdays and one is a weekend day. We do not infer employment schedules from these labels.

We reviewed information on local events during the observation period and found that three of the four Pattern-1 weekdays coincided with circumstances that may have affected usual activities. This offers a plausible explanation for some weekday occurrences of Pattern~1, but does not establish causation or verify the participant's work schedule. Contextual information was not used to construct the clusters. Identifying details of these circumstances are withheld to protect confidentiality.

\begin{figure}[htbp]
\centering
\includegraphics[width=.98\linewidth]{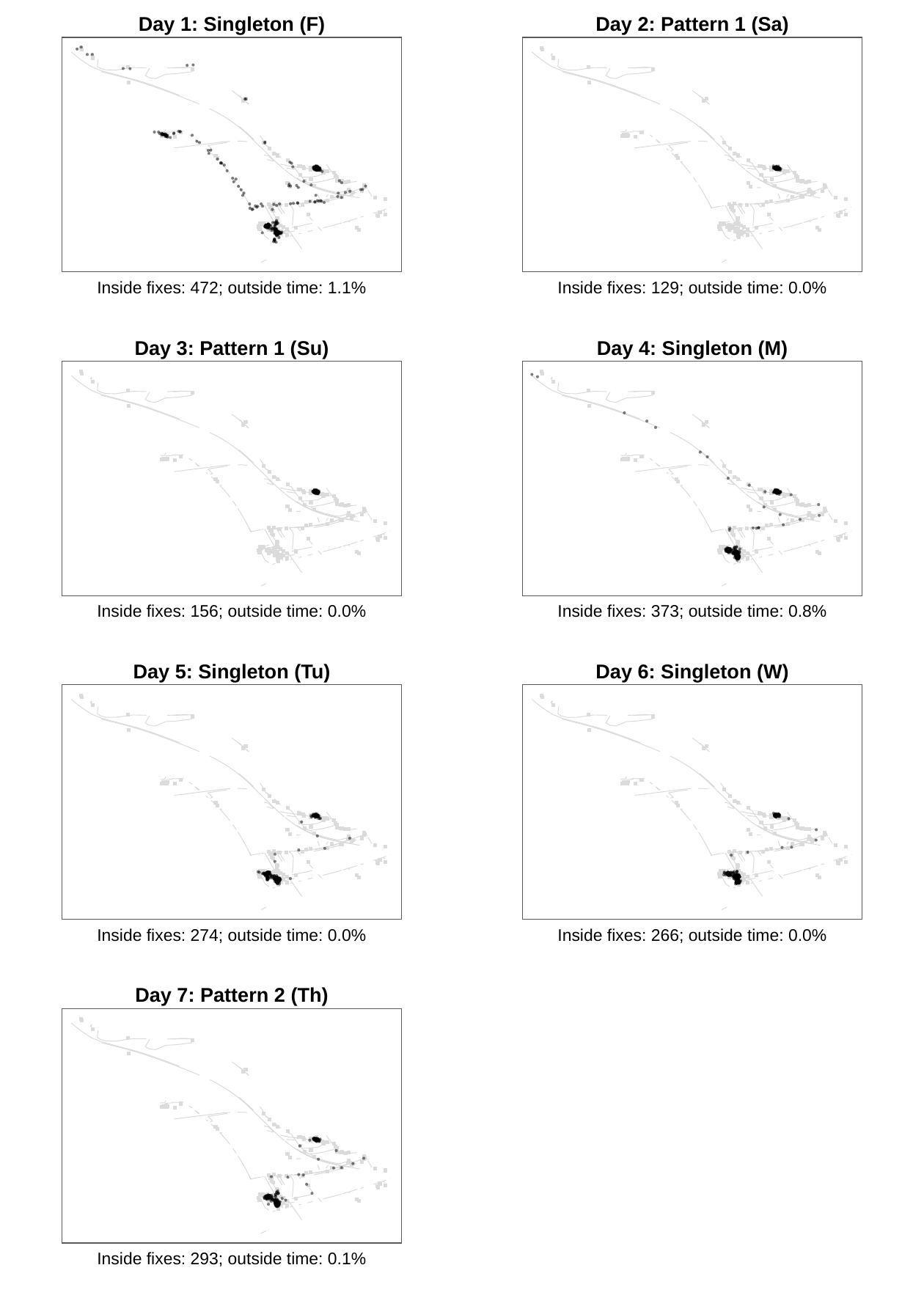}
\caption{Within-window GPS locations for days 1--7, in the protected display of the application maps. Each panel gives the clustering label, the weekday or weekend indicator, and the estimated proportion of time outside the window.}\label{supp:fig:all-days-1}
\end{figure}

\begin{figure}[htbp]
\centering
\includegraphics[width=.98\linewidth]{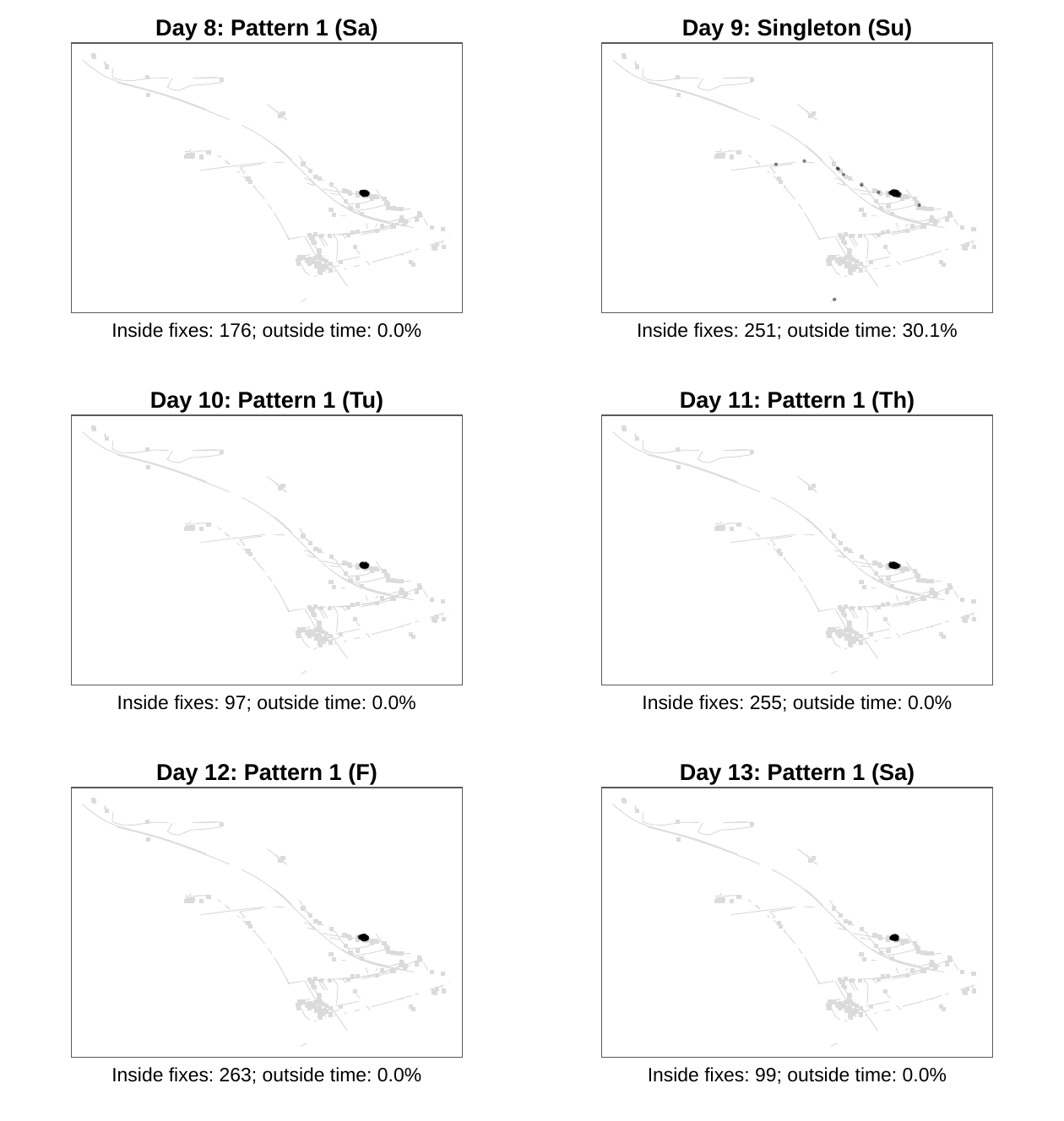}
\caption{Within-window GPS locations for days 8--13, in the protected display of the application maps. Each panel gives the clustering label, the weekday or weekend indicator, and the estimated proportion of time outside the window.}\label{supp:fig:all-days-2}
\end{figure}

\begin{figure}[htbp]
\centering
\includegraphics[width=.98\linewidth]{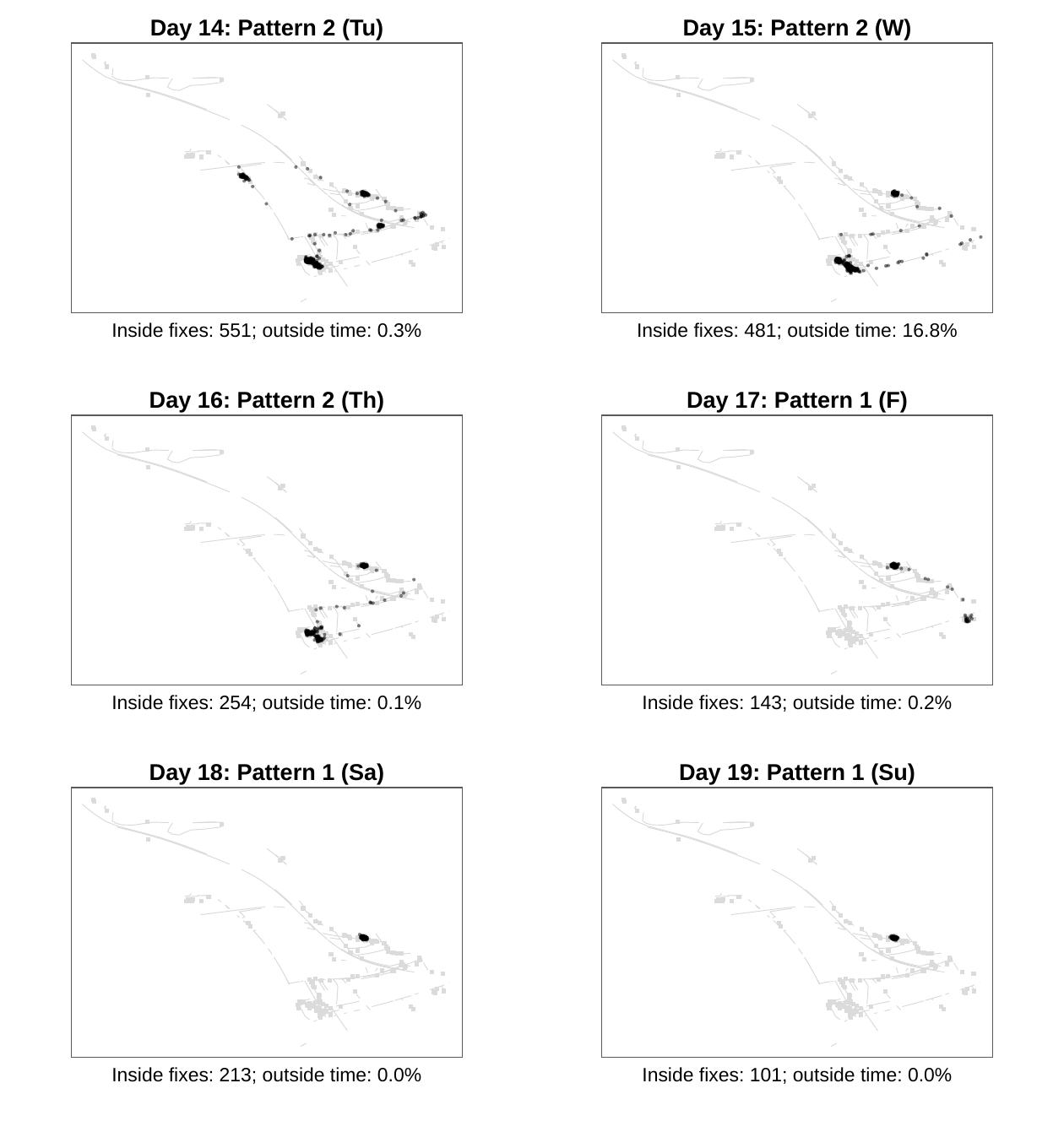}
\caption{Within-window GPS locations for days 14--19, in the protected display of the application maps. Each panel gives the clustering label, the weekday or weekend indicator, and the estimated proportion of time outside the window.}\label{supp:fig:all-days-3}
\end{figure}

\begin{figure}[htbp]
\centering
\includegraphics[width=.98\linewidth]{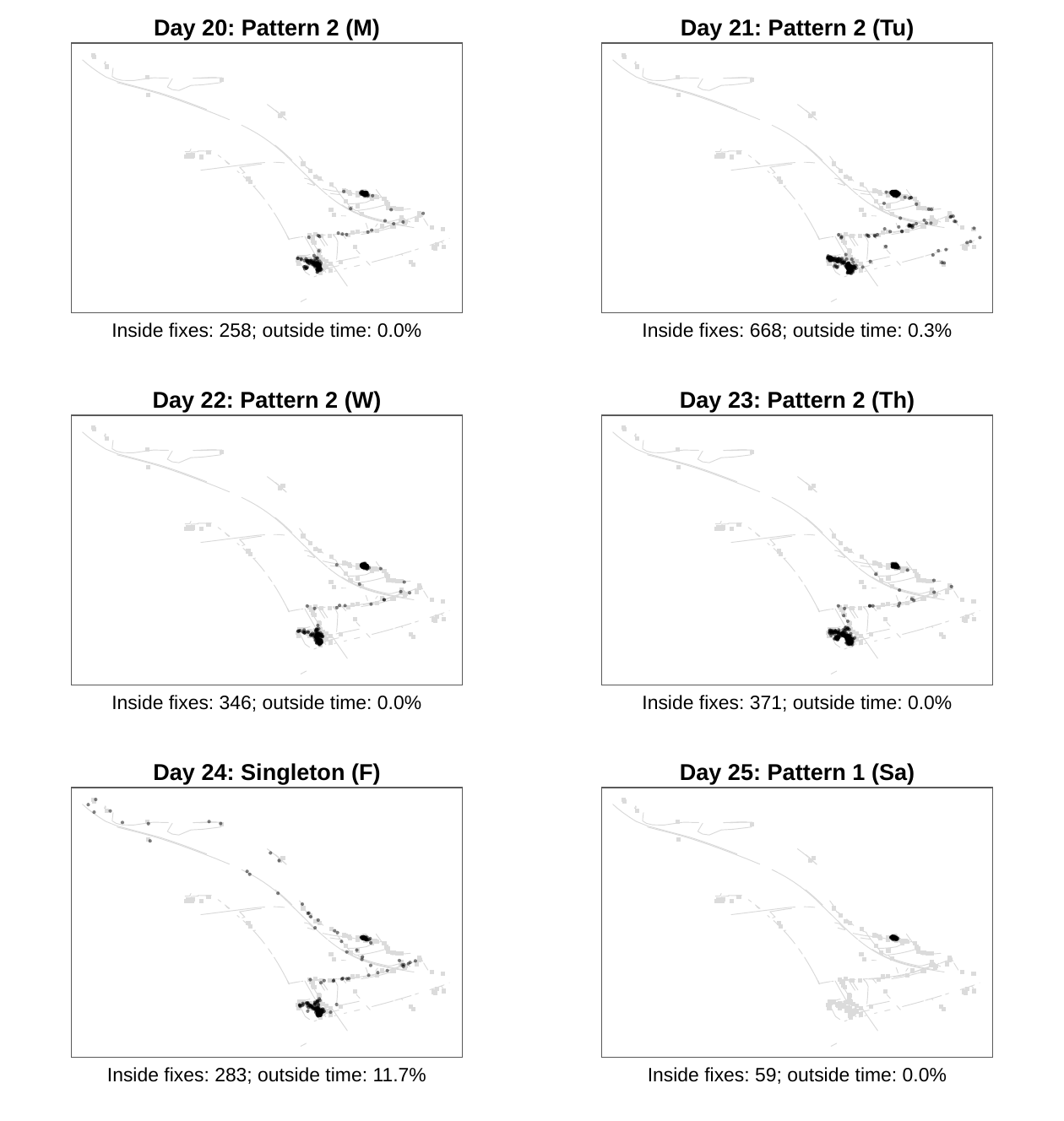}
\caption{Within-window GPS locations for days 20--25, in the protected display of the application maps. Each panel gives the clustering label, the weekday or weekend indicator, and the estimated proportion of time outside the window.}\label{supp:fig:all-days-4}
\end{figure}

Figures~\ref{supp:fig:all-days-1}--\ref{supp:fig:all-days-4} display all 25 days under a common visualization convention. Each panel shows the within-window GPS locations of one day at perturbed positions, over the polygons and road segments with a positive time share (light symbols), in the protected display of Section~\ref{supp:app:privacy_rendering}, and reports the clustering label, weekday/weekend indicator, and the estimated proportion of time outside the window.

\subsection{Near-road assignments and Area 4}\label{supp:sec:near-road}

The polygon assignments are supported unevenly: some polygons show repeated and sustained recorded presence, and many assignments rest on a single record. The consistency-adjusted individual-polygon diagnostics contain 2,436 within-day sequences of consecutive records with the same assigned label, over 163 polygons. The diagnostics separate the span between observed fixes from the time allocated across unobserved gaps. Of these sequences, 1,550 contain only one recorded fix, while 480 have at least two fixes spanning five or more minutes. Only 28 polygons have at least one such longer sequence, and 69 polygons received observations on more than one day. Among polygon-assigned observations, 878 are within 20 m of a road, and 2,340 fall inside some selected polygon.

Reassigning near-road observations to roads leaves the 90\% and 95\% activity spaces defined by aggregated polygons unchanged in the 10 m scenario, and it changes the road-based activity spaces more. In these scenarios, polygon-assigned points are reassigned to their nearest road when the absolute polygon-versus-road distance margin is at most 10, 20 or 50 m. The 10 m scenario changes 446 observations. These are perturbation scenarios, not calibrated posterior error probabilities.

None of these summaries validates an individual assignment. Neither distance, nor repeated observations, nor a long recorded period establishes an uninterrupted presence between fixes or a true visit to the polygon.

\begin{figure}[htbp]
\centering
\includegraphics[width=.85\linewidth]{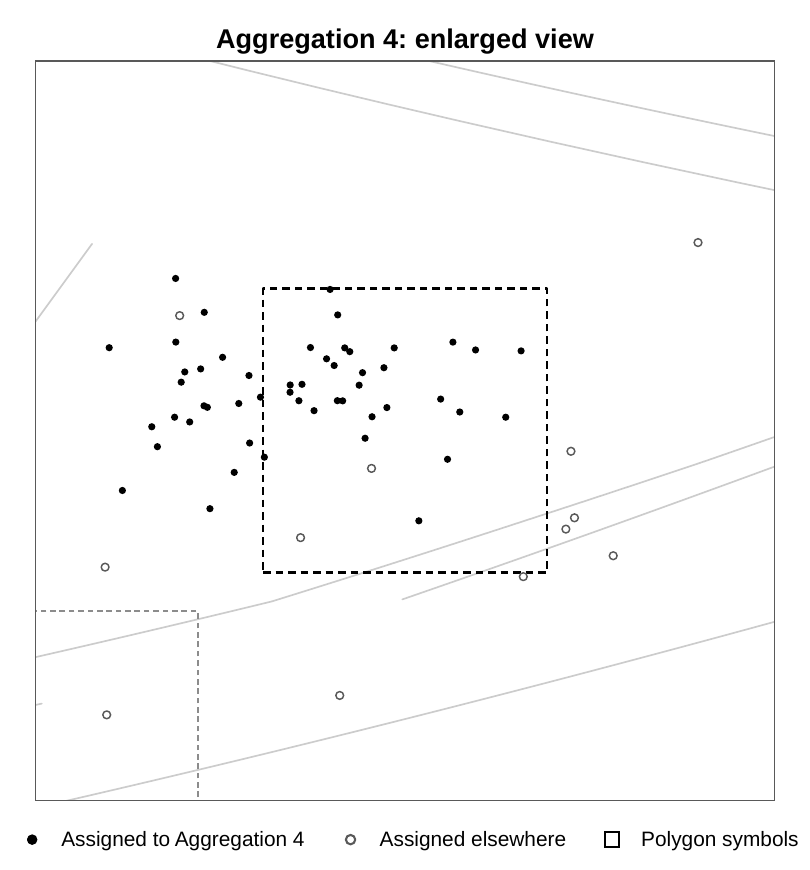}
\caption{Enlarged view of Area 4 using the consistency-adjusted assignments, in the protected display of the other application maps. Filled points mark the 51 observations assigned to Area 4 and open points mark nearby observations assigned elsewhere. All displayed positions are perturbed. Dashed squares are polygon symbols of equal size. Overplotted points can hide repeated fixes, so counts are based on the underlying records.}\label{supp:fig:aggregation4-inset}
\end{figure}

Figure~\ref{supp:fig:aggregation4-inset} shows the 51 observations assigned to Area 4 and the nearby observations assigned to other entities. The squares are display symbols of equal size for every polygon, and the displayed positions of the observations are perturbed (Section~\ref{supp:app:privacy_rendering}). Neither the symbols nor the displayed positions define the nearest-entity assignment region. The assignment uses the original polygons, roads and GPS locations. A point drawn outside the displayed square can be assigned to that entity without indicating an implementation error.

\clearpage
\section{Simulation Experiments} \label{supp:simulationexperiments}
\setcounter{table}{0}\setcounter{figure}{0}
The simulations of this section evaluate the PN methodology against a known time allocation and known daily activity patterns. Under irregular timestamps, the time-weighted estimator has a mean integrated squared error an order of magnitude below that of the equal-weight estimator in all 18 settings, and under regular timestamps the two are comparable (Tables~\ref{supp:tab:even-mise} and~\ref{supp:tab:realistic-mise}). The neighbor-consistency adjustment reduces the error by 54--95\% at the higher GPS-noise level and makes little difference at the lower one. With dense sampling and low noise, the dwell-time--weighted edit dissimilarity recovers the five generating daily patterns exactly when their number is known (Section~\ref{supp:sec:map-smm-simulation}). Its accuracy decreases under sparse irregular sampling and at the higher noise level (Section~\ref{supp:sec:competitor-simulation}), and on maps that are coarser or finer than the reference map (Section~\ref{supp:sec:granularity-simulation}). It is the only summary compared that separates patterns differing only in the order of visits. Kernel density and grid constructions, tuned with knowledge of the truth, are at best about as accurate as the time-weighted PN estimators for the time allocation, and at coverage levels 0.95 and 0.99 their activity spaces are farther from the true ones, whereas at level 0.90 the ordinary grid is closer in 21 of the 36 settings (Section~\ref{supp:sec:competitor-simulation}). The composed PN activity space captures most of the travel time between anchor locations, which kernel density and grid activity spaces capture only in part (Section~\ref{supp:sec:travel-simulation}). The limitations of each comparison are stated where the comparison is reported.

The code for the simulation experiments, the two synthetic maps and the daily time-of-day distributions from which the irregular timestamps are drawn are provided in the code archive that accompanies the article.

\subsection{The data-generating mechanism}\label{supp:sec:DGP}

\begin{figure}[htbp]
	\centering
	\includegraphics[width=.95\linewidth]{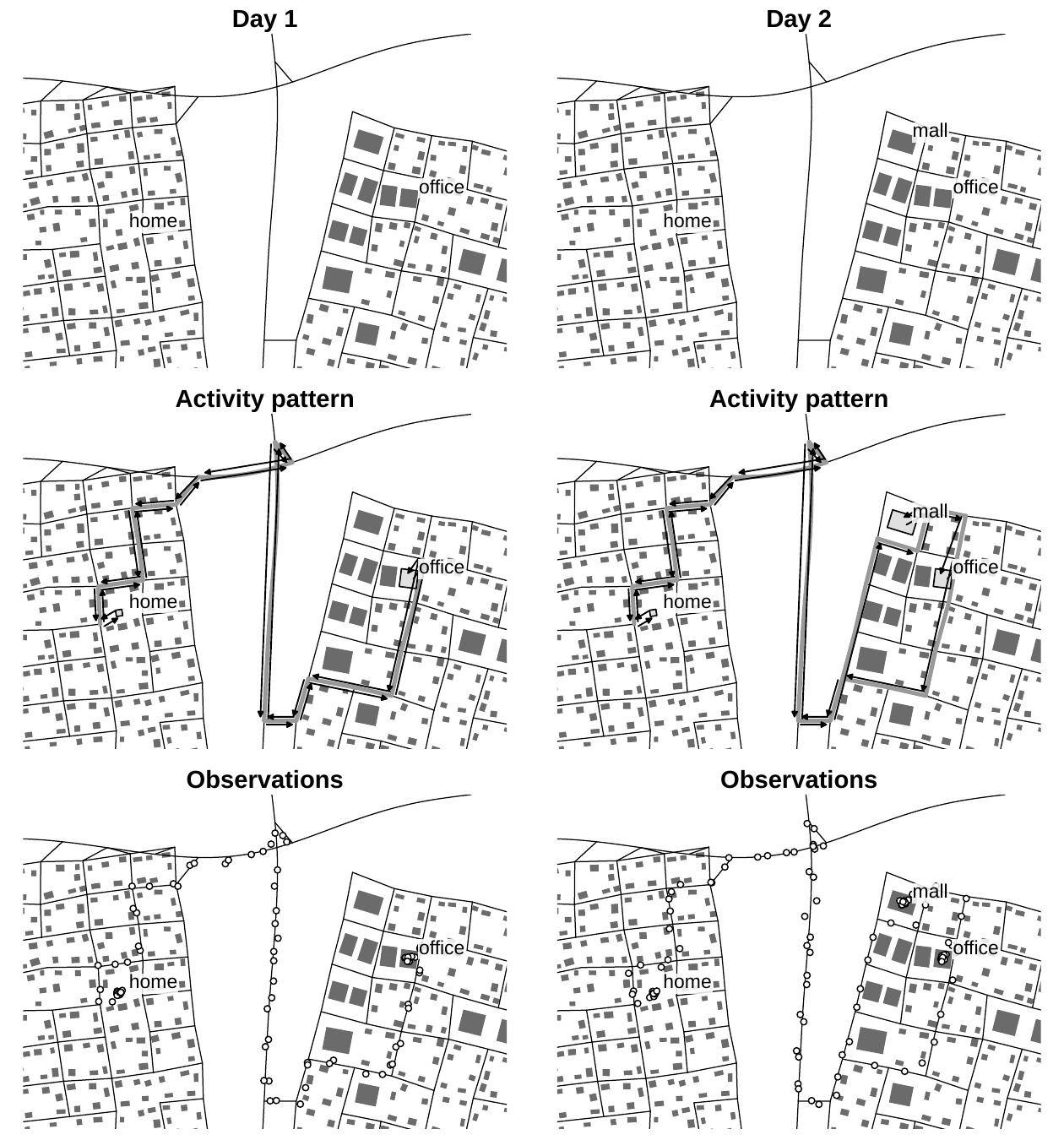}
	\caption{Illustration of the data-generating mechanism for two days (left and right columns), drawn on a synthetic map: polygon--network space (top), latent trajectories (middle), and noisy GPS observations (bottom).}
	\label{supp:fig:DGP}
\end{figure}

Figure~\ref{supp:fig:DGP} illustrates, on a synthetic map, the data-generating mechanism of Section~\ref{subsec:trajectory}, which also underlies the simulation experiments below. The top row shows the observation window with spatial polygons and road network on two days, one day per column. The middle row shows the corresponding latent trajectories $S_i(t)$, with the polygons where time is spent drawn with a light fill and road travel shown by arrows along the traveled road segments, which are drawn as thick lines. The bottom row shows the noisy GPS observations $X_{i,j}=S_i(t_{i,j})+\varepsilon_{i,j}$ (open circles), which deviate from the latent trajectory because of measurement error.

\subsection{Design of the experiments}\label{supp:sec:timestamp-generation}
\begin{table}
	\centering
	\begin{tabular}{|c|c|c|c|c|c|c|}
		\hline
		Day                       & Pattern                     & Probability             & \begin{tabular}[c]{@{}c@{}}Expected duration\\ (Hours)\end{tabular} & $\varsigma$ & $\vartheta$  & Actions               \\ \hline
		\multirow{24}{*}{Weekday} & \multirow{11}{*}{Pattern 1} & \multirow{11}{*}{15/28} & 9                                                                   & 0.15   & 0.5  & At home               \\ \cline{4-7} 
		&                             &                         & 0.5                                                                 & 0.08   & 0.25 & Home to office        \\ \cline{4-7} 
		&                             &                         & 2.5                                                                 & 0.15   & 0.5  & At office             \\ \cline{4-7} 
		&                             &                         & 0.1                                                                 & 0.03   & 0.05 & Office to office cafe \\ \cline{4-7} 
		&                             &                         & 0.5                                                                 & 0.15   & 0.05 & At office cafe        \\ \cline{4-7} 
		&                             &                         & 0.1                                                                 & 0.03   & 0.05 & Office cafe to office \\ \cline{4-7} 
		&                             &                         & 4.8                                                                 & 0.15   & 0.5  & At office             \\ \cline{4-7} 
		&                             &                         & 0.6                                                                 & 0.08   & 0.25 & Office to home        \\ \cline{4-7} 
		&                             &                         & 2                                                                   & 0.2    & 0.6  & At home               \\ \cline{4-7} 
		&                             &                         & 1                                                                   & 0.06   & 0.15 & Home to park to home  \\ \cline{4-7} 
		&                             &                         & 2.9                                                                 &        &      & Home                  \\ \cline{2-7} 
		& \multirow{13}{*}{Pattern 2} & \multirow{13}{*}{5/28}  & 8.5                                                                 & 0.15   & 0.5  & Home                  \\ \cline{4-7} 
		&                             &                         & 0.5                                                                 & 0.08   & 0.25 & Home to office        \\ \cline{4-7} 
		&                             &                         & 3                                                                   & 0.15   & 0.5  & At office             \\ \cline{4-7} 
		&                             &                         & 0.1                                                                 & 0.03   & 0.05 & Office to office cafe \\ \cline{4-7} 
		&                             &                         & 0.5                                                                 & 0.15   & 0.05 & At office cafe        \\ \cline{4-7} 
		&                             &                         & 0.1                                                                 & 0.03   & 0.05 & Office cafe to office \\ \cline{4-7} 
		&                             &                         & 4.3                                                                 & 0.15   & 0.5  & At office             \\ \cline{4-7} 
		&                             &                         & 0.75                                                                & 0.08   & 0.25 & Office to restaurant  \\ \cline{4-7} 
		&                             &                         & 1                                                                   & 0.08   & 0.25 & At restaurant         \\ \cline{4-7} 
		&                             &                         & 0.4                                                                 & 0.08   & 0.25 & Restaurant to home    \\ \cline{4-7} 
		&                             &                         & 0.95                                                                & 0.1    & 0.3  & At home               \\ \cline{4-7} 
		&                             &                         & 1                                                                   & 0.06   & 0.15 & Home to park to home  \\ \cline{4-7} 
		&                             &                         & 2.9                                                                 &        &      & At home               \\ \hline
		\multirow{11}{*}{Weekend} & \multirow{5}{*}{Pattern 3}  & \multirow{5}{*}{4/28}   & 11                                                                  & 0.3    & 1    & At home               \\ \cline{4-7} 
		&                             &                         & 0.75                                                                & 0.15   & 0.45 & Home to supermarket   \\ \cline{4-7} 
		&                             &                         & 2.5                                                                 & 0.3    & 1    & At supermarket        \\ \cline{4-7} 
		&                             &                         & 0.75                                                                & 0.15   & 0.45 & Supermarket to home   \\ \cline{4-7} 
		&                             &                         & 9                                                                   &        &      & At home               \\ \cline{2-7} 
		& \multirow{5}{*}{Pattern 4}  & \multirow{5}{*}{1/28}   & 10                                                                  & 0.3    & 1    & At home               \\ \cline{4-7} 
		&                             &                         & 0.8                                                                 & 0.3    & 0.7  & Home to beach         \\ \cline{4-7} 
		&                             &                         & 5.7                                                                 & 0.35   & 1    & Beach                 \\ \cline{4-7} 
		&                             &                         & 0.8                                                                 & 0.3    & 0.7  & Beach to home         \\ \cline{4-7} 
		&                             &                         & 6.7                                                                 &        &      & At home               \\ \cline{2-7} 
		& Pattern 5                   & 3/28                    & 24                                                                  &        &      & At home               \\ \hline
	\end{tabular}
	\caption{The map-SMM simulation uses five daily activity patterns. Dwell time at each location follows a truncated normal distribution defined by the mean (Expected Duration), standard deviation \(\varsigma\), and half-width \(\vartheta\), with all times in hours. In each pattern, the last row (with \(\varsigma\) and \(\vartheta\) omitted) is a residual category that fills any remaining time to reach 24 hours.}
	\label{supp:Table:pattern_detail}
\end{table}

\begin{figure}[htbp]
	\centering
	\includegraphics[width=\linewidth]{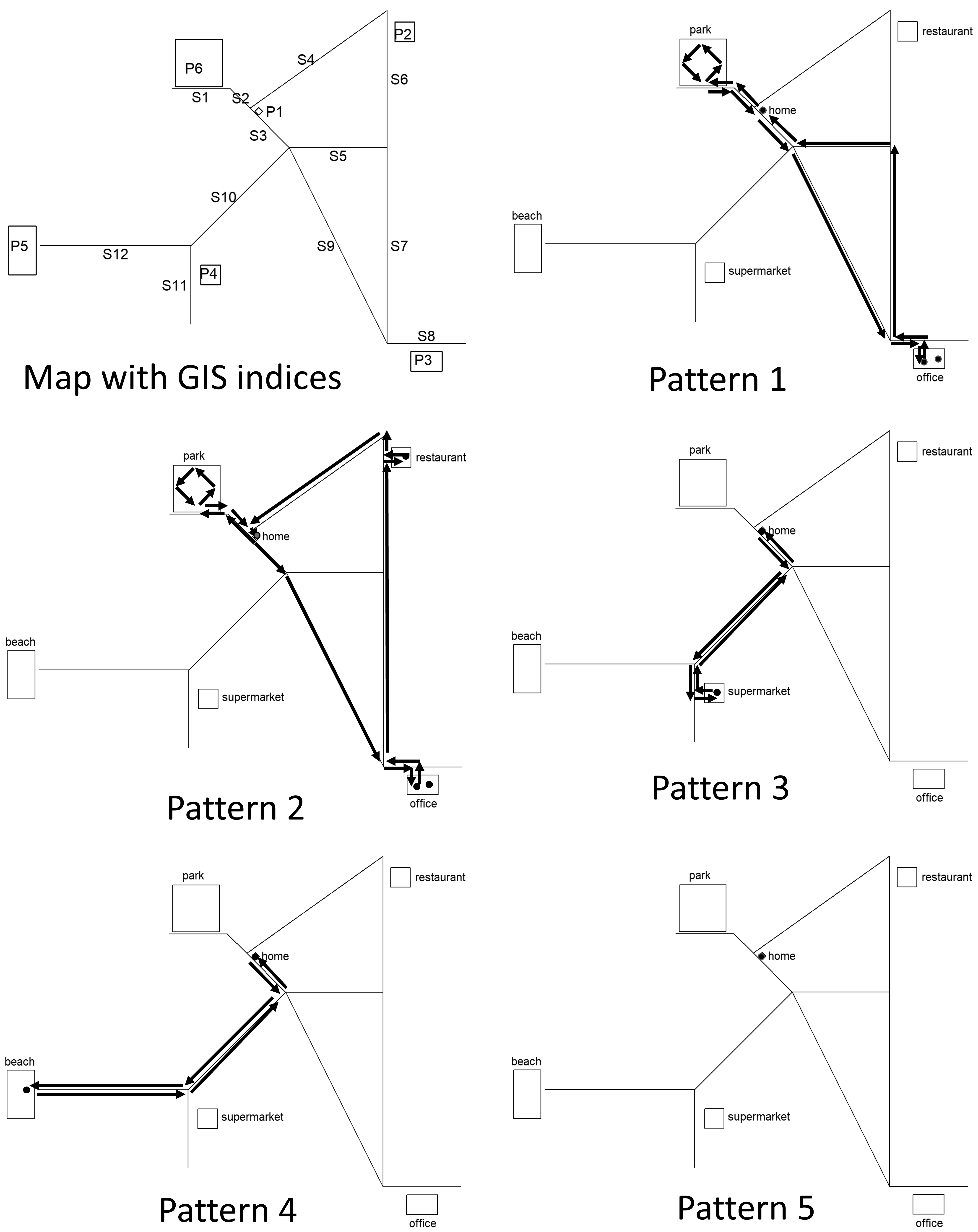}
	\caption{The top-left panel presents a synthetic map, and the remaining panels depict five candidate daily action vectors. Dots mark the points where stays take place. The second dot in the office polygon (patterns 1 and 2) is the office cafe.}
	\label{supp:fig:map_pattern}
\end{figure}

To assess the time-use estimators, we simulate one synthetic individual moving among six polygons—home (P1), restaurant (P2), office (P3), supermarket (P4), beach (P5), and park (P6)—connected by twelve predefined road segments (Figure \ref{supp:fig:map_pattern}). Each stay takes place at a fixed point inside its polygon, shown as a dot in the pattern panels of Figure~\ref{supp:fig:map_pattern}. The office cafe of patterns 1 and 2 is a second point inside the office polygon, reached by a six-minute walk within it, so the time spent there and on the way counts as time in the office. The park has no such point: the evening walk of patterns 1 and 2 is a loop through it. We aim to recover the time spent in each polygon and on each road segment. We simulate five daily activity patterns (Figure \ref{supp:fig:map_pattern}). Sequences, expected dwell times, and selection probabilities appear in Table \ref{supp:Table:pattern_detail}. Each simulated week consists of five weekdays and two weekend days, and one pattern is drawn for each day from the patterns admissible for that day type. The ``Probability'' column of Table \ref{supp:Table:pattern_detail} reports the unconditional probability of each pattern over a seven-day week (weekday patterns sum to $20/28=5/7$ and weekend patterns to $8/28=2/7$). The conditional probabilities given the day type are obtained by renormalizing within each block.

Given pattern \(\psi\), the dwell time at location \(h\) follows a truncated normal distribution:
\[
z_h \mid \psi \sim \normal\bigl(\mu_{\psi,h},\,\varsigma_{\psi,h}^2\bigr)\ \ \text{truncated to}\ \ \bigl(\mu_{\psi,h}-\vartheta_{\psi,h},\,\mu_{\psi,h}+\vartheta_{\psi,h}\bigr),
\]
where \(\mu_{\psi,h}\) and \(\varsigma_{\psi,h}\) are the mean and standard deviation, and \(\vartheta_{\psi,h}>0\) sets the allowable deviation. The final-location dwell time is the remaining time in the 24-hour day. This truncated Gaussian (i) controls variability via \(\varsigma_{\psi,h}\) to reflect heterogeneity (e.g., higher weekend variance) and (ii) enforces plausible bounds to prevent unrealistic durations.

We use $n\in\{7,30,90\}$ days and nominal daily counts $m\in\{159,479,1439\}$. The regular timestamps are $j/(m+1)$, $j=1,\ldots,m$. For $m=1439$ these are minutes 1 through 1439, excluding the two midnight endpoints and giving an exact one-minute spacing.

For irregular sampling, the timestamps are generated from the within-day timestamp distributions of two participants in the study described in Section~\ref{sec:data}. One is the participant analyzed in the main text, with 25 eligible days, and the other is another participant in the same study, with 12 eligible days. A day is eligible if it has more than 15 GPS observations. Each simulated dataset uses the data of one of the two participants, chosen at random. For each simulated day, we select one eligible day of that participant at random, estimate the density of its timestamps on $[0,1]$ with a Gaussian kernel, and draw $m$ independent timestamps from this density by inverse-CDF sampling. The simulated timestamps therefore follow the time-of-day profile of an observed day, but they are new draws and not the observed timestamps. A small number of draws fall outside the range of the interpolated distribution function and are discarded, so $m$ is nominal under irregular sampling. The actual per-day counts and source choices are stored with the simulation results. The illustrative 90-day example has 1,437--1,439 observations per day.

Independent planar Gaussian errors have standard deviation $\sigma\in\{0.05,0.10\}$ in simulation map units. The entity reassignment threshold is $d_{\mathrm{adj}}=2\sigma$. As a result, both the noise and the threshold change between the two noise levels of Tables~\ref{supp:tab:even-mise} and~\ref{supp:tab:realistic-mise}. This is not an experiment varying only the reassignment threshold.

\subsection{Comparison of estimators for the mean proportion of time spent}\label{supp:sec:estimator-comparison}

We compare three estimators of $T_e$, the mean proportion of time spent in entity $e \in \mathcal{E}$, under timestamp sampling that is evenly spaced in time and under realistic (irregular) timestamp sampling.

{\bf Method 1: Naive (equal-weight) estimator.}
This estimator weights all GPS timestamps equally, ignoring variation in elapsed time between observations. The estimated proportion of time in entity $e$ is the average over days of the fraction of timestamps assigned to $e$:
\[
\widehat{T}_e^{\text{naive}}
=
\frac{1}{n}\sum_{i=1}^{n}
\left(
\frac{1}{m_i} \sum_{j=1}^{m_i}
\ind\{\widehat\Lambda_{i,j}=e\}
\right).
\]

{\bf Method 2: Weighted estimator.}
This estimator accounts for unequal inter-observation intervals using the cyclic weights $w^{\mathrm{cyc}}_{i,j}$ defined below:
\[
\widehat{T}_e^{\text{cyc}}
=
\frac{1}{n}\sum_{i=1}^{n}\sum_{j=1}^{m_i}
w^{\mathrm{cyc}}_{i,j} \,
\ind\{\widehat\Lambda_{i,j}=e\}.
\]

{\bf Method 3: Weighted estimator with the neighbor-consistency adjustment.}
This estimator uses the same weights as Method~2 but first applies the neighbor-consistency adjustment in Section~\ref{supp:subsec:assignment-adjustment} to reduce spurious switching from GPS error. Let $\widetilde\Lambda_{i,j}$ be the adjusted labels:
\[
\widehat{T}_e^{\text{adj}}
=
\frac{1}{n}\sum_{i=1}^{n}\sum_{j=1}^{m_i}
w^{\mathrm{cyc}}_{i,j} \,
\ind\{\widetilde\Lambda_{i,j}=e\}.
\]

We used 100 independent replicates per setting, with common latent 90-day paths and nested $n=7,30,90$ prefixes within each replicate. Noise is paired between estimators and noise levels. The target $T_{e,n}^{\star}$ is the expected noise-free continuous-path occupancy for the weekday/weekend composition of each horizon, calculated from the generating model by numerical route integration. This avoids a separately simulated random reference.

The simulation uses cyclic endpoint weights: $w^{\mathrm{cyc}}_{i,1}=(1+t_{i,2}-t_{i,m_i})/2$, $w^{\mathrm{cyc}}_{i,m_i}=(1+t_{i,1}-t_{i,m_i-1})/2$, and the usual interior midpoint weights. They sum to one. This convention differs from the application and theorem endpoints. The transfer bound in Eq.~\eqref{supp:eq:TV-transfer} of Proposition~\ref{supp:prop:weights} covers the difference. No clustering loop filter is applied to these estimators.

\subsubsection{Results on the mean integrated squared error (MISE)}

For replicate estimates $\widehat T_{e,n}^{(\omega)}$, define
\[
\widehat{\mathrm{MISE}}=\frac1{100}\sum_{\omega=1}^{100}\sum_{e\in\mathcal E}(\widehat T_{e,n}^{(\omega)}-T_{e,n}^{\star})^2,
\qquad \widehat{\mathrm{RMISE}}=\sqrt{\widehat{\mathrm{MISE}}}.
\]
The integration measure is the counting measure over entities. We report MISE and its Monte Carlo standard error (MCSE), the replicate squared-error standard deviation divided by ten. Taking the square root after averaging defines RMISE. It is not the average of replicate root errors.

\begin{table}[!htbp]
\centering\small
\setlength{\tabcolsep}{3pt}
\begin{tabular}{rr rrr rrr}\toprule
&&\multicolumn{3}{c}{$\sigma=0.10$}&\multicolumn{3}{c}{$\sigma=0.05$}\\
$n$&$m$&Naive&Weighted&Adjusted&Naive&Weighted&Adjusted\\\midrule
7&159&26.16 (1.68) & 24.79 (1.59) & 8.59 (0.80) & 8.31 (0.78) & 8.22 (0.75) & 8.22 (0.75)\\
7&479&23.90 (1.47) & 23.48 (1.44) & 8.18 (0.76) & 8.03 (0.73) & 8.03 (0.73) & 8.03 (0.73)\\
7&1439&23.27 (1.44) & 23.14 (1.43) & 8.01 (0.74) & 8.07 (0.74) & 8.07 (0.73) & 8.05 (0.73)\\
30&159&19.21 (0.71) & 17.94 (0.66) & 2.54 (0.21) & 2.17 (0.19) & 2.15 (0.19) & 2.16 (0.19)\\
30&479&17.92 (0.61) & 17.53 (0.60) & 2.29 (0.20) & 2.11 (0.19) & 2.12 (0.19) & 2.13 (0.19)\\
30&1439&17.65 (0.59) & 17.52 (0.58) & 2.22 (0.19) & 2.12 (0.19) & 2.13 (0.19) & 2.12 (0.19)\\
90&159&19.03 (0.38) & 17.70 (0.35) & 1.30 (0.10) & 0.77 (0.06) & 0.67 (0.05) & 0.67 (0.05)\\
90&479&18.13 (0.36) & 17.71 (0.35) & 1.05 (0.08) & 0.68 (0.06) & 0.66 (0.05) & 0.66 (0.05)\\
90&1439&17.90 (0.33) & 17.76 (0.33) & 0.95 (0.08) & 0.66 (0.05) & 0.66 (0.05) & 0.65 (0.05)\\
\bottomrule\end{tabular}
\caption{Evenly spaced in time: MISE $\times10^4$, with MCSE $\times10^4$ in parentheses, from 100 replicates. Columns vary the GPS-noise standard deviation $\sigma$. The reassignment distance is $2\sigma$.}\label{supp:tab:even-mise}
\end{table}

\begin{table}[!htbp]
\centering\small
\setlength{\tabcolsep}{3pt}
\begin{tabular}{rr rrr rrr}\toprule
&&\multicolumn{3}{c}{$\sigma=0.10$}&\multicolumn{3}{c}{$\sigma=0.05$}\\
$n$&$m$&Naive&Weighted&Adjusted&Naive&Weighted&Adjusted\\\midrule
7&159&291.65 (17.34) & 25.50 (1.93) & 11.72 (1.27) & 228.07 (16.07) & 8.65 (0.68) & 8.71 (0.69)\\
7&479&250.45 (12.77) & 24.72 (1.70) & 9.02 (0.84) & 187.22 (11.33) & 8.09 (0.73) & 8.08 (0.73)\\
7&1439&249.92 (13.80) & 23.20 (1.42) & 8.11 (0.75) & 187.25 (12.33) & 8.03 (0.73) & 8.03 (0.73)\\
30&159&239.85 (7.41) & 18.49 (0.84) & 3.71 (0.31) & 176.71 (6.61) & 2.27 (0.20) & 2.33 (0.20)\\
30&479&235.60 (6.68) & 17.62 (0.70) & 2.60 (0.22) & 172.33 (5.97) & 2.13 (0.19) & 2.14 (0.19)\\
30&1439&239.61 (7.37) & 17.35 (0.58) & 2.26 (0.19) & 175.61 (6.67) & 2.12 (0.19) & 2.12 (0.19)\\
90&159&235.70 (3.95) & 17.81 (0.41) & 2.19 (0.15) & 170.84 (3.53) & 0.71 (0.05) & 0.74 (0.05)\\
90&479&239.52 (3.81) & 17.76 (0.40) & 1.40 (0.10) & 174.15 (3.43) & 0.66 (0.05) & 0.66 (0.05)\\
90&1439&237.60 (3.62) & 17.52 (0.34) & 1.06 (0.08) & 172.05 (3.26) & 0.66 (0.05) & 0.65 (0.05)\\
\bottomrule\end{tabular}
\caption{Irregular timestamps: MISE $\times10^4$, with MCSE $\times10^4$ in parentheses, from 100 replicates. Columns vary the GPS-noise standard deviation $\sigma$. The reassignment distance is $2\sigma$. Counts $m$ are nominal for irregular sampling.}\label{supp:tab:realistic-mise}
\end{table}

Time weighting removes the error that irregular sampling causes in the equal-weight estimator, and the neighbor-consistency adjustment removes most of the remaining error when GPS noise is high (Tables~\ref{supp:tab:even-mise} and~\ref{supp:tab:realistic-mise}). The weighted MISE is below the naive MISE in all 18 irregular settings, by an order of magnitude. Under sampling that is evenly spaced in time, the two are broadly comparable, with small endpoint-weight differences. At $\sigma=0.10$, adjustment reduces MISE relative to weighting alone by 54--95\% across settings, and all paired pointwise Monte Carlo intervals for the differences exclude zero in the improving direction. More days do not eliminate this benefit: under irregular sampling at $m=1439$, the MISE reduction is 65.0\%, 86.9\% and 93.9\% at $n=7,30,90$. At $\sigma=0.05$, the adjustment makes little difference, from a 1.4\% improvement to a 5.0\% deterioration. The deteriorations that exceed pointwise Monte Carlo uncertainty occur in the sparse irregular design ($m=159$), where the adjusted MISE is 2.4\% higher at $n=30$ and 5.0\% higher at $n=90$. The percentages are computed from unrounded values.

The tables agree with the structure of the bound in Theorem~\ref{thm:1}. At $\sigma=0.10$, the MISE of the weighted estimator without adjustment changes little between $n=30$ and $n=90$. This is consistent with assignment bias dominating its error at that noise level, which is the behavior that the bias term of the bound allows. Adjusted MISE decreases with the number of days in every series. A variance-dominated MISE would be of order $1/n$, because the $n^{-1/2}$ stochastic rate concerns root error. Increasing density from $m=479$ to $1439$ changes adjusted MISE little at low noise, but lowers it by approximately 2--24\% at higher noise, most clearly under irregular sampling. The MISE of the naive and weighted estimators changes little with $m$ over the range considered, so these experiments do not probe the sampling term of the bound.

Three limits apply. These are simulation comparisons, not multiplicity-adjusted hypothesis tests or real-data inference. Total error alone does not identify whether the improvement from adjustment arises from bias or variance, and the design does not isolate an effect of the reassignment threshold, because $d_{\mathrm{adj}}=2\sigma$ changes with $\sigma$. Small reversals with $n$ for some naive and weighted means lie within Monte Carlo uncertainty, so strict monotonicity is not asserted for them.

\subsection{Simulation experiments for the map-SMM}\label{supp:sec:map-smm-simulation}

This subsection applies the complete procedure of the main text to simulated data: time-use estimation, activity spaces, and clustering of days through their map-SMM sequences. On one 90-day dataset, the estimated time-use profiles follow the realized allocation and the clustering recovers the five generating patterns. In the 19 of 20 further datasets that contain all five patterns, cutting at the known number of patterns recovers them exactly, whereas a single fixed cut height does not reliably recover the number of patterns.

The 90-day example uses nominal $m=1439$, irregular timestamps, Gaussian location noise $\sigma=0.05$, and the six polygons and twelve road segments of Figure~\ref{supp:fig:map_pattern}. Polygon distance is distance to the filled region, with deterministic ties. Measuring distance to the polygon boundary instead gives the same raw labels for this reference example, but not necessarily after subdivision. During a stationary state the simulated individual stays at the anchor point specified for the polygon, and during a travel state the coordinates follow the route at uniform speed, so the generating patterns allocate positive time to both polygons and road segments. A polygon represents an activity locale and may contain movement within it, which the action vector neither specifies nor estimates. The state-duration model and the fixed weekday/weekend pattern probabilities define the population occupancy for the calendar composition being studied. The example uses the simultaneous neighbor-consistency adjustment with reassignment distance $2\sigma=0.10$ throughout. For clustering only, it uses a loop threshold of $1/96$ day, the dwell-time--weighted edit dissimilarity, and single linkage at raw height 0.008. Time-use profiles are calculated before loop removal. The choice of $1/96$ day was explored on one simulated dataset and then fixed before the evaluation on 20 additional datasets reported below.

\subsubsection{True and estimated time use}

\begin{figure}[htbp]
\centering
\includegraphics[width=.85\linewidth]{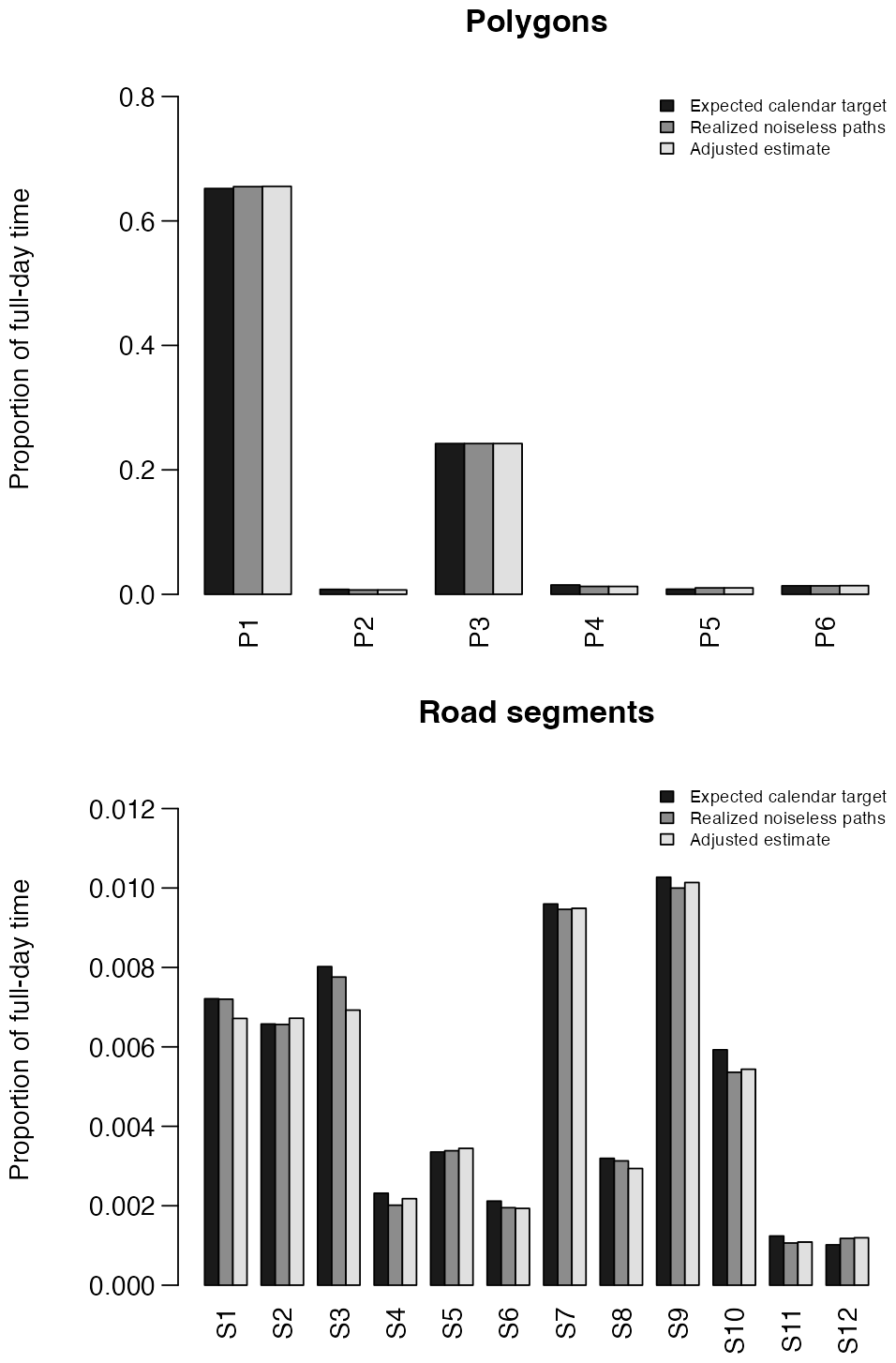}
\caption{Reference-map polygon and road time-use profiles for the 90-day example: expected calendar-specific occupation, realized noiseless continuous-path occupation, and estimated occupation. Sites are identified by ID. All estimates use the same sample and are computed before clustering loop removal.}\label{supp:fig:1}
\end{figure}

The weighted adjusted estimates follow the realized time allocation of the 90-day simulation in both layers (Figure~\ref{supp:fig:1}). Home and the office have large polygon time shares, and the other polygons contribute less. Road time is positive because transitions between polygons are not instantaneous in the generator: the patterns contain explicit travel intervals. Estimated and realized road shares are compared on the same simulated sample. The realized proportions are calculated from the latent locations before GPS noise is added. They are sample quantities rather than exact population expectations.

\subsubsection{Estimated activity spaces}

\begin{figure}[htbp]
\centering
\includegraphics[width=.8\linewidth]{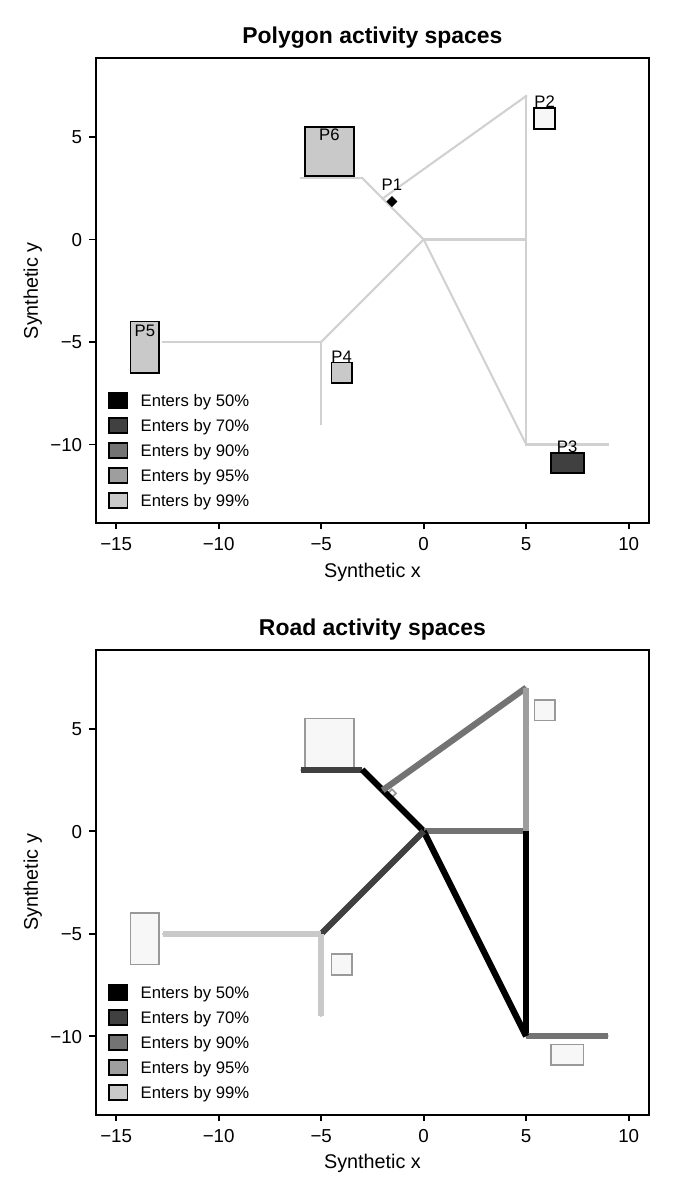}
\caption{Polygon and road activity spaces for the illustrative simulation. Each layer is normalized separately, and the plotted coverage levels refer to that layer. These sets use time-use estimates before sequence filtering.}\label{supp:fig:2}
\end{figure}

Figure~\ref{supp:fig:2} shows the estimated level-$\gamma$ activity spaces of the polygon and road layers, each normalized separately. The polygon layer is dominated by the home and office polygons, with smaller shares from the other activities, and the road layer reflects the simulated travel intervals. The ordering of the entities can be compared with the realized allocation in Figure~\ref{supp:fig:1}.

The PN activity space includes all entities with positive estimated time use. The empirical level-$\gamma$ activity space is constructed by descending cumulative mass within each layer, with fixed entity-ID tie-breaking and strict exceedance of the requested coverage. We display coverages 0.50, 0.70, 0.90, 0.95 and 0.99. Increasing coverage expands the displayed set from high-mass entities to less frequently occupied entities.

This comparison concerns one sample. It does not establish that every entity with a small time share is recovered in every replicate. Section~\ref{supp:sec:competitor-simulation} measures the recovery of the activity spaces over 100 replicates.

\subsubsection{Clustering results}

\begin{figure}[htbp]
\centering
\includegraphics[width=.86\linewidth]{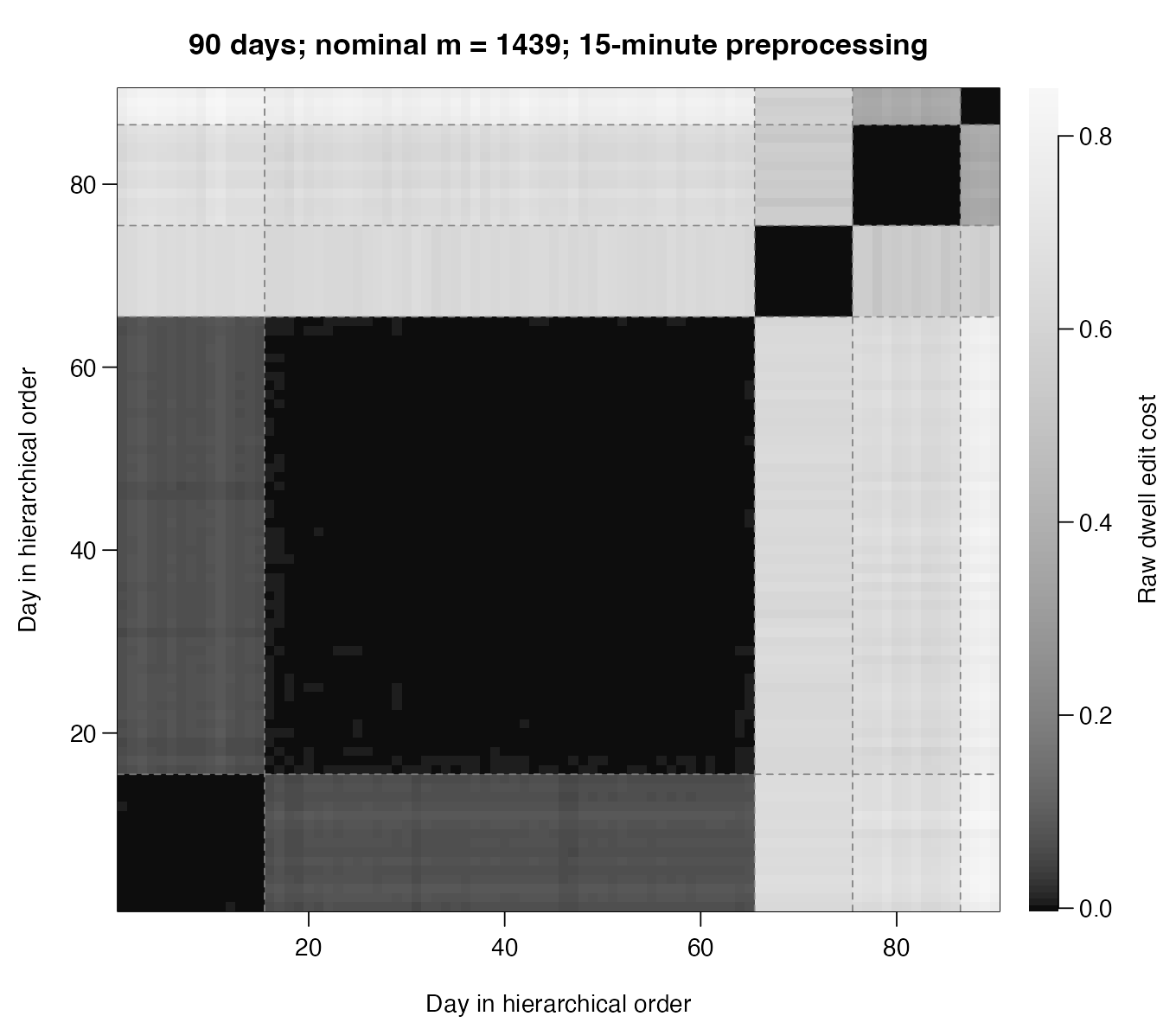}
\includegraphics[width=.98\linewidth]{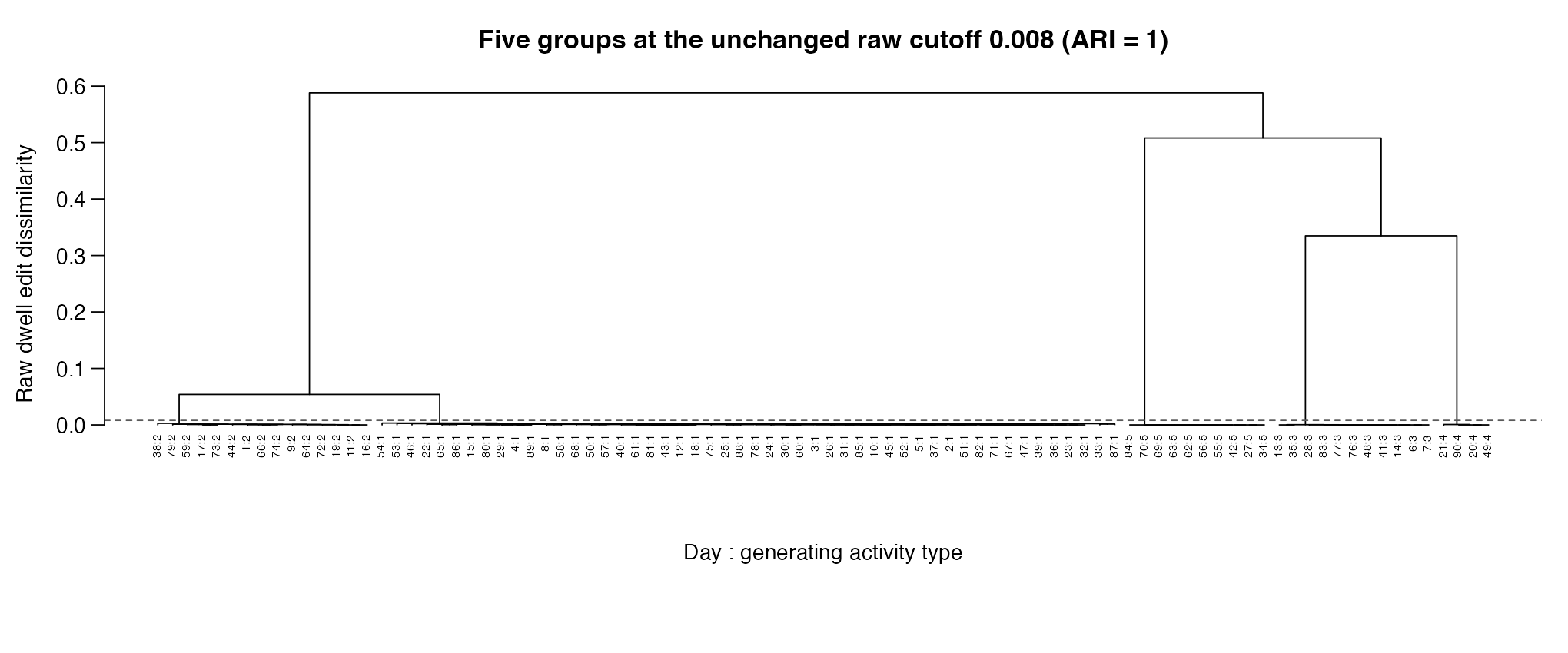}
\caption{Illustrative simulation: the pairwise dissimilarity matrix and its single-linkage dendrogram. Five generating types are recovered at raw cutoff 0.008. Truth labels annotate the display and evaluation. They are not inputs to the distance calculation.}\label{supp:fig:3}
\end{figure}

The clustering recovers the generating daily patterns exactly when their number is known, and a single fixed cut height is less reliable. In the illustrative 90-day sample, with the loop threshold of $1/96$ day, single linkage at the raw cutoff 0.008 yields five groups, with ARI 1 relative to the generating types. Figure~\ref{supp:fig:3} shows the dissimilarity matrix and the dendrogram computed from it.

The preprocessing settings were fixed before 20 additional independent datasets were simulated, and no threshold was selected from these validation results. Nineteen datasets contained all five types, and cutting at the known $k=5$ recovered those types exactly in all nineteen. The remaining dataset contained only four types and was kept in the analysis, where forcing five clusters split a true type. At the fixed height 0.008, the observed partition was recovered exactly in 7 of the 20 datasets, with mean ARI 0.975 and 4--9 groups. Among the nineteen datasets that contain all five types, the fixed height gave exactly five groups in six. Recovering the structure for a known $k$ and recovering the number of groups at a single height are distinct results. Single, average, and complete linkage gave the same known-$k$ recovery in this evaluation, but their fixed-height partitions differed.

\subsection{Ground-truth sensitivity to PN granularity}\label{supp:sec:granularity-simulation}

This experiment shows that the resolution of the entity system matters in both directions. Merging entities removes information that separates the daily patterns, even without GPS noise, and subdividing entities makes the time-use estimates and the clustering sensitive to location error. We reuse the 20 validation datasets, with the same 90-day latent trajectories, observation times, and standardized errors across five fixed representations. The reference has six polygon entities and twelve road entities. Coarse alternatives merge these into 1/1 or 3/6 polygon/road entities. Fine alternatives split polygons into three or seven vertical strips and roads into three or seven equal pieces, giving 18/36 or 42/84 entities. Merging preserves physical support, although a merged entity can be disconnected. This experiment studies resolution, not missing GIS features, or daily adaptation of the map.

Assignments use the distance to filled polygons. Filled distances were verified against independent geometric calculations. We use nominal $m=1439$, $\sigma=0.05,0.10$, the loop threshold of $1/96$ day, and the same distance/cutoff conventions across maps. There are 200 configurations. No map-specific preprocessing is tuned to the activity-type labels.

The ground truth consists of both the generating activity type and continuous-path occupation on each map. Stationary-state occupation is exact. Route integrals are verified by doubling the quadrature resolution from 8,192 to 16,384 subdivisions. A noiseless continuous-path oracle separates information lost by representation from sampling/location-error effects. The primary clustering comparison cuts to the known $k=5$. The fixed-height results are reported separately.

\begin{table}[htbp]
\centering\small
\begin{tabular}{lrrrrr}\toprule
Map (P/R)&$\sigma$&Mean ARI&MCSE&Mean TV (pp)&Exact/eligible\\\midrule
Coarse 1/1 & 0.05 & 0.252 & 0.010 & 0.083 & 0/19\\
Coarse 3/6 & 0.05 & 0.453 & 0.007 & 0.111 & 0/19\\
Reference 6/12 & 0.05 & 0.999 & 0.001 & 0.128 & 19/19\\
Fine 18/36 & 0.05 & 0.648 & 0.022 & 12.075 & 1/19\\
Fine 42/84 & 0.05 & 0.628 & 0.012 & 39.545 & 0/19\\
Coarse 1/1 & 0.10 & 0.243 & 0.012 & 0.316 & 0/19\\
Coarse 3/6 & 0.10 & 0.539 & 0.024 & 0.336 & 0/19\\
Reference 6/12 & 0.10 & 0.790 & 0.044 & 0.625 & 8/19\\
Fine 18/36 & 0.10 & 0.628 & 0.013 & 31.304 & 0/19\\
Fine 42/84 & 0.10 & 0.627 & 0.012 & 57.684 & 0/19\\
\bottomrule\end{tabular}
\caption{Filled-polygon granularity experiment. The column P/R gives the numbers of polygons and road segments of each map. ARI uses the known-$k$ partition. Exact recovery is counted among the 19 datasets containing all five types. The twentieth dataset contains four types and remains in the means. TV is total variation of the estimated mean time profile from its realized continuous-path target on that same map, in percentage points.}\label{supp:tab:granularity-truth}
\end{table}

\begin{figure}[htbp]
\centering
\includegraphics[width=\linewidth]{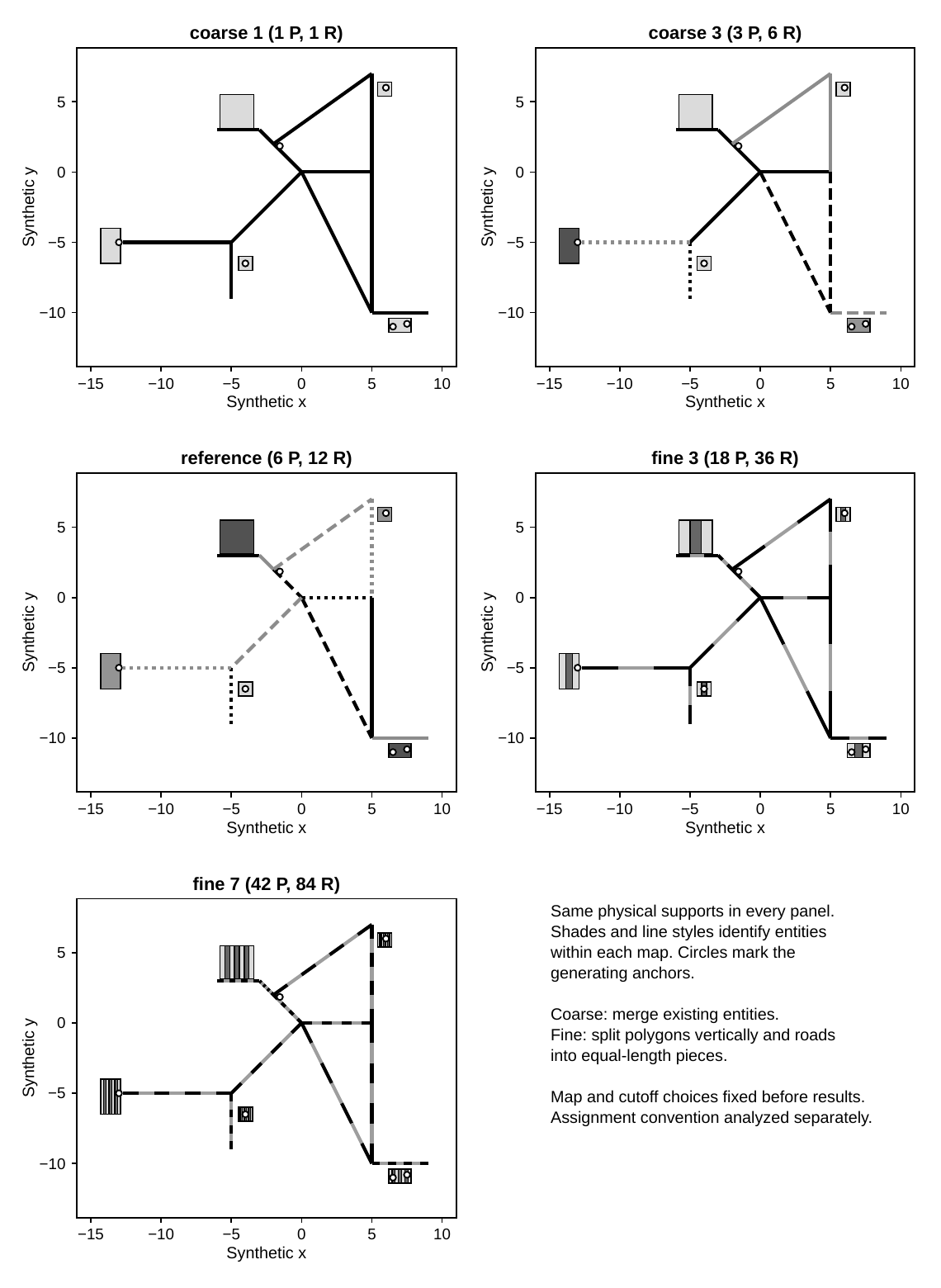}
\caption{The five fixed representations, preserving physical support while changing entity resolution. A coarse entity can be the union of disconnected pieces.}\label{supp:fig:granularity-maps}
\end{figure}

\begin{figure}[htbp]
\centering
\includegraphics[width=.72\linewidth]{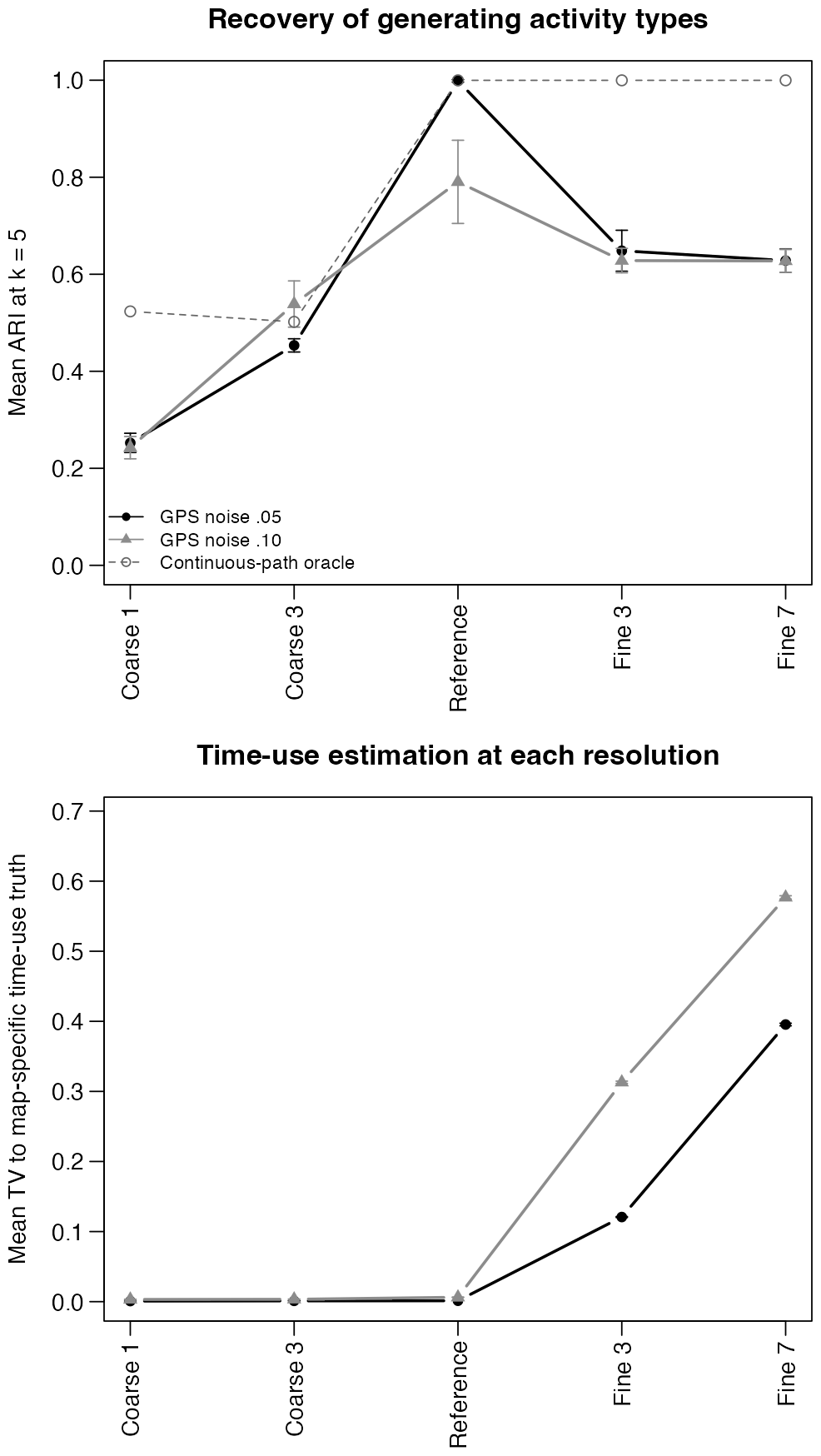}
\caption{Granularity sensitivity with filled-polygon distances. Monte Carlo uncertainty concerns the specified simulation design. Native-map profile error and activity-type recovery answer different questions.}\label{supp:fig:granularity-results}
\end{figure}

Table~\ref{supp:tab:granularity-truth} and Figure~\ref{supp:fig:granularity-results} summarize the results, and Figure~\ref{supp:fig:granularity-maps} shows the five representations. Merging loses information that more or better data cannot restore: the noiseless oracle ARI is approximately 0.52 on the coarse 1/1 map and 0.50 on the coarse 3/6 map, whereas it is approximately 1 on the reference and fine maps. Subdivision increases the sensitivity to location error: at $\sigma=0.05$ the fine maps have mean ARI 0.63--0.65 and a mean TV error of the time profile of 12--40 percentage points, against 0.999 and 0.128 on the reference map. The reference map is also affected by noise, with mean ARI falling to 0.790 at $\sigma=0.10$.

Three points guide the reading of the table. Native-map occupancy targets differ, so a small TV error on a coarse map does not imply that the fine entities remain identifiable. Cutting to five clusters on a map that cannot separate the five generating types splits some groups arbitrarily, so the ARI on coarse maps is unstable and small differences should not be interpreted. For example, on the coarse 3/6 map the mean ARI at $\sigma=0.10$ exceeds the noiseless value by about one and a half Monte Carlo standard errors. The fixed-height analysis is less stable than known-$k$ recovery, as in Section~\ref{supp:sec:map-smm-simulation}: for the reference map at $\sigma=0.05$, mean ARI is 0.975 with exact recovery in 7 of the 20 datasets.

These results motivate a fixed, scientifically interpretable entity system and an explicit report of the sensitivity to resolution. They do not identify a universally optimal granularity.

\subsection{Comparison with kernel-density and grid constructions}\label{supp:sec:competitor-simulation}

This subsection scores the PN estimates and the KDE and grid constructions of Section~\ref{supp:sec:application-kde-grid} against a known truth, which the application data do not provide. All constructions are computed from the same simulated GPS records and compared with the known time allocation $T_{e,n}^{\star}$ and, for daily-pattern clustering, with the generating day types. Four results follow. For the time allocation, the competitors are at best about as accurate as the time-weighted PN estimators, and at the higher noise level none approaches the adjusted PN estimator. At coverage levels 0.95 and 0.99, the PN activity spaces are closer to the true ones in all 36 settings, whereas at level 0.90 the ordinary grid is closer in 21 of the 36 settings. For clustering, the time-weighted KDE is the most accurate under irregular sampling when the patterns differ in the places visited, and only the PN sequences separate patterns that differ in the order of visits. For travel between anchor locations, the composed PN activity space captures more of the travel time than each competitor in every setting (Section~\ref{supp:sec:travel-simulation}).

 We use 100 new replicates of the design of Section~\ref{supp:sec:timestamp-generation}: common 90-day latent paths with nested $n\in\{7,30,90\}$ prefixes, nominal $m\in\{159,479,1439\}$, both timestamp designs and $\sigma\in\{0.05,0.10\}$. The GPS errors of each replicate are shared by all methods. For this comparison the data-generating mechanism was reimplemented in Python. The reimplementation reproduces $T_{e,n}^{\star}$ to machine precision, and its naive, weighted and adjusted MISE agree with Tables~\ref{supp:tab:even-mise} and~\ref{supp:tab:realistic-mise} within two combined Monte Carlo standard errors in all 108 cells. Because the replicates are new, the PN entries of Table~\ref{supp:tab:competitor-mise} differ from those tables within this error.

{\bf Competitors.} We compare Methods~1--3 with four constructions. KDE-U is ordinary unweighted quartic KDE of all records of the first $n$ days followed by density ranking \citep{chen2020measuring}, as in the application. KDE-W is the same construction with the time weights $w^{\mathrm{cyc}}_{i,j}/n$ in both the density estimate and the ranking, so that the coverage level refers to time rather than to records. This variant is not used in the application. Grid-O and Grid-C are the ordinary and conservative grid time-use estimators of \citet{Adrianpaper}, with daily distributions averaged over days. The KDE and grid activity spaces are formed as in the application: density-ranking level sets for KDE and tie-inclusive cumulative ranking of cells for the grids. The PN activity space is the smallest set of entities whose estimated time exceeds $\gamma$. Unlike in the application, the PN entities are ranked jointly over polygons and roads, so that every construction covers both layers. The bandwidth $h\in\{0.1,0.2,0.4,0.8,1.6\}$ and the cell side $\{0.1,0.2,0.4,0.8\}$, in map units, range from the noise scale to the scale of the map. For each setting and criterion we report the value with the best mean result, selected using the known truth, which favors the competitors. The KDE is evaluated by linear binning and fast Fourier transform on a raster of the window with spacing 0.02.

{\bf Criteria.} Both criteria use the known allocation. For time allocation, each method's output is mapped to the 18 entities through the PN decision cells $D_e$. For KDE this is the estimated mass in $D_e$. For the grids, the mass of each cell is split among the decision cells in proportion to area. The MISE is then defined as in Section~\ref{supp:sec:estimator-comparison}. This mapping uses the same partition as the PN assignment, and it is the most favorable mapping available to the competitors.

For activity-space recovery, let $\mathcal{AS}^{\star}_{\gamma}$ be the smallest set of entities whose expected time $T_{e,n}^{\star}$ exceeds $\gamma$. As noted in the main text, this computational rule differs from the definition given there only when a cumulative proportion equals $\gamma$ exactly. For an estimated activity space $\mathcal R$, which is a set of entities for PN and a region of the plane for KDE and grid, let $c_e(\mathcal R)$ be the share of the true time of entity $e$ whose latent location lies in $\mathcal R$. We report
\[
\Theta_{\gamma}(\mathcal R)=\sum_{e\in\calE}T_{e,n}^{\star}\,\bigl|c_e(\mathcal R)-\ind\{e\in \mathcal{AS}^{\star}_{\gamma}\}\bigr|,
\]
the true time in the symmetric difference between $\mathcal R$ and $\mathcal{AS}^{\star}_{\gamma}$. It adds the time of the entities of $\mathcal{AS}^{\star}_{\gamma}$ that $\mathcal R$ misses to the time of the other entities that $\mathcal R$ includes. The true time coverage is $\zeta_{\gamma}(\mathcal R)=\sum_{e}T_{e,n}^{\star}c_e(\mathcal R)$. KDE and grid methods target the density of records and the time in raster cells. These criteria assess them on the question addressed in this paper, the time spent in places and on roads, and not as estimators of their own targets.

{\bf Time allocation.} The competitors are at best about as accurate as the time-weighted PN estimators, and at $\sigma=0.10$ none approaches the adjusted PN estimator (Table~\ref{supp:tab:competitor-mise}, for $m=479$). Over all 36 settings, the adjusted PN estimator has a smaller MISE than each competitor by more than two Monte Carlo standard errors of the paired difference in 125 of the 144 comparisons, and the other 19 comparisons, all at $\sigma=0.05$, are within that margin. The results for $m=159$ and $m=1439$ show the same pattern as the table.

The best bandwidth and the best ordinary-grid cell are the smallest values considered in every setting. As $h\to0$, the KDE-U and KDE-W allocations converge to the naive and to the weighted estimator, respectively, so on this criterion smoothing can only add error. Under irregular sampling KDE-U inherits the bias of equal record weights. At $\sigma=0.05$ its MISE is between $176\times10^{-4}$ and $214\times10^{-4}$, against at most $11.2\times10^{-4}$ for the time-weighted estimators. Time weighting removes this bias, and at $\sigma=0.05$ KDE-W is close to the PN estimators. At $\sigma=0.10$ no competitor approaches the adjusted PN estimator. At $n=90$ their MISE is between $28.7\times10^{-4}$ and $32.5\times10^{-4}$, and $265\times10^{-4}$ for KDE-U under irregular sampling, against $1.16\times10^{-4}$ and $1.58\times10^{-4}$ for the adjusted estimator. Smoothing and cell aggregation move time across the small decision cells of polygons that lie next to roads, and the competitors have no counterpart of the neighbor-consistency adjustment. The conservative grid has MISE above $17\times10^{-4}$ in every setting because it discards the intervals between consecutive records in different cells, which removes most travel time.

\begin{table}[!htbp]
\centering\small
\setlength{\tabcolsep}{3pt}
\begin{tabular}{llr rrr rrrr}\toprule
 & & & \multicolumn{3}{c}{PN} & \multicolumn{4}{c}{Competitors}\\\cmidrule(lr){4-6}\cmidrule(lr){7-10}
Timestamps & $\sigma$ & $n$ & Naive & Weighted & Adjusted & KDE-U & KDE-W & Grid-O & Grid-C\\\midrule
Even & 0.05 & 7 & 10.69 & 10.63 & 10.63 & 10.74 & 10.66 & 10.84 & 53.48\\
 &  & 30 & 2.21 & 2.19 & 2.19 & 2.26 & 2.23 & 2.36 & 45.96\\
 &  & 90 & 0.78 & 0.75 & 0.74 & 0.85 & 0.81 & 0.97 & 43.33\\
\addlinespace[2pt]
 & 0.10 & 7 & 28.55 & 28.06 & 11.07 & 39.21 & 38.63 & 39.48 & 45.37\\
 &  & 30 & 19.41 & 18.96 & 2.55 & 29.93 & 29.39 & 29.92 & 31.51\\
 &  & 90 & 18.65 & 18.21 & 1.16 & 29.52 & 28.98 & 29.46 & 29.09\\
\addlinespace[2pt]
Irregular & 0.05 & 7 & 203.8 & 10.74 & 10.79 & 205.4 & 10.70 & 12.17 & 63.42\\
 &  & 30 & 184.9 & 2.22 & 2.23 & 186.7 & 2.24 & 3.20 & 56.82\\
 &  & 90 & 176.2 & 0.76 & 0.76 & 178.0 & 0.82 & 1.76 & 52.89\\
\addlinespace[2pt]
 & 0.10 & 7 & 266.3 & 26.35 & 11.50 & 289.1 & 36.62 & 40.87 & 68.57\\
 &  & 30 & 249.9 & 18.88 & 3.02 & 272.8 & 29.34 & 33.36 & 41.29\\
 &  & 90 & 241.8 & 18.05 & 1.58 & 264.7 & 28.72 & 32.53 & 29.84\\
\bottomrule\end{tabular}
\caption{Time allocation in the competitor comparison: MISE $\times10^4$ from 100 replicates with nominal $m=479$. KDE and grid outputs are mapped to the 18 entities through the PN decision cells. Each competitor uses the bandwidth or cell side with the smallest MISE in each setting: $h=0.1$ and cell side 0.1 for KDE and Grid-O in every setting, and cell sides 0.1--0.4 for Grid-C. Monte Carlo standard errors are at most 13\% of the reported values.}\label{supp:tab:competitor-mise}
\end{table}

{\bf Activity spaces.} Table~\ref{supp:tab:competitor-sets} reports $\Theta_{\gamma}$ for $n=30$ days, which is close to the 25 days of the application. At $\gamma=0.95$ and $\gamma=0.99$, the activity spaces of the adjusted PN estimator are closer to the true ones than those of every competitor in all 36 settings, by more than two Monte Carlo standard errors of the paired difference. At $n=30$ and $\gamma=0.95$, $\Theta_{0.95}$ is 1.2--2.2\% of the time for the adjusted PN estimator and 4.9--6.9\% for the competitors. The difference does not lie in the amount of time covered: all constructions except the conservative grid cover 93--96\% of the true time. The competitors capture about the right amount of time, but not the right places and roads.

\begin{figure}[htbp]
\centering
\includegraphics[width=.98\linewidth]{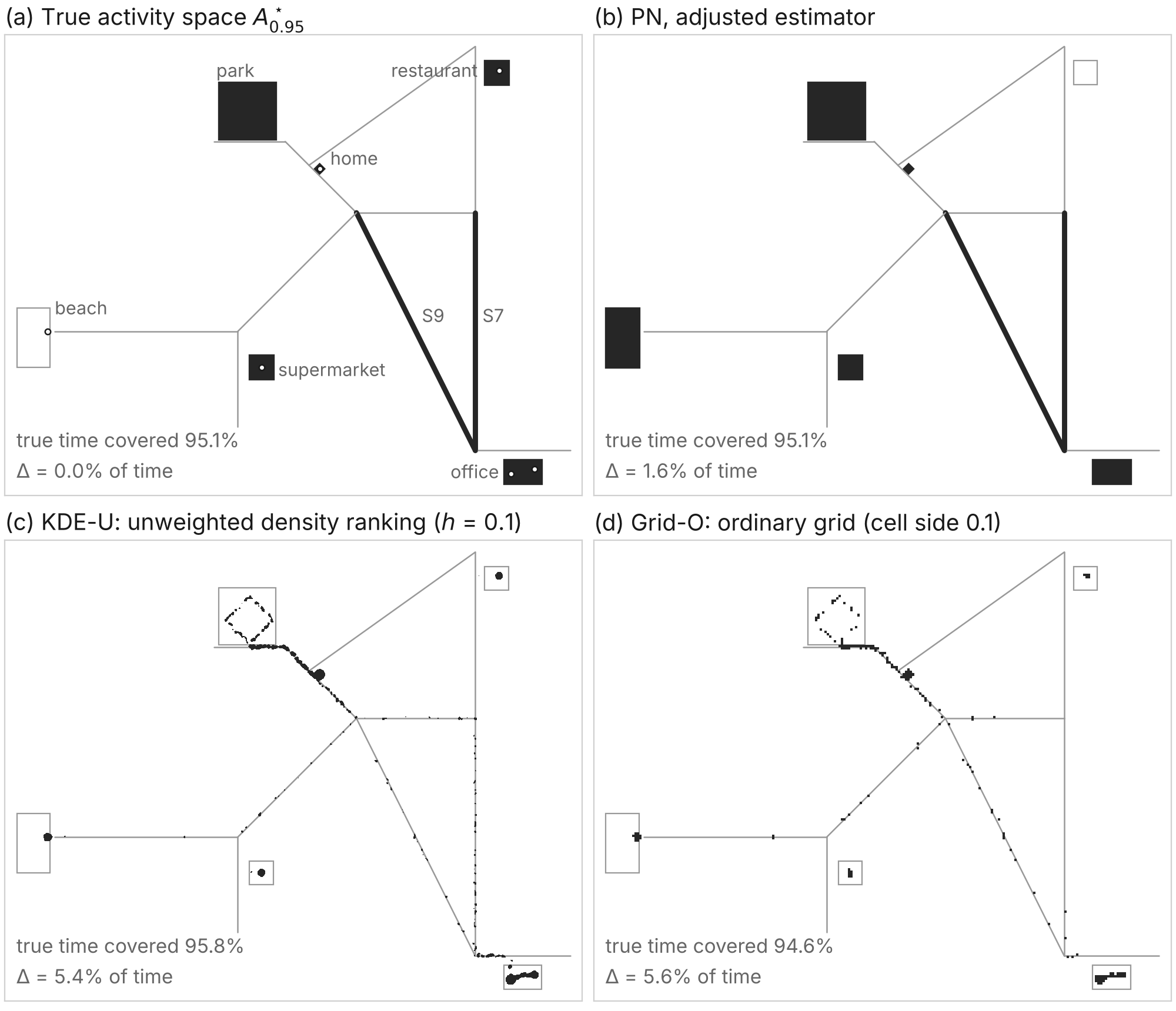}
\caption{Level-0.95 activity spaces in one replicate fixed in advance (replicate 1: irregular timestamps, $\sigma=0.05$, $n=30$, nominal $m=479$). (a) True activity space $\mathcal{AS}^{\star}_{0.95}$, with open circles at the points where stays take place (two in the office polygon: the office and the office cafe). (b) Adjusted PN estimator. (c) KDE-U and (d) Grid-O, each with the tuning value that minimizes the mean $\Theta_{0.95}$ in this setting. Filled polygons and thick road segments form the set (a, b), and the filled area is the estimated region (c, d). Each panel gives the true time covered and $\Theta_{0.95}$ for this replicate.}\label{supp:fig:competitor-map}
\end{figure}

Density and cell rankings favor time spent at one location over time spread along a corridor. The two commute road segments, S7 and S9 in Figure~\ref{supp:fig:competitor-map}, belong to $\mathcal{AS}^{\star}_{0.95}$ with about 1\% of the time each, spread along 10--11 map units. The KDE and grid regions capture between 0 and 12\% of their time on average, against 70--100\% for the adjusted PN estimator. The comparison of travel between anchor locations in Section~\ref{supp:sec:travel-simulation} measures this in all settings and on a second map. In most replicates the KDE and ordinary-grid regions also include the beach, where less time is spent but at a single anchor point, and the road segments next to home, which fall inside the high-density region around home. 

At $\gamma=0.90$ the ordinary grid does better than PN, for the same reason. The set $\mathcal{AS}^{\star}_{0.90}$ consists of home, office and supermarket, with 90.9\% of the time at $n=30$, and the park (1.38\%) nearly ties with the supermarket (1.44\%). The ordinary grid at its best cell recovers this set more often than PN, because its preference for concentrated time favors the supermarket over the park, whose time is spread along a loop. At this level it is better than the adjusted PN estimator in 21 of the 36 settings. The conservative grid omits travel time, and its true time coverage $\zeta_{\gamma}$ is below $\gamma$ in every setting and at every level.

\begin{table}[!htbp]
\centering\small
\setlength{\tabcolsep}{3pt}
\begin{tabular}{llr rr rr rr}\toprule
 & & & \multicolumn{2}{c}{PN} & \multicolumn{4}{c}{Competitors}\\\cmidrule(lr){4-5}\cmidrule(lr){6-9}
Timestamps & $\sigma$ & $\gamma$ & Weighted & Adjusted & KDE-U & KDE-W & Grid-O & Grid-C\\\midrule
Even & 0.05 & 0.90 & 1.33 & 1.29 & 1.50 & 1.50 & 1.04 & 3.59\\
 &  & 0.95 & 1.19 & 1.20 & 5.35 & 5.35 & 5.10 & 6.79\\
 &  & 0.99 & 0.75 & 0.75 & 1.29 & 1.29 & 1.29 & 7.25\\
\addlinespace[2pt]
 & 0.10 & 0.90 & 2.17 & 1.72 & 1.54 & 1.54 & 1.47 & 2.71\\
 &  & 0.95 & 2.10 & 2.15 & 5.23 & 5.23 & 5.09 & 6.10\\
 &  & 0.99 & 0.85 & 0.79 & 1.23 & 1.23 & 1.25 & 6.69\\
\addlinespace[2pt]
Irregular & 0.05 & 0.90 & 1.31 & 1.29 & 1.64 & 1.53 & 1.08 & 3.60\\
 &  & 0.95 & 1.21 & 1.18 & 5.29 & 5.16 & 5.08 & 6.86\\
 &  & 0.99 & 0.77 & 0.77 & 1.31 & 1.45 & 1.46 & 6.81\\
\addlinespace[2pt]
 & 0.10 & 0.90 & 2.12 & 1.72 & 1.66 & 1.61 & 1.45 & 3.03\\
 &  & 0.95 & 2.10 & 2.23 & 5.18 & 4.99 & 4.92 & 6.00\\
 &  & 0.99 & 0.90 & 0.82 & 1.29 & 1.40 & 1.40 & 6.22\\
\bottomrule\end{tabular}
\caption{Activity-space recovery in the competitor comparison: $\Theta_{\gamma}\times100$, the true time (percent of the day) in the symmetric difference between the estimated and the true level-$\gamma$ activity space, from 100 replicates with $n=30$ and nominal $m=479$. Each competitor uses the tuning value with the smallest mean $\Theta_{\gamma}$ in each setting. Monte Carlo standard errors are below 9\% of the reported values.}\label{supp:tab:competitor-sets}
\end{table}

{\bf Daily-pattern clustering.} We also cluster the first $n\in\{30,90\}$ days of each replicate and compare the partitions with the generating day types through the adjusted Rand index (ARI). The PN clustering is the procedure of Section~\ref{supp:sec:map-smm-simulation}: adjustment with distance $2\sigma$, the loop filter of Section~\ref{supp:sec:loop-filter} and the dwell-time--weighted edit dissimilarity of Section~\ref{subsec:clustering-trajectory}. Its loop threshold was fixed at 15 minutes for $\sigma=0.05$ and $m=1439$. We report this fixed threshold and, so that PN is tuned on the same terms as the competitors, the best threshold among 5, 15, 30, 60, 120 and 216 minutes. The last value equals the application's 0.15 day. The competitors are the Hellinger dissimilarities of Section~\ref{supp:sec:clustering-comparators} between daily KDE surfaces (KDE-U and KDE-W, with $h\in\{0.2,0.4,0.8,1.6\}$ on a raster with spacing 0.05) and between daily ordinary grid distributions (Grid-O), each at its best tuning value. As a diagnostic, we also cluster the Hellinger dissimilarities between daily PN time-use profiles. They use the PN representation but not the order of visits. All methods use single linkage, cut at the number of generating types present among the $n$ days. This number is design knowledge and is not estimated.

The five patterns above differ in which places are visited. For comparison, we add an order-only variant in which pattern 2 is replaced by pattern 1 with the park trip moved before work. Its places, routes and duration distributions are those of pattern 1, so the two patterns differ only in the order of visits. This variant isolates the contribution of the order information in the edit cost. Table~\ref{supp:tab:competitor-clustering} reports the mean ARI for $n=30$. With $n=90$ the conclusions below are unchanged, and the largest differences are decreases of up to 0.15 in the mean ARI of PN at $m=159$.

Table~\ref{supp:tab:competitor-clustering} gives two results. When the patterns differ only in the order of visits (panel b), the PN sequences recover the types with mean ARI 0.89--1.00 at the best threshold, whereas the order-free summaries cannot separate the two weekday patterns and their mean ARI falls to 0.55--0.59. When the patterns differ in the places visited (panel a), the PN sequences have no advantage, and under irregular sampling the time-weighted KDE does best. In panel (a) under regular sampling, PN with its best threshold and both KDE variants recover the generating types, with mean ARI at least 0.99, and the ordinary grid falls to 0.71--0.72 at $m=159$. Under irregular sampling the time-weighted KDE has mean ARI 0.96--1.00. PN reaches 0.83--1.00 at $\sigma=0.05$ and 0.71--0.95 at $\sigma=0.10$, and the unweighted KDE of the application reaches 0.78--0.96.

The loss of the PN sequences under irregular sampling comes from the edit cost and not from the PN representation, because the PN time-use profiles nearly match the time-weighted KDE (0.88--1.00). Records are sparse at night under irregular sampling, and home records assigned to the adjacent road segment S3 can then carry more than an hour of weight. Such an element survives the adjustment and the loop filter and splits the home stay. Its edit cost to the other days of its type then includes the shorter part of that stay, and it exceeds the cost that separates patterns 1 and 2, which differ by a one-hour restaurant visit.

The loop threshold and the cut height affect these results. The fixed 15-minute threshold loses accuracy mainly under sparse sampling and at the higher noise level. The fixed height 0.008 of Section~\ref{supp:sec:map-smm-simulation} does not transfer to sparser sampling, with mean ARI 0.04--0.15 at $m=159$. Average linkage improves the ordinary grid and the unweighted KDE at $m=159$ but does not change these conclusions.

\begin{table}[!htbp]
\centering\small
\setlength{\tabcolsep}{3pt}
\begin{tabular}{llr rr rrr r}\toprule
 & & & \multicolumn{2}{c}{PN} & \multicolumn{3}{c}{Competitors} & Diagnostic\\\cmidrule(lr){4-5}\cmidrule(lr){6-8}\cmidrule(lr){9-9}
Timestamps & $\sigma$ & $m$ & Fixed & Best & KDE-U & KDE-W & Grid-O & PN profile\\\midrule
\multicolumn{9}{l}{\emph{(a) Design of Section~\ref{supp:sec:timestamp-generation}}}\\
Even & 0.05 & 159 & 1.00 & 1.00 & 1.00 & 1.00 & 0.72 & 1.00\\
 &  & 479 & 1.00 & 1.00 & 1.00 & 1.00 & 1.00 & 1.00\\
 &  & 1439 & 1.00 & 1.00 & 1.00 & 1.00 & 1.00 & 1.00\\
\addlinespace[2pt]
 & 0.10 & 159 & 0.58 & 0.99 & 1.00 & 1.00 & 0.71 & 1.00\\
 &  & 479 & 0.99 & 1.00 & 1.00 & 1.00 & 1.00 & 1.00\\
 &  & 1439 & 1.00 & 1.00 & 1.00 & 1.00 & 1.00 & 1.00\\
\addlinespace[2pt]
Irregular & 0.05 & 159 & 0.81 & 0.83 & 0.78 & 0.97 & 0.70 & 0.96\\
 &  & 479 & 0.99 & 0.99 & 0.95 & 1.00 & 0.96 & 1.00\\
 &  & 1439 & 1.00 & 1.00 & 0.96 & 1.00 & 1.00 & 1.00\\
\addlinespace[2pt]
 & 0.10 & 159 & 0.57 & 0.71 & 0.78 & 0.96 & 0.71 & 0.88\\
 &  & 479 & 0.70 & 0.87 & 0.95 & 1.00 & 0.96 & 0.98\\
 &  & 1439 & 0.87 & 0.95 & 0.96 & 1.00 & 1.00 & 1.00\\
\midrule
\multicolumn{9}{l}{\emph{(b) Order-only variant}}\\
Even & 0.05 & 159 & 1.00 & 1.00 & 0.56 & 0.56 & 0.56 & 0.56\\
 &  & 479 & 1.00 & 1.00 & 0.58 & 0.58 & 0.58 & 0.56\\
 &  & 1439 & 1.00 & 1.00 & 0.59 & 0.59 & 0.57 & 0.58\\
\addlinespace[2pt]
 & 0.10 & 159 & 0.83 & 1.00 & 0.57 & 0.57 & 0.56 & 0.57\\
 &  & 479 & 1.00 & 1.00 & 0.58 & 0.58 & 0.57 & 0.58\\
 &  & 1439 & 1.00 & 1.00 & 0.59 & 0.59 & 0.57 & 0.58\\
\addlinespace[2pt]
Irregular & 0.05 & 159 & 0.96 & 0.96 & 0.55 & 0.57 & 0.56 & 0.56\\
 &  & 479 & 1.00 & 1.00 & 0.56 & 0.56 & 0.56 & 0.56\\
 &  & 1439 & 1.00 & 1.00 & 0.56 & 0.57 & 0.56 & 0.57\\
\addlinespace[2pt]
 & 0.10 & 159 & 0.82 & 0.89 & 0.55 & 0.57 & 0.56 & 0.56\\
 &  & 479 & 0.95 & 0.99 & 0.56 & 0.56 & 0.56 & 0.57\\
 &  & 1439 & 0.99 & 1.00 & 0.57 & 0.57 & 0.56 & 0.57\\
\bottomrule\end{tabular}
\caption{Daily-pattern clustering in the competitor comparison: mean ARI between the partition and the generating day types, single linkage cut at the known number of types, 100 replicates with $n=30$. PN uses the fixed 15-minute loop threshold or the best threshold among 5--216 minutes, and each competitor uses its best tuning value. The PN profile column is a diagnostic: the Hellinger dissimilarity between daily PN time-use profiles. Monte Carlo standard errors are at most 0.023.}\label{supp:tab:competitor-clustering}
\end{table}

\subsection{Travel between anchor locations}\label{supp:sec:travel-simulation}

At level 0.95, the composed PN activity space captures 74--85\% of the travel time between anchor locations on the reference map and 89--95\% on a second map, against at most 64\% and 75\% for the best competitor in each setting. This separate comparison is needed because the criteria of Section~\ref{supp:sec:competitor-simulation} are dominated by the time at anchor locations. On the reference map (Figure~\ref{supp:fig:competitor-map}), travel takes 8.5\% of the time and the decision cells of road segments receive 6.1\%.

\begin{figure}[htbp]
\centering
\includegraphics[width=.98\linewidth]{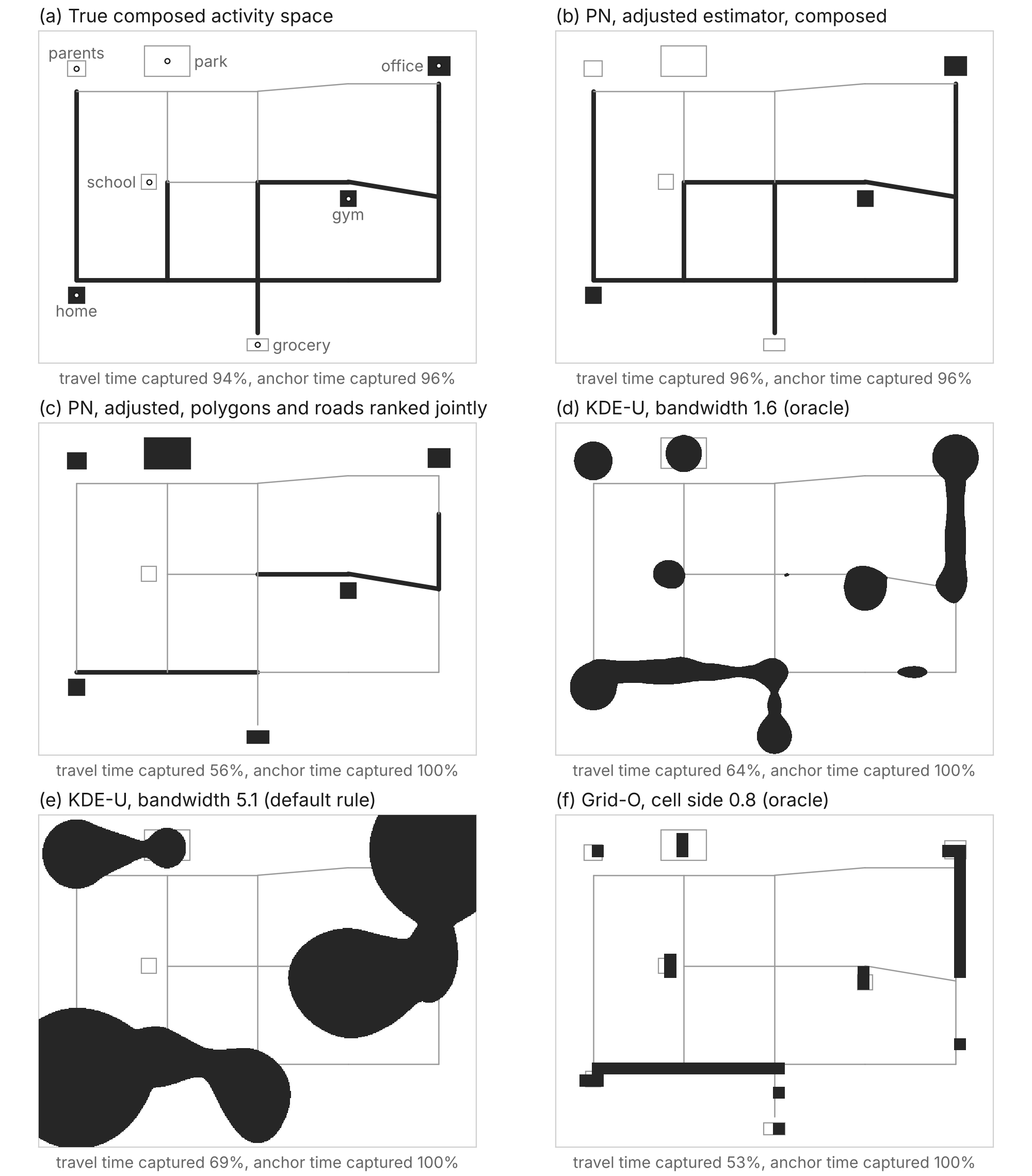}
\caption{Level-0.95 activity spaces on the travel map in one replicate fixed in advance (replicate 1: irregular timestamps, $\sigma=0.05$, $n=30$, nominal $m=479$). (a) True composed activity space, with the anchor locations named. (b) Composed and (c) jointly ranked activity spaces of the adjusted PN estimator. (d) KDE-U with the bandwidth that minimizes the mean $\Theta_{0.95}$ with respect to the true composed activity space in this setting, (e) KDE-U with the default-rule bandwidth of this replicate and (f) Grid-O with the cell side that minimizes the mean $\Theta_{0.95}$. Filled polygons and thick road segments form the set (a--c), and the filled area is the estimated region (d--f). Below each panel are the shares of the true travel time and of the true anchor time captured in this replicate.}\label{supp:fig:travel-map}
\end{figure}

The comparison measures how much of the travel between anchor locations each activity space captures, in all 36 settings, on the reference map and on a second synthetic map, on which travel is a larger part of the day (the travel map, Figure~\ref{supp:fig:travel-map}). The travel map has seven anchor locations, each a small filled polygon (home, office, school, gym, grocery store, park and the home of the individual's parents), and twenty road segments. Twelve routes connect the anchor locations at a constant speed, and several of them share road segments: the segment next to home lies on seven.

On weekdays the individual commutes from home to the office (1.31 hours) and returns through the gym (probability 0.6) or, after a school drop-off in the morning, through the grocery store (probability 0.4). On weekend days the individual visits the park, the parents' home or the grocery store, with probabilities 0.4, 0.3 and 0.3. The days follow the weekly blocks of Section~\ref{supp:sec:timestamp-generation}, and the durations vary as there. Travel takes 10.1\% of the time and the decision cells of road segments receive 9.4\%. The travel map uses the timestamps of the reference map, its own latent paths and GPS errors, and 100 replicates of each setting. On the reference map the latent paths, timestamps and GPS errors are those of the comparison of Section~\ref{supp:sec:competitor-simulation}, whose time-allocation and activity-space results are reproduced exactly.

For an activity space $\mathcal R$, we compute three shares from the latent path: the share of the true time at anchor locations (stays) whose latent location lies in $\mathcal R$, the share of the true travel time (time on routes), and the share of the true road time (time whose latent location lies in the decision cell of a road segment). The travel-time share does not use the PN entities. For a route $r$, let $c_r(\mathcal R)$ be the share of its expected travel time whose latent location lies in $\mathcal R$. Route $r$ is recovered when $c_r(\mathcal R)\ge0.95$, and the route-recovery rate is the share of the expected travel time that is spent on routes recovered in full.

Besides the jointly ranked PN set used in Section~\ref{supp:sec:competitor-simulation}, we evaluate the composed activity space of Section~\ref{sec:activity-space}, the union of the level-$\gamma$ sets of the polygon and road layers, each layer normalized separately. Its true counterpart $\mathcal{AS}^{\mathcal{A},\star}_{\gamma}\cup\mathcal{AS}^{\mathcal{L},\star}_{\gamma}$ is formed from $T^{\star}_{e,n}$.

Each competitor is tuned in two ways. The oracle tuning is the candidate value of Section~\ref{supp:sec:competitor-simulation} with the smallest mean $\Theta_{\gamma}$, computed with the true composed activity space in place of $\mathcal{AS}^{\star}_{\gamma}$. The default rules use no knowledge of the truth and are computed in each replicate from the records used. For KDE we use the normal-reference bandwidth with robust scale, $h=\sqrt{8}\,(s_1s_2)^{1/2}n_{\mathrm{eff}}^{-1/6}$, where $s_j=\min\{\mathrm{SD}_j,\mathrm{IQR}_j/1.349\}$ for coordinate $j$, $n_{\mathrm{eff}}$ is the effective number of records and the factor $\sqrt{8}$ converts the Gaussian bandwidth to the quartic kernel. For the grids we use the Freedman--Diaconis cell side $2\,\mathrm{IQR}_j\,N^{-1/3}$, where $N$ is the number of records, averaged geometrically over the two coordinates. The rules give bandwidths of 1.8--10.1 and cell sides of 0.31--3.7 map units, mostly outside the ranges of candidate values, and they are applied at their own values. We also report the MISE over the road segments next to the all-entity MISE.

The design, the criteria and the comparisons were fixed in a protocol before any replicate was generated. The protocol is part of the code archive that accompanies the article. It records one change, made after the first replicate was examined and before the remaining replicates were generated, and it lists the analyses added after interim results.

Table~\ref{supp:tab:travel-design} reports the design closest to the application. At level 0.95 every construction except the conservative grid covers 94--96\% of the true time, and every construction captures 95--100\% of the anchor time. The constructions differ in the travel time. The composed PN activity space captures 80--81\% of it on the reference map and 94\% on the travel map, as much as its true counterpart, and it recovers the routes that carry 48--50\% and 77--78\% of the travel time. The KDE and ordinary-grid regions capture 42--60\% and 50--68\% of the travel time with either tuning, and recover at most 21\% of it in full. The conservative grid captures at most 15\%. Ranked jointly, the PN entities capture 52--57\% of the travel time, about as much as the competitors and as the true jointly ranked set. When polygons and road segments are ranked together, as in a density or cell ranking, time spent at an anchor location outranks time spread along a road. The gain of the composed activity space comes from normalizing the road layer separately, which requires a road layer.

\begin{table}[htbp]
\centering\small
\setlength{\tabcolsep}{4pt}
\begin{tabular}{l rrrrr rrrrr}\toprule
 & \multicolumn{5}{c}{Reference map} & \multicolumn{5}{c}{Travel map}\\\cmidrule(lr){2-6}\cmidrule(lr){7-11}
Activity space & Anchors & Travel & Roads & Routes & All & Anchors & Travel & Roads & Routes & All\\\midrule
True, composed & 97 & 80 & 96 & 48 & 95 & 96 & 94 & 95 & 73 & 95\\
True, joint ranking & 99 & 52 & 33 & 7 & 95 & 100 & 56 & 54 & 0 & 95\\
\addlinespace[2pt]
PN, composed & 97 & 80--81 & 95--96 & 48--50 & 96 & 96 & 94 & 96 & 77--78 & 96\\
PN, joint ranking & 99 & 52--56 & 34--40 & 7 & 95 & 99 & 57 & 54--55 & 0 & 95\\
\addlinespace[2pt]
KDE-U, oracle & 99--100 & 44--53 & 38--44 & 7--18 & 95--96 & 100 & 52--60 & 49--58 & 0--2 & 95--96\\
KDE-U, default rule & 98--99 & 55--60 & 47--51 & 10--21 & 95--96 & 98--99 & 61--68 & 59--66 & 8--17 & 94--95\\
\addlinespace[2pt]
KDE-W, oracle & 99 & 44 & 38 & 7 & 95 & 100 & 50--52 & 46--49 & 0 & 95\\
KDE-W, default rule & 98 & 55--58 & 47--51 & 10--13 & 95 & 98 & 61--64 & 59--62 & 7--11 & 94\\
\addlinespace[2pt]
Grid-O, oracle & 100 & 42--47 & 32--37 & 7 & 95 & 100 & 50--57 & 48--55 & 0 & 95--96\\
Grid-O, default rule & 100 & 43--47 & 32--34 & 7 & 95 & 100 & 53--55 & 50--52 & 0--2 & 95\\
\addlinespace[2pt]
Grid-C, oracle & 96--97 & 3--9 & 1--4 & 0 & 88--90 & 95--97 & 2 & 0 & 0 & 86--87\\
Grid-C, default rule & 97 & 13--15 & 5--7 & 5--6 & 90 & 96--97 & 3 & 0 & 0 & 87--88\\
\bottomrule\end{tabular}
\caption{Travel between anchor locations, $n=30$, nominal $m=479$, $\gamma=0.95$: percentage of the true time at anchor locations (Anchors), of the true travel time (Travel) and of the true road time (Roads) whose latent location lies in the activity space, route-recovery rate (Routes, the percentage of the travel time on routes with $c_r\ge0.95$) and true time coverage $\zeta_{0.95}$ (All). Each entry is the range of the mean over 100 replicates across the two timestamp designs and the two noise levels. The first two rows are the true activity spaces. Oracle: the tuning value with the smallest mean $\Theta_{0.95}$ with respect to the true composed activity space. Default rule: normal-reference bandwidth or Freedman--Diaconis cell side, computed in each replicate. Monte Carlo standard errors are at most 1.8 percentage points.}\label{supp:tab:travel-design}
\end{table}

Table~\ref{supp:tab:travel-all} extends the comparison to all settings and levels. On both maps, in each of the 36 settings and at each level, the composed PN activity space captures more of the travel time and of the road time, and recovers more of the routes, than each competitor with either tuning, by more than two Monte Carlo standard errors of the paired difference. Table~\ref{supp:tab:travel-routes} reports the routes one by one, and Figure~\ref{supp:fig:travel-map} shows the activity spaces of one replicate.

The competitors do as well as the composed PN activity space, or better, in four respects. They capture more of the anchor time in most comparisons (Table~\ref{supp:tab:travel-all}). At level $\gamma$ the composed activity space omits the polygons that carry the last $1-\gamma$ of the polygon time, for example the school, the park, the grocery store and the parents' home on the travel map at level 0.95, whereas density and cell rankings also include such short stays at a single location. Per route, KDE-U captures more of the evening loop through the park on the reference map, 83\% against 56\% (Table~\ref{supp:tab:travel-routes}). Part of this loop lies inside the park polygon, which is not in the true composed activity space at level 0.95, and the composed PN activity space matches its true counterpart there.

The allocation error on the road segments (Table~\ref{supp:tab:travel-mise}) favors PN only on the reference map, where polygons lie next to road segments and the neighbor-consistency adjustment corrects records that GPS error moves across decision cells. On the travel map the anchor polygons lie away from the roads, the adjustment changes no assignment, and KDE-W and the ordinary grid with their best tuning allocate the road time as accurately as the adjusted estimator, or slightly more accurately. Over the 36 settings of the travel map, a competitor has the smaller road-segment MISE, by more than two Monte Carlo standard errors of the paired difference, in 57 of the 144 comparisons and PN in 57, and the other 30 are within that margin. On the reference map PN has the smaller one in 137 comparisons and a competitor in one.

The last of the four respects concerns the bandwidth. A kernel density region can approach or exceed the travel-time share of the composed PN activity space, but only by covering a large part of the observation window, most of which the individual never visits. In a sensitivity analysis added after interim results (code archive, with $n=30$, nominal $m=479$ and $\gamma=0.95$), KDE regions with $h=12.8$, about half the width of either map, capture 90\% of the travel time on the reference map, more than the composed PN activity space, and 87--89\% on the travel map, while covering 42--47\% and 68--72\% of the observation window. With $h=25.6$ they cover 63--79\% of it. Their $\Theta_{0.95}$ with respect to the true composed activity space stays above that of the composed PN activity space.

The polygons and road segments of the two maps, widened by 0.3 map units on each side, which is three times the larger GPS error, occupy 13\% and 15\% of the observation window. At least two thirds of a kernel density region that captures as much travel time as the composed PN activity space therefore consists of locations that the individual never visits. This bound follows from the geometry of the maps and was computed after the results were seen. The composed PN activity space contains no such location, because it consists of the polygons and road segments themselves. The same is to be expected with real data, because people spend close to 90\% of their time indoors, most of it at home or at work, and about 5\% of it traveling \citep{klepeis2001nhaps,matz2014chaps2}.

\begin{table}[htbp]
\centering\small
\setlength{\tabcolsep}{3pt}
\begin{tabular}{ll r r rr rr rr}\toprule
 & & & & \multicolumn{2}{c}{PN} & \multicolumn{2}{c}{Best competitor} & \multicolumn{2}{c}{PN higher/lower}\\\cmidrule(lr){5-6}\cmidrule(lr){7-8}\cmidrule(lr){9-10}
Map & Share captured & $\gamma$ & True & Composed & Joint & Oracle & Default & Oracle & Default\\\midrule
Reference & Anchors & 0.90 & 97 & 97 & 97--98 & 97--99 & 96--100 & 72/54 & 93/42\\
 &  & 0.95 & 97 & 97 & 98--99 & 98--100 & 98--100 & 29/114 & 27/113\\
 &  & 0.99 & 99 & 98--99 & 99--100 & 99--100 & 99--100 & 9/129 & 0/139\\
\addlinespace[2pt]
 & Travel & 0.90 & 77--78 & 69--77 & 11--22 & 21--27 & 24--44 & 144/0 & 144/0\\
 &  & 0.95 & 80 & 74--85 & 41--57 & 41--63 & 47--64 & 144/0 & 144/0\\
 &  & 0.99 & 99--100 & 94--100 & 81--91 & 76--95 & 85--94 & 144/0 & 144/0\\
\addlinespace[2pt]
 & Roads & 0.90 & 93 & 80--93 & 0--3 & 17--23 & 19--43 & 144/0 & 144/0\\
 &  & 0.95 & 96 & 87--96 & 20--41 & 36--52 & 40--58 & 144/0 & 144/0\\
 &  & 0.99 & 100 & 94--100 & 74--87 & 68--93 & 79--92 & 144/0 & 144/0\\
\addlinespace[2pt]
 & Routes & 0.90 & 41 & 19--41 & 7 & 5--7 & 4--7 & 144/0 & 144/0\\
 &  & 0.95 & 47--48 & 33--58 & 7 & 7--27 & 7--24 & 144/0 & 144/0\\
 &  & 0.99 & 96--100 & 84--98 & 28--61 & 41--86 & 45--78 & 144/0 & 144/0\\
\midrule
Travel & Anchors & 0.90 & 93 & 93 & 97--98 & 97--100 & 97--100 & 4/126 & 2/129\\
 &  & 0.95 & 95--96 & 95--96 & 98--100 & 98--100 & 98--100 & 14/127 & 10/131\\
 &  & 0.99 & 100 & 98--100 & 98--100 & 98--100 & 98--100 & 13/126 & 1/136\\
\addlinespace[2pt]
 & Travel & 0.90 & 89--90 & 83--89 & 15--23 & 10--35 & 22--45 & 144/0 & 144/0\\
 &  & 0.95 & 93--94 & 89--95 & 49--57 & 40--75 & 53--70 & 144/0 & 144/0\\
 &  & 0.99 & 99 & 95--99 & 85--93 & 75--96 & 89--96 & 144/0 & 144/0\\
\addlinespace[2pt]
 & Roads & 0.90 & 92 & 85--92 & 11--19 & 5--32 & 18--43 & 144/0 & 144/0\\
 &  & 0.95 & 95 & 91--97 & 47--55 & 36--74 & 51--69 & 144/0 & 144/0\\
 &  & 0.99 & 100 & 96--100 & 85--92 & 74--96 & 89--96 & 144/0 & 144/0\\
\addlinespace[2pt]
 & Routes & 0.90 & 63 & 31--55 & 0 & 0 & 0--1 & 144/0 & 144/0\\
 &  & 0.95 & 72--73 & 57--80 & 0--2 & 0--12 & 1--17 & 144/0 & 144/0\\
 &  & 0.99 & 94 & 85--94 & 42--73 & 5--83 & 46--88 & 144/0 & 144/0\\
\bottomrule\end{tabular}
\caption{Travel between anchor locations in all 36 settings: range over the settings of the mean percentage of the true anchor, travel and road time captured, and of the route-recovery rate, by map and level $\gamma$. True: the true composed activity space (range over $n$). Composed and Joint: the composed and the jointly ranked activity spaces of the adjusted PN estimator. Best competitor: in each setting, the largest mean among KDE-U, KDE-W, Grid-O and Grid-C with oracle or default-rule tuning. PN higher/lower: numbers of the 144 paired comparisons of the composed PN activity space with a competitor (36 settings, four competitors) in which the composed PN activity space captures more, or less, by more than two Monte Carlo standard errors of the paired difference. Monte Carlo standard errors of the PN entries are at most 2.0 percentage points.}\label{supp:tab:travel-all}
\end{table}

\begin{table}[htbp]
\centering\small
\setlength{\tabcolsep}{3pt}
\begin{tabular}{l r rrrrrr}\toprule
 & & \multicolumn{2}{c}{PN} & \multicolumn{4}{c}{Competitors (oracle)}\\\cmidrule(lr){3-4}\cmidrule(lr){5-8}
Route & Minutes & Composed & Joint & KDE-U & KDE-W & Grid-O & Grid-C\\\midrule
\multicolumn{8}{l}{\emph{Reference map}}\\
Home to office & 22.0 & 100 (100) & 75 (0) & 31 (0) & 24 (0) & 18 (0) & 2 (0)\\
Office to home & 19.8 & 100 (99) & 54 (0) & 26 (0) & 20 (0) & 13 (0) & 2 (0)\\
Home to park to home & 44.0 & 56 (3) & 49 (0) & 83 (31) & 68 (0) & 73 (0) & 4 (0)\\
Office to restaurant & 8.3 & 88 (74) & 55 (0) & 18 (0) & 13 (0) & 10 (0) & 1 (0)\\
Restaurant to home & 4.4 & 82 (0) & 6 (0) & 29 (0) & 25 (0) & 20 (0) & 2 (0)\\
Home to supermarket & 6.0 & 82 (3) & 11 (0) & 34 (0) & 22 (0) & 16 (0) & 2 (0)\\
Supermarket to home & 6.0 & 82 (3) & 11 (0) & 34 (0) & 22 (0) & 16 (0) & 2 (0)\\
Home to beach & 1.6 & 64 (21) & 4 (0) & 19 (0) & 13 (0) & 11 (0) & 1 (0)\\
Beach to home & 1.6 & 64 (21) & 4 (0) & 19 (0) & 13 (0) & 11 (0) & 1 (0)\\
Office to office cafe & 4.4 & 100 (100) & 100 (100) & 100 (100) & 100 (100) & 100 (100) & 16 (0)\\
Office cafe to office & 4.4 & 100 (100) & 100 (100) & 100 (100) & 100 (100) & 100 (100) & 16 (0)\\
\addlinespace[3pt]
\multicolumn{8}{l}{\emph{Travel map}}\\
Home to office & 34.6 & 100 (100) & 61 (0) & 60 (0) & 50 (0) & 57 (0) & 2 (0)\\
Home to school & 8.6 & 94 (0) & 52 (0) & 64 (0) & 58 (0) & 53 (0) & 2 (0)\\
School to office & 16.4 & 87 (52) & 47 (0) & 50 (0) & 39 (0) & 33 (0) & 2 (0)\\
Office to gym & 14.0 & 99 (84) & 69 (1) & 78 (1) & 65 (0) & 60 (0) & 5 (0)\\
Gym to home & 23.5 & 99 (98) & 65 (0) & 59 (0) & 51 (0) & 49 (0) & 2 (0)\\
Office to grocery & 18.0 & 97 (93) & 38 (0) & 45 (0) & 33 (0) & 39 (0) & 2 (0)\\
Grocery to home & 13.0 & 95 (93) & 78 (0) & 86 (17) & 75 (0) & 78 (1) & 2 (0)\\
Home to park & 4.6 & 72 (2) & 42 (0) & 45 (0) & 41 (0) & 37 (0) & 1 (0)\\
Park to home & 4.6 & 72 (2) & 42 (0) & 45 (0) & 41 (0) & 37 (0) & 1 (0)\\
Home to parents & 2.4 & 67 (35) & 16 (3) & 20 (0) & 19 (0) & 9 (0) & 3 (0)\\
Parents to home & 2.4 & 67 (35) & 16 (3) & 20 (0) & 19 (0) & 9 (0) & 3 (0)\\
Home to grocery & 2.8 & 95 (93) & 78 (0) & 86 (17) & 75 (0) & 78 (1) & 2 (0)\\
\bottomrule\end{tabular}
\caption{Capture of each route, $n=30$, nominal $m=479$, irregular timestamps, $\sigma=0.05$, $\gamma=0.95$: mean percentage $c_r$ of the true travel time on the route whose latent location lies in the activity space and, in parentheses, the percentage of the 100 replicates in which the route is recovered ($c_r\ge0.95$). Minutes: expected travel time on the route per day. PN uses the adjusted estimator, and the competitors use the oracle tuning. Monte Carlo standard errors of the means are at most 4.3 percentage points.}\label{supp:tab:travel-routes}
\end{table}

\begin{table}[htbp]
\centering\small
\setlength{\tabcolsep}{2.5pt}
\begin{tabular}{lll rrrrr rrrrr}\toprule
 & & & \multicolumn{5}{c}{All entities} & \multicolumn{5}{c}{Road segments}\\\cmidrule(lr){4-8}\cmidrule(lr){9-13}
Map & Timestamps & $\sigma$ & PN & KDE-U & KDE-W & Grid-O & Grid-C & PN & KDE-U & KDE-W & Grid-O & Grid-C\\\midrule
Reference & Even & 0.05 & 2.19 & 2.26 & 2.23 & 2.36 & 45.96 & 0.07 & 0.09 & 0.09 & 0.12 & 3.72\\
 &  & 0.10 & 2.55 & 29.93 & 29.39 & 29.92 & 31.51 & 0.21 & 12.02 & 12.03 & 11.92 & 3.74\\
 & Irregular & 0.05 & 2.23 & 186.7 & 2.24 & 3.20 & 56.82 & 0.10 & 0.79 & 0.10 & 0.14 & 3.50\\
 &  & 0.10 & 3.02 & 272.8 & 29.34 & 33.36 & 41.29 & 0.41 & 10.20 & 12.03 & 11.78 & 3.71\\
\addlinespace[3pt]
Travel & Even & 0.05 & 1.90 & 1.95 & 1.90 & 1.95 & 55.13 & 0.08 & 0.08 & 0.08 & 0.07 & 7.78\\
 &  & 0.10 & 1.91 & 1.95 & 1.90 & 1.95 & 50.59 & 0.08 & 0.08 & 0.08 & 0.08 & 7.76\\
 & Irregular & 0.05 & 1.93 & 265.5 & 1.93 & 2.72 & 50.36 & 0.10 & 0.77 & 0.10 & 0.10 & 6.80\\
 &  & 0.10 & 1.94 & 265.8 & 1.93 & 2.77 & 43.05 & 0.10 & 0.80 & 0.10 & 0.10 & 6.73\\
\bottomrule\end{tabular}
\caption{Time allocation on the two maps: MISE $\times10^4$ over all entities and over the road segments, from 100 replicates with $n=30$ and nominal $m=479$. PN is the adjusted estimator. Each competitor uses the tuning value with the smallest MISE over all entities (left) or over the road segments (right) in each setting. The reference-map entries for all entities repeat Table~\ref{supp:tab:competitor-mise}. Monte Carlo standard errors are at most 12\% of the reported values.}\label{supp:tab:travel-mise}
\end{table}

Four limitations apply to the comparisons of this subsection and of Section~\ref{supp:sec:competitor-simulation}. The comparisons use two synthetic maps in which stationary time is spent at single anchor points, which makes anchor locations easy to detect for density-based rankings. Apart from the default rules of the travel comparison, the tuning values are selected using the known truth, which is not possible with real data. Except for the share of travel time, the criteria are defined on the PN entities, so they do not evaluate KDE or grid methods as estimators of their own targets. For clustering, the number of types is taken as known, and the two designs isolate two extremes: types that differ in the places visited and types that differ only in the order of visits.

\clearpage
\section{Proof of Theorem 3.1}\label{supp:sec:proof}
\setcounter{table}{0}\setcounter{figure}{0}

This section proves Theorem~\ref{thm:1}, which bounds the error of the time-weighted estimator $\widehat T_e$ of the mean proportion of time $T_e$ spent in an entity $e$. The proof writes the error as a sum of four terms and bounds each term separately. The four terms are the fluctuation caused by GPS measurement error, the bias caused by assigning observations to an incorrect entity, the error caused by observing the path only at the recorded times, and the variation of time use from day to day. The terms respond to different features of the data: the first two depend on positioning accuracy and on the distance of the true locations from entity boundaries, the third on the length of the gaps between observations, and the fourth on the number of days. This separation allows the main text to state which feature of a GPS study limits the accuracy of an estimated PN activity space.

Section~\ref{supp:sec:setup} states the target and the assumptions. Section~\ref{supp:sec:misclassification} explains when the misclassification probabilities that enter the bound are small. Section~\ref{supp:sec:weights-base} defines the time weights and states the bound on the sampling error. Section~\ref{supp:sec:theorem} states and proves the theorem, and the remarks that follow the proof specify where the two visit assumptions are used and give explicit bounds under Gaussian measurement error. Section~\ref{supp:sec:regular} proves Corollary~\ref{cor:even} for observations evenly spaced in time. Section~\ref{supp:sec:set-recovery} gives a sufficient condition under which the estimated level-$\gamma$ activity space equals the true one.

\subsection{Setup, target, and assumptions}\label{supp:sec:setup}

Fix a finite collection of spatial entities and an assignment convention that resolves geometric overlaps and ties. Let $\Lambda_i(t)$ denote the true entity label on day $i$, and set

\[
 Z_{i,e}(t)=\ind\{\Lambda_i(t)=e\},\qquad
 T_{e,i}=\int_0^1 Z_{i,e}(t)\,dt,\qquad T_e=\E T_{e,i}.
\]

The target $T_e$ is the mean proportion of the day attributed to entity $e$, as in the main text. Under the PN model, the latent spatial path lies in the polygon--network support and $\Lambda_i(t)$ identifies its entity. Each instant is attributed to exactly one entity, so that the proportions $T_e$ sum to one over the entities. Where entities overlap for a positive amount of time, the fixed label convention decides the attribution and is part of the definition of the target. Section~\ref{supp:sec:scope} discusses time spent outside the PN support and targets normalized within a subset of entities.

Let $0\le t_{i,1}<\cdots<t_{i,m_i}\le1$, $m_i\ge2$, be fixed observation times, as in the main text.

 Put $t_{i,0}=0$, $t_{i,m_i+1}=1$, and
\[
 \Delta_n=\max_{i,\,1\le j\le m_i+1}(t_{i,j}-t_{i,j-1}).
\]

Let $\widehat\Lambda_{i,j}$ be a pointwise assignment of the noisy GPS observation and $Y_{i,j,e}=\ind\{\widehat\Lambda_{i,j}=e\}$. The following conditions make the argument precise.
\begin{enumerate}[label=\textbf{A\arabic*.},ref=A\arabic*,leftmargin=*]
\item\label{supp:ass:iid} \textbf{IID daily paths for the baseline.} The daily latent trajectories, and hence $T_{e,1},\ldots,T_{e,n}$, are IID within the population or activity regime under consideration. By definition, $0\le T_{e,i}\le1$, so that $T_{e,i}^2\le T_{e,i}$ and $\Var(T_{e,i})\le T_e(1-T_e)\le1/4$. Proposition~\ref{supp:prop:depend} relaxes the independence condition.
\item\label{supp:ass:noise} \textbf{Conditional measurement mechanism.} 

Write $S_i$ for the latent spatial trajectory on day $i$. Conditional on all paths $S_1,\ldots,S_n$, the observation errors are independent across observations and days, and each error's conditional distribution depends only on its own daily path $S_i$. The basic assignment uses a fixed rule applied separately to each observation. Define
\[
 \pi_{i,j}=\Pr\{\widehat\Lambda_{i,j}\ne \Lambda_i(t_{i,j})\mid S_i\}.
\]
Under this joint conditional model,
\[
 \Pr\{\widehat\Lambda_{i,j}\ne \Lambda_i(t_{i,j})\mid S_1,\ldots,S_n\}=\pi_{i,j}.
\]
Observation times and the time-based weights below are deterministic, so they need not appear in the conditioning notation. Section~\ref{supp:sec:scope} treats the neighbor-consistency adjustment separately.

\item\label{supp:ass:detect} \textbf{Finite visits and detectability.} Almost surely, each label path has finitely many constant runs of positive length. Use a right-continuous convention at internal transitions and its left limit at $1$. A visit is one maximal run, including one touching a day endpoint. Let $V_{i,e}$ count visits to $e$. Every run, for \emph{every} label, contains at least one timestamp whose true label is that run's label. Endpoint membership is interpreted with the same convention. This prevents an unobserved intervening excursion between two sampled equal labels.
\item\label{supp:ass:rate} \textbf{Bounded average visits and temporal resolution.} Write $V_e=\sum_i V_{i,e}$. As $n\to\infty$, with the observation times allowed to change with $n$,
\[
 \frac1n\sum_{e\in\calE}V_e=O_p(1),\qquad
 W_{\max}:=\max_{i,j}W_{i,j}\to0.
\]
An almost-sure bound may replace $O_p(1)$. For IID paths, $\E\sum_eV_{1,e}<\infty$ is a sufficient condition for an almost-sure bounded average by the law of large numbers. Almost-sure finiteness of each individual count alone does not imply a finite mean. Fixed $\calE$ is understood.
\end{enumerate}

Conditions \ref{supp:ass:iid} and \ref{supp:ass:noise} restate the preamble of Assumption~\ref{ass:visits}, and conditions \ref{supp:ass:detect} and \ref{supp:ass:rate} correspond to its items (1) and (2). Condition \ref{supp:ass:noise} is more general than the model of the main text (Section~\ref{subsec:trajectory}), in which the measurement errors are conditionally independent isotropic Gaussians with entity-specific variances, $\varepsilon_{i,j}\mid S_i\sim \normal_2(\bfzero,\sigma^2_{\Lambda_i(t_{i,j})}I_2)$. The proof uses only the conditional independence of the errors and the probabilities $\pi_{i,j}$, so the four-term bound holds for any error distribution that satisfies \ref{supp:ass:noise}. The Gaussian model is needed only for the explicit bounds on $\pi_{i,j}$. These bounds are given after the proof, for a common variance and, in Remark~\ref{supp:rem:entity-variance}, for entity-specific variances.

\subsection{Understanding the misclassification probabilities}\label{supp:sec:misclassification}

\begin{figure}[ht]
\centering
\begin{tikzpicture}[scale=1.2, font=\small]

\fill[gray!10]   (-4,-1.2) rectangle (0,1.45);
\fill[gray!10] (0,-1.2) rectangle (4,1.45);

\draw[thick] (0,-1.2) -- (0,1.45);

\node at (-2.2,1.25) {\(D_e\)};
\node at (2.2,1.25) {neighboring decision cell};

\draw[thick] (-2.1,-0.03) rectangle ++(0.12,0.12);
\node[below left] at (-1.7,0.02) {\(X_{i,j}\)};

\coordinate (C) at (-1.5,0.15);

\draw[densely dashed] (C) circle (0.85);

\draw[thin] (C) -- ++(-45:0.85);
\node at (-1.2,-0.32) {\(r_{i,j,0.95}\)};

\filldraw[black] (C) circle (1.6pt);
\node[above] at (-1.5,0.18) {\(X^{\mathrm{true}}_{i,j}\)};

\draw[dashed] (C) -- (0,0.15);
\node[above] at (-0.3,0.18) {\(d_{i,j}\)};

\node[align=left] at (2.1,-0.55)
{\(\pi_{i,j}\) is small when\\[2pt] \(d_{i,j}\ge r_{i,j,0.95}\)};

\end{tikzpicture}
\caption{Misclassification occurs only when measurement error pushes the observed location across the assignment boundary. Therefore, if the true location is more than \(r_{i,j,0.95}\) from the boundary, the misclassification probability is at most \(0.05\).}
\label{supp:fig:piij-bound}
\end{figure}
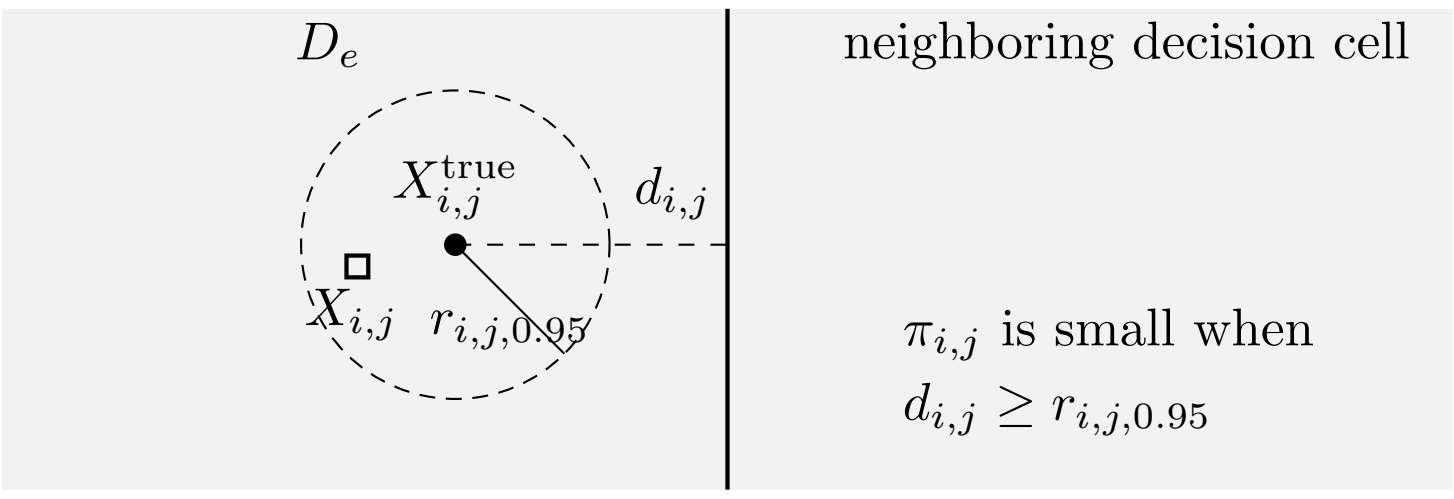

The misclassification probability $\pi_{i,j}$ in Theorem~\ref{thm:1} is small whenever the true location lies farther from the boundary of its decision cell than the accuracy radius of the GPS fix. Figure~\ref{supp:fig:piij-bound} illustrates this for a fixed pointwise assignment rule with fixed observation times. Conditional on $S_i$, if the true point's distance to the complement of its assigned decision cell is $d_{i,j}$, misclassification requires $\|\varepsilon_{i,j}\|\ge d_{i,j}$. A conditional 95\% accuracy radius $r_{i,j,0.95}$ satisfying $\Pr\{\|\varepsilon_{i,j}\|\le r_{i,j,0.95}\mid S_i\}=0.95$ therefore gives $\pi_{i,j}\le0.05$ when $d_{i,j}\ge r_{i,j,0.95}$. The theorem does not require misclassification to be rare for every observation. A receiver performance specification alone would not establish this radius for every smartphone fix, especially near entity boundaries or under multipath.

\subsection{Time weights and the crossing approximation}\label{supp:sec:weights-base}

The baseline theorem uses the endpoint-completed midpoint weights $W_{i,j}$ of the main text:
\begin{equation}\label{supp:eq:v}
\begin{split}
W_{i,1}&=(t_{i,1}+t_{i,2})/2,\\
W_{i,j}&=(t_{i,j+1}-t_{i,j-1})/2,\quad 1<j<m_i,\\
W_{i,m_i}&=1-(t_{i,m_i-1}+t_{i,m_i})/2.
\end{split}
\end{equation}
They are nonnegative and sum to one on each day. Define the estimated, sampled-true and true daily averages, so that $A_{e,n}=\widehat T_e$,
\[
 A_{e,n}=\frac1n\sum_{i,j}W_{i,j}Y_{i,j,e},\quad
 B_{e,n}=\frac1n\sum_{i,j}W_{i,j}Z_{i,e}(t_{i,j}),\quad
 C_{e,n}=\frac1n\sum_iT_{e,i}.
\]

For consecutive \emph{actual} timestamps define
\[
 \mathcal I_{e,n}=\{(i,j):2\le j\le m_i,\
 Z_{i,e}(t_{i,j-1})\ne Z_{i,e}(t_{i,j})\},
\]
and $R_{e,n}=n^{-1}\sum_{(i,j)\in\mathcal I_{e,n}}(t_{i,j}-t_{i,j-1})$. The quantity $R_{e,n}$ is the total length, per day on average, of the gaps between consecutive observations at which the true membership in $e$ differs. The set $\mathcal I_{e,n}$ is defined from the true labels at the observation times. It is not observable, and it enters only the error bound. The times $0$ and $1$ delimit the endpoint gaps and are not observation times.

\begin{lemma}[Quadrature and crossing bound]\label{supp:lem:cross}
Under \ref{supp:ass:detect},
\begin{equation}\label{supp:eq:cross}
 |B_{e,n}-C_{e,n}|\le R_{e,n}
 \le\Delta_n\frac{\mathrm{card}(\mathcal I_{e,n})}{n}
 \le\frac{2\Delta_n V_e}{n}.
\end{equation}
Moreover $\Delta_n\le2W_{\max}\le3\Delta_n$.
\end{lemma}

Lemma~\ref{supp:lem:cross} controls the error due to observing the path only at the recorded times. Replacing the time integral by the weighted sum of true labels costs at most the length of the gaps across which the membership in $e$ changes, and this cost is at most $2\Delta_n$ for each visit. The lemma is proved as the bound on Term (III) in the proof of Theorem~\ref{supp:thm:main}.

\subsection{The baseline theorem and its proof}\label{supp:sec:theorem}

Define the conditional noise and bias scales

\begin{equation}\label{supp:eq:ab}
 a_n=\frac1n\sqrt{\sum_{i,j}W_{i,j}^{2}\pi_{i,j}},\qquad
 b_n=\frac1n\sum_{i,j}W_{i,j}\pi_{i,j}.
\end{equation}

The scale $a_n$ bounds the fluctuation due to measurement error, and $b_n$ bounds the assignment bias. Both are the same for every entity $e$, because the probability $\pi_{i,j}$ of assignment to \emph{any} incorrect entity bounds the probability of an incorrect membership indicator for each entity. Both are random, because the probabilities $\pi_{i,j}$ depend on the latent paths. The right-hand side of Eq.~\eqref{supp:eq:HP} is therefore random, and the rate statement of the theorem uses deterministic sequences that bound the random scales.

\begin{theorem}[Baseline time-use error bound]\label{supp:thm:main}
Under \ref{supp:ass:iid}--\ref{supp:ass:detect}, for any $0<\eta<1/2$, with probability at least $1-2\eta$,
\begin{equation}\label{supp:eq:HP}
 |\widehat T_e-T_e|
 \le\frac{a_n}{\sqrt\eta}+b_n+R_{e,n}
       +\sqrt{\frac{T_e(1-T_e)}{n\eta}}.
\end{equation}
The last term is at most $1/(2\sqrt{n\eta})$.
Under \ref{supp:ass:rate}, the sampling term is $O_p(\Delta_n)$. If deterministic sequences $\alpha_n,\beta_n,\delta_n$ satisfy $a_n=O_p(\alpha_n)$, $b_n=O_p(\beta_n)$ and $\Delta_n=O(\delta_n)$, then
\begin{equation}\label{supp:eq:rate}
 |\widehat T_e-T_e|=O_p(\alpha_n+\beta_n+\delta_n+n^{-1/2}).
\end{equation}
\end{theorem}

The theorem gives a sufficient condition for consistency: $\widehat T_e$ is consistent when the scales $\alpha_n$, $\beta_n$ and $\delta_n$ vanish as $n\to\infty$. Denser sampling alone does not remove a persistent assignment bias. Because signed assignment errors may cancel, a bias bound that does not vanish does not imply that $\widehat T_e$ is inconsistent.

\begin{proof}

Fix $e\in\mathcal E$. The proof has three steps. The estimator $\widehat T_e$ is identified with the weighted average $A_{e,n}$. The error $A_{e,n}-T_e$ is then written as a sum of four terms, by inserting the conditional mean of $A_{e,n}$ given the latent paths, the weighted average $B_{e,n}$ of the true labels, and the average $C_{e,n}$ of the true daily proportions. Each term is bounded separately, and the four bounds are combined by a union bound. The weights $W_{i,j}$ are those of Eq.~\eqref{supp:eq:v}. Write the fixed decision cell of $e$ as $D_e$:
\begin{align*}
D_e=\{x:\text{the fixed nearest-entity rule assigns }x\text{ to }e\}.
\end{align*}
The rule resolves overlaps and distance ties once, so $X_{i,j}\in D_e$ is equivalent to assignment to $e$. Then
\begin{align*}
\widehat T_e
&=\frac1n\sum_{i=1}^n\sum_{j=1}^{m_i}W_{i,j}\ind\{X_{i,j}\in D_e\},\\
&=\frac1n\sum_{i=1}^n\sum_{j:X_{i,j}\in D_e}W_{i,j}=A_{e,n}.
\end{align*}

For the $i$th day, we denote the actual proportion of time attributed to $e$ by $T_{e,i}$. By definition, $\E T_{e,i}=T_e$. Using $A=A_{e,n}$, $B=B_{e,n}$ and $C=C_{e,n}$ from above, we decompose the error into the following four terms:

\begin{align}\label{supp:eq:decomp}
A-T_e&=\underbrace{A-\E(A\mid S_1,\ldots,S_n)}_{I}\nonumber\\
&\quad+\underbrace{\E(A\mid S_1,\ldots,S_n)-B}_{II}\nonumber\\
&\quad+\underbrace{B-C}_{III}+\underbrace{C-T_e}_{IV}.
\end{align}

In Eq.~\eqref{supp:eq:decomp}, $B$ is the sampled time proportion without measurement error: each recorded timestamp is assigned its true entity label. Terms (I) to (IV) correspond to components (a) to (d) of Theorem~\ref{thm:1}. Term (I) is the centered fluctuation due to measurement error, conditional on all latent paths $S_1,\ldots,S_n$. It is bounded in probability by Chebyshev's inequality, using the conditional independence in \ref{supp:ass:noise}. Term (II) is the conditional assignment bias. It is bounded for every realization of the paths by the misclassification probabilities $\pi_{i,j}$. Term (III) is the time-discretization error. It is bounded for every realization of the paths by Lemma~\ref{supp:lem:cross}, using detectability \ref{supp:ass:detect}. Term (IV) is the variation of the daily proportions around their mean. It is bounded in probability by Chebyshev's inequality, using the IID condition \ref{supp:ass:iid}. Condition \ref{supp:ass:rate} is used only to convert the bound on Term (III) into a rate.

\textbf{Term (I)}: We show that $|I|\le a_n/\sqrt\eta$ with probability at least $1-\eta$. The variance of $A$ is computed conditionally on the latent paths, because observations recorded on the same day share a random path and are not independent unconditionally. Conditional on $S_1,\ldots,S_n$, the weights and true labels are fixed, and
\begin{align}\label{supp:eq:thm1-Var-term-I}
\Var(A\mid S_1,\ldots,S_n)=\frac1{n^2}\Var\left(\sum_{i,j}W_{i,j}Y_{i,j,e}\,\middle|\,S_1,\ldots,S_n\right).
\end{align}
Note that $X_{i,j}=X^{\mathrm{true}}_{i,j}+\varepsilon_{i,j}$. Conditional independence of these errors, together with a pointwise assignment rule, gives \begin{align}\label{supp:eq:thm1-Var-term-I-de}
\Var(A\mid S_1,\ldots,S_n)=\frac1{n^2}\sum_{i,j}W_{i,j}^2\Var(Y_{i,j,e}\mid S_1,\ldots,S_n).
\end{align}

Since $Y_{i,j,e}$ is binary, write $\varphi_{i,j}=\Pr\{X_{i,j}\in D_e\mid S_1,\ldots,S_n\}$. We have
\begin{align*}
\Var(Y_{i,j,e}\mid S_1,\ldots,S_n)=\varphi_{i,j}-\varphi_{i,j}^2=\varphi_{i,j}(1-\varphi_{i,j}),
\end{align*}
and, for the fixed true indicator $z_{i,j}=Z_{i,e}(t_{i,j})\in\{0,1\}$,
\begin{align*}
\varphi_{i,j}(1-\varphi_{i,j})\le\Pr\{Y_{i,j,e}\ne z_{i,j}\mid S_1,\ldots,S_n\}\le\pi_{i,j}.
\end{align*}

Recall that $\pi_{i,j}$ is the conditional probability of any incorrect entity assignment. A binary membership error for $e$ is a subset of this event, hence
\begin{align}\label{supp:eq:thm1-term-I-final}
\Var(A\mid S_1,\ldots,S_n)\le\frac1{n^2}\sum_{i,j}W_{i,j}^2\pi_{i,j}=a_n^2.
\end{align}
Chebyshev's inequality, applied conditionally, gives $\Pr\{|I|>a_n/\sqrt\eta\mid S_1,\ldots,S_n\}\le\eta$. Integrating over the paths yields the same bound unconditionally. If $a_n=0$, the conditional variance is zero and $I=0$ almost surely.

\textbf{Term (II)}: We show that $|II|\le b_n$ for every realization of the paths. The bias has a positive part, from observations incorrectly assigned to $e$, and a negative part, from observations of $e$ assigned to another entity. Each part is bounded by the misclassification probabilities. For entity $e$, the conditional expectation is
\begin{align*}
\E(A\mid S_1,\ldots,S_n)&=\frac1n\sum_{i,j}W_{i,j}\E(Y_{i,j,e}\mid S_1,\ldots,S_n),\\
&=\frac1n\sum_{i,j}W_{i,j}\varphi_{i,j}.
\end{align*}
We decompose the summation according to the true entity label:
\begin{align*}
\E(A\mid S_1,\ldots,S_n)&=\frac1n\sum_{i,j:z_{i,j}=1}W_{i,j}\varphi_{i,j}
+\frac1n\sum_{i,j:z_{i,j}=0}W_{i,j}\varphi_{i,j}.
\end{align*}
Hence the signed bias and its absolute bound are
\begin{align}\label{supp:eq:term2 in  thm1}
II&=\frac1n\sum_{i,j:z_{i,j}=0}W_{i,j}\varphi_{i,j}
-\frac1n\sum_{i,j:z_{i,j}=1}W_{i,j}(1-\varphi_{i,j}),\nonumber\\
|II|&\le\frac1n\sum_{i,j}W_{i,j}\Pr\{Y_{i,j,e}\ne z_{i,j}\mid S_1,\ldots,S_n\}
\le b_n.
\end{align}

\textbf{Term (III)}: We show that $|B-C|\le R_{e,n}$, where $B=n^{-1}\sum_{i,j}W_{i,j}z_{i,j}$ and $C=n^{-1}\sum_iT_{e,i}$. This proves Lemma~\ref{supp:lem:cross}. The argument places $B$ and $C$ between the same lower and upper sums, $\underline B$ and $\overline B$. These two sums differ only on the gaps across which the membership in $e$ changes, and their difference is $R_{e,n}$. This is the only step of the proof that uses detectability. Set $g_{i,j}=t_{i,j}-t_{i,j-1}$ for actual consecutive timestamps $2\le j\le m_i$, and define the endpoint contribution $c_i=t_{i,1}z_{i,1}+(1-t_{i,m_i})z_{i,m_i}$. Endpoint-completed weights give the exact identity and lower bound:
\begin{align}\label{supp:eq:sum of ti,supp:left}
B_i:=\sum_jW_{i,j}z_{i,j}
&=c_i+\sum_{j=2}^{m_i}g_{i,j}\frac{z_{i,j-1}+z_{i,j}}2,\nonumber\\
&\ge c_i+\sum_{j=2}^{m_i}g_{i,j}\min(z_{i,j-1},z_{i,j})=:\underline B_i.
\end{align}
Similarly, replacing the average of two binary indicators by their maximum gives the upper bound:
\begin{align}\label{supp:eq:sum of ti,supp:right}
B_i&=c_i+\sum_{j=2}^{m_i}g_{i,j}\frac{z_{i,j-1}+z_{i,j}}2,\nonumber\\
&\le c_i+\sum_{j=2}^{m_i}g_{i,j}\max(z_{i,j-1},z_{i,j})=:\overline B_i.
\end{align}
Combining Eq.~\eqref{supp:eq:sum of ti,supp:left} and Eq.~\eqref{supp:eq:sum of ti,supp:right} yields
\begin{align}\label{supp:eq:realtime-eq1}
\underline B:=\frac1n\sum_i\underline B_i\le B\le\frac1n\sum_i\overline B_i=:\overline B.
\end{align}
We now bound $T_{e,i}$. This is where the detectability assumption is used. Every true run of every label contains an observation, so the first and last true runs are represented in the first and last timestamps. The true indicator is therefore constant on the two endpoint intervals, whose exact integral is $c_i$. There can be no complete intervening run within an internal sampling gap. Thus at most one true label transition lies in each gap, and
\begin{align*}
g_{i,j}\min(z_{i,j-1},z_{i,j})
\le\int_{t_{i,j-1}}^{t_{i,j}}Z_{i,e}(t)\,dt
\le g_{i,j}\max(z_{i,j-1},z_{i,j}).
\end{align*}

Since endpoint membership follows the same right-continuous/left-limit convention, summing the gap integrals gives
\begin{align}\label{supp:eq:realtime-eq2-Tb}
T_{e,i}=c_i+\sum_{j=2}^{m_i}\int_{t_{i,j-1}}^{t_{i,j}}Z_{i,e}(t)\,dt,
\qquad \underline B_i\le T_{e,i}\le \overline B_i.
\end{align}
Averaging over days, we obtain
\begin{align}\label{supp:eq:realtime-eq2}
\underline B\le C=\frac1n\sum_iT_{e,i}\le\overline B.
\end{align}
Combining Eq.~\eqref{supp:eq:realtime-eq1} and Eq.~\eqref{supp:eq:realtime-eq2} leads to
\begin{align}\label{supp:eq:thm1-term(III)-before}
|B-C|&\le\overline B-\underline B,\nonumber\\
&=\frac1n\sum_i\sum_{j=2}^{m_i}g_{i,j}|z_{i,j}-z_{i,j-1}|.
\end{align}
Recall that the sampled-change set involves only actual consecutive timestamps:
\begin{align*}
\mathcal I_{e,n}=\{(i,j):2\le j\le m_i,\ z_{i,j}\ne z_{i,j-1}\}.
\end{align*}
Eq.~\eqref{supp:eq:thm1-term(III)-before} can therefore be expressed as
\begin{align}\label{supp:eq:term3 in thm1}
|III|=|B-C|\le\frac1n\sum_{(i,j)\in\mathcal I_{e,n}}g_{i,j}=R_{e,n}.
\end{align}
It remains to prove the other two assertions of Lemma~\ref{supp:lem:cross}. Each sampled membership change requires a true entry to or exit from $e$, and each visit contributes at most two such changes, so $\mathrm{card}(\mathcal I_{e,n})\le2V_e$. Endpoint visits need not contribute two. Consequently $R_{e,n}\le2\Delta_n V_e/n$, and the bounded-average-visits condition \ref{supp:ass:rate} then gives $R_{e,n}=O_p(\Delta_n)$. For the comparison of gaps and weights, every sampling gap, including either endpoint gap, contributes at least half its length to an adjacent midpoint weight. Interior weights are at most $\Delta_n$, and endpoint weights are at most $3\Delta_n/2$. It follows that $\Delta_n\le2W_{\max}\le3\Delta_n$.

\textbf{Term (IV)}: We show that $|IV|\le\sqrt{T_e(1-T_e)/(n\eta)}$ with probability at least $1-\eta$. This is the only step that uses the IID condition \ref{supp:ass:iid}. Since $0\le T_{e,i}\le1$, we have $\E T_{e,i}^2\le\E T_{e,i}=T_e$, and hence $\Var(T_{e,1})\le T_e(1-T_e)$. The IID assumption for daily paths and Chebyshev's inequality then give
\begin{align*}
\Var(C)=\frac1n\Var(T_{e,1})\le\frac{T_e(1-T_e)}{n},\qquad
\Pr\left\{|IV|>\sqrt{\frac{T_e(1-T_e)}{n\eta}}\right\}\le\eta.
\end{align*}
If $T_e(1-T_e)=0$, the variance is zero and $IV=0$ almost surely.

\textbf{Conclusion}: Taking absolute values in Eq.~\eqref{supp:eq:decomp} and applying a union bound to the two probability statements, for Terms (I) and (IV), we obtain with probability at least $1-2\eta$
\begin{align*}
|\widehat T_e-T_e|\le a_n/\sqrt\eta+b_n+R_{e,n}+\sqrt{T_e(1-T_e)/(n\eta)}.
\end{align*}
The union bound does not require the four terms to be independent. The rate in Eq.~\eqref{supp:eq:rate} follows from the conditional tail bound for Term (I), the pathwise bounds for Terms (II) and (III), and the stated deterministic rate envelopes.
\end{proof}

\begin{remark}[Where the two visit assumptions are used]\label{supp:rem:roles}
The two visit assumptions have different roles. Detectability \ref{supp:ass:detect} excludes periods in an entity that contain no observation. It gives the bound $|B_{e,n}-C_{e,n}|\le R_{e,n}$, in which only the gaps with a sampled change of membership appear. The bounded-average-visits condition \ref{supp:ass:rate} is used \emph{afterward}, and only to deduce $R_{e,n}=O_p(\Delta_n)$. In practical terms, denser GPS sampling should resolve a given amount of movement, and the number of genuine daily activities should not grow in proportion to the sampling frequency.

Detectability is not needed for the rate. For any label path with finitely many visits, $|B_{e,n}-C_{e,n}|\le2\Delta_nV_e/n$. To see this, note that the weight $W_{i,j}$ is the length of a cell around $t_{i,j}$ that extends halfway to each neighboring observation time, and to the day endpoint for the first and last observations. Within a cell, the true membership indicator can differ from its value at $t_{i,j}$ only beyond a visit boundary that lies between that point and $t_{i,j}$. The part of a cell on either side of $t_{i,j}$ has length at most $\Delta_n$, and each visit to $e$ has at most two boundaries. Summing over the at most $2V_e$ boundaries gives the bound. Detectability is therefore sufficient for the bound in terms of $R_{e,n}$, and it is not necessary for the rate.

No separate assumption on the largest sampling gap is needed. Condition \ref{supp:ass:rate} requires the maximum weight to tend to zero, and Lemma~\ref{supp:lem:cross} shows that the maximum gap then tends to zero as well.
\end{remark}

\begin{remark}[Bounds over all entities and explicit misclassification bounds]
The bound of Theorem~\ref{supp:thm:main} holds simultaneously for all entities, by a union bound, when the number of entities is fixed and finite. The constants then depend on the number of entities, and the result does not cover maps whose number of entities grows with the sample size.

Deterministic upper bounds on $\pi_{i,j}$, when available, may be substituted directly into $a_n$ and $b_n$. The marginal means of the $\pi_{i,j}$ may not be substituted in the same way without a further argument, because the bias bound holds path by path and uses the conditional probabilities.

An explicit bound on $\pi_{i,j}$ is available under Gaussian error. Let $d_{i,j}=\operatorname{dist}\bigl(S_i(t_{i,j}),D^c_{\Lambda_i(t_{i,j})}\bigr)$ be the distance from the true location to the complement of the decision cell of its own entity. Under conditional isotropic Gaussian error with common standard deviation $\sigma>0$,

\[
 \pi_{i,j}\le\Pr\{\|\varepsilon_{i,j}\|\ge d_{i,j}\mid S_i\}
 =\exp\{-d_{i,j}^2/(2\sigma^2)\}.
\]

The bound is small for true locations well inside a decision cell. It equals one at a decision boundary, where $d_{i,j}=0$, so it does not imply that the assignment bias vanishes uniformly. It applies to the fixed pointwise rule and the given entity system. The neighbor-consistency adjustment is treated in Section~\ref{supp:sec:scope}.
\end{remark}

\begin{remark}[Entity-specific measurement-error variances]\label{supp:rem:entity-variance}
The theorem, its proof and the estimator are unchanged under the entity-specific error model of the main text, and the common-variance bound above extends directly to it. The model is

\[
\varepsilon_{i,j}\mid S_i\sim \normal_2(\bfzero,\sigma_{\Lambda_i(t_{i,j})}^2I_2),
\]

with fixed positive entity-specific scales and conditional independence maintained. This allows spatially varying measurement quality (e.g., open sky versus urban canyons) while preserving isotropy within each entity. For the same pointwise assignment rule and boundary distance as above, put
\[
\pi^{G}_{i,j}=\exp\!\left\{-\frac{d_{i,j}^2}{2\sigma_{\Lambda_i(t_{i,j})}^2}\right\}.
\]

Then $\pi_{i,j}\le \pi^{G}_{i,j}$, and the noise and bias scales satisfy

\[
a_n\le\frac1n\sqrt{\sum_{i,j}W_{i,j}^2\pi^{G}_{i,j}},\qquad
b_n\le\frac1n\sum_{i,j}W_{i,j}\pi^{G}_{i,j}.
\]
Terms (I) and (II) of the proof use these conditional probabilities, and Terms (III) and (IV) are unchanged. The stated convergence rates continue to hold if the new noise and bias scales satisfy the same rate envelopes.

The bound shows how noise and geometry combine. For a fixed positive boundary distance, a larger error variance gives a larger bound, so locations in noisier entities or near decision boundaries can contribute more to the bounds on $a_n$ and $b_n$. Geometry also matters when the variances are equal, through the distances $d_{i,j}$. These statements concern the bounds. The actual misclassification probability need not be monotone for arbitrary entity geometry, and false-positive and false-negative contributions to the signed bias can cancel. If $\sigma_e\le\sigma_{\max}$ for every entity, substituting $\sigma_{\max}$ gives a conservative common envelope, which does not ensure that misclassification vanishes near boundaries. The simulations use a common noise scale within each setting, and no entity-specific GPS variances are estimated from the application data.
\end{remark}

\subsection{Observations evenly spaced in time}\label{supp:sec:regular}

This subsection proves Corollary~\ref{cor:even}, which specializes the bound to a device that records at a constant interval, with $m$ observations per day. In this design the contributions of the number of days $n$ and of the number of observations per day $m$ can be read directly from the bound. Let $t_{i,j}=j/(m+1)$, $m\ge2$, and set $S_{\pi,n}=\sum_{i,j}\pi_{i,j}$. The two endpoint weights are $3/[2(m+1)]$ and interior weights are $1/(m+1)$. Hence
\begin{equation}\label{supp:eq:regular-scales}
 a_n\le\frac{3\sqrt{S_{\pi,n}}}{2n(m+1)},\qquad
 b_n\le\frac{3S_{\pi,n}}{2n(m+1)},\qquad
 R_{e,n}\le\frac{2V_e}{n(m+1)}.
\end{equation}
Substituting these bounds into Eq.~\eqref{supp:eq:HP} gives a finite-sample bound that holds with the same probability. In particular, if $S_{\pi,n}=O_p(s_n)$ and the bounded-average-visits condition \ref{supp:ass:rate} holds,
\[
 |\widehat T_e-T_e|=O_p\left(
 \frac{\sqrt{s_n}}{nm}+\frac{s_n}{nm}+\frac1m+\frac1{\sqrt n}\right).
\]
If $\bar\pi_n=S_{\pi,n}/(nm)$ is used as a descriptive conditional average, the stochastic scale is proportional to $\sqrt{\bar\pi_n/(nm)}$, while the bias scale is proportional to $\bar\pi_n$.

\subsection{From time-use proportions to the level-$\gamma$ activity space}\label{supp:sec:set-recovery}

The activity space reported in the application is a set of entities, whereas Theorem~\ref{supp:thm:main} bounds the error of the time-use proportions. This subsection gives a sufficient condition under which the estimated level-$\gamma$ activity space equals the true one: the largest error in the proportions is smaller than $\rho_0/2$, $\rho_{+}/k$ and $\rho_{-}/(k-1)$, where the three margins $\rho_0$, $\rho_{+}$ and $\rho_{-}$ measure how clearly the set is separated from the remaining entities. The statement is deterministic. It applies to any finite collection of entities $J$, such as all entities, the polygons, or the road segments, and to any pair of nonnegative vectors $(p_e)_{e\in J}$ and $(\widehat p_e)_{e\in J}$ that each sum to one. In particular, it applies to the layer-normalized proportions of the main text and to their estimates.

Let $N$ be the number of entities in $J$, and let $p_{(1)}\ge p_{(2)}\ge\cdots\ge p_{(N)}$ denote the ordered proportions. For $0<\gamma<1$, put
\[
 k=\min\Bigl\{r:\ \sum_{j=1}^{r}p_{(j)}\ge\gamma\Bigr\}.
\]
The level-$\gamma$ activity space $\mathcal{AS}_\gamma$ of the main text consists of the $k$ entities with the largest proportions. Define the margins
\[
 \rho_0=p_{(k)}-p_{(k+1)},\qquad
 \rho_{+}=\sum_{j=1}^{k}p_{(j)}-\gamma,\qquad
 \rho_{-}=\gamma-\sum_{j=1}^{k-1}p_{(j)},
\]
with the conventions $\rho_0=\infty$ when $k=N$ and $\rho_{-}/(k-1)=\infty$ when $k=1$. By the definition of $k$, $\rho_{+}\ge0$ and $\rho_{-}>0$. The estimated set $\widehat{\mathcal{AS}}_\gamma$ ranks the entities by $\widehat p_e$ in descending order, with a fixed rule for ties, and selects them until their cumulative estimated mass first exceeds $\gamma$.

\begin{proposition}[Recovery of the level-$\gamma$ activity space]\label{supp:prop:set-recovery}
Let $\xi=\max_{e\in J}|\widehat p_e-p_e|$. If
\[
 \xi<\min\Bigl\{\frac{\rho_0}{2},\ \frac{\rho_{+}}{k},\ \frac{\rho_{-}}{k-1}\Bigr\},
\]
then $\widehat{\mathcal{AS}}_\gamma=\mathcal{AS}_\gamma$.
\end{proposition}

For $\gamma=1$, the two sets coincide if and only if $\{e:\widehat p_e>0\}=\{e:p_e>0\}$.

\begin{proof}
The condition requires $\rho_0>0$ and $\rho_{+}>0$, so $\mathcal{AS}_\gamma$ is uniquely defined. Every $e\in\mathcal{AS}_\gamma$ satisfies $\widehat p_e\ge p_{(k)}-\xi$, and every $e\notin\mathcal{AS}_\gamma$ satisfies $\widehat p_e\le p_{(k+1)}+\xi$. Since $2\xi<\rho_0$, each entity in $\mathcal{AS}_\gamma$ has a strictly larger estimated proportion than each entity outside it. Hence the $k$ entities with the largest estimated proportions are exactly the entities of $\mathcal{AS}_\gamma$, whatever the tie rule. Their cumulative estimated mass is at least $\sum_{j\le k}p_{(j)}-k\xi=\gamma+\rho_{+}-k\xi>\gamma$, so the selection stops after at most $k$ entities. For $r<k$, the first $r$ selected entities form a subset of $\mathcal{AS}_\gamma$ with $r$ elements. Their true mass is at most $\sum_{j\le r}p_{(j)}\le\sum_{j\le k-1}p_{(j)}=\gamma-\rho_{-}$, so their estimated mass is at most $\gamma-\rho_{-}+(k-1)\xi<\gamma$. The selection therefore does not stop before the $k$th entity, and the selected set is $\mathcal{AS}_\gamma$.
\end{proof}

The three margins have a direct interpretation. The margin $\rho_0$ separates the last entity included from the first entity excluded. The margins $\rho_{+}$ and $\rho_{-}$ measure how far the cumulative proportion lies from the coverage level on either side of the boundary of the set. When $\rho_{+}=0$, the cumulative proportion equals $\gamma$ exactly, and the ``at least'' convention of the definition and the strict-exceedance convention of the estimator can differ. When one of the margins is small, small changes in the estimated proportions move entities into or out of the estimated set. A probabilistic statement follows by bounding $\xi$, for example by applying Theorem~\ref{supp:thm:main} to each of the finitely many entities with a union bound, and Eq.~\eqref{supp:eq:ratio} for the normalization within a layer.

\clearpage
\section{Serial dependence between days}\label{supp:sec:dependence}
\setcounter{table}{0}\setcounter{figure}{0}

GPS studies record consecutive days, and the time use of a person on one day is likely to be related to the time use on the preceding days. This section shows that such dependence affects only the day-to-day term of Theorem~\ref{supp:thm:main}. Under covariance stationarity with summable autocovariances, that term remains of order $n^{-1/2}$, with the variance of a single day replaced by a sum of autocovariances. The estimator and the other three terms of the bound are unchanged.

The dependence considered here is serial dependence between the daily paths. It differs from two other phenomena. Dependence among the GPS observations of one day, which share a daily path, is already handled in Theorem~\ref{supp:thm:main} by conditioning on the paths. Differences between calendar or activity regimes, such as weekdays and weekends, concern the target and are discussed at the end of this section.

For serial dependence, replace \ref{supp:ass:iid} by covariance stationarity of $\{T_{e,i}\}$ with a common mean $T_e$ and
\[
 \kappa_e(k)=\Cov(T_{e,i},T_{e,i+k}),\qquad
 K_e:=\kappa_e(0)+2\sum_{k=1}^{\infty}|\kappa_e(k)|<\infty.
\]
Conditions \ref{supp:ass:noise}--\ref{supp:ass:rate} are unchanged. In a triangular asymptotic formulation, the relevant covariance sums and rate envelopes must be bounded uniformly.
\begin{proposition}[Dependent-day extension]\label{supp:prop:depend}
Under these conditions, Eq.~\eqref{supp:eq:HP} holds with its final term replaced by $\sqrt{K_e/(n\eta)}$. Consequently, the day-level error remains $O_p(n^{-1/2})$, and the other three bounds are unchanged.
\end{proposition}
\begin{proof}
Terms I and II use conditional independence of measurement errors and a pointwise probability inequality, respectively, and do not require independent latent paths. Term III is pathwise. Its bounded-average-visits assumption must still hold under the dependent law. For Term IV,
\begin{align*}
 \Var(C_{e,n})
 &=\frac1{n^2}\left[n\kappa_e(0)+2\sum_{k=1}^{n-1}(n-k)\kappa_e(k)\right],\\
 &\le\frac{\kappa_e(0)+2\sum_{k\ge1}|\kappa_e(k)|}{n}=\frac{K_e}{n}.
\end{align*}
Chebyshev gives the asserted replacement, and the same union-bound proof applies.
\end{proof}
For a fixed stationary law, absolute summability also implies
\[
 n\Var(C_{e,n})\longrightarrow
 \mathrm{LRV}_e:=\kappa_e(0)+2\sum_{k\ge1}\kappa_e(k).
\]
The variance of a single day is then replaced by a long-run variance. Positive cumulative autocovariance increases this variance and does not change the order $n^{-1/2}$. The estimator and the computed point estimate are the same with or without independence between days.

The extension has three limits. It gives a variance bound and a rate, and it does not give a central limit theorem, normal confidence intervals, or a consistent estimator of the long-run variance. It does not cover measurement errors that remain correlated \emph{after} conditioning on the paths, for which Term (I) acquires conditional covariance terms. Under long-range dependence or nonstationarity, the rate or the target can change.

Differences between regimes are handled through the target. For observed regimes $G_i$, such as weekdays and weekends, define $T_{e\mid g}=\E(T_{e,i}\mid G_i=g)$. A stable mixture has target $T_e=\sum_g\Pr\{G_i=g\}T_{e\mid g}$, which can be estimated by stratifying on the regime, as described in the main text. Stratification clarifies the target and does not remove serial dependence within a regime. The covariance conditions must hold for the sequence of days that is averaged, and when dates are missing the lag between two analysis days is not their calendar lag. The conditions of Proposition~\ref{supp:prop:depend} are sufficient conditions, and the 25 days of the application do not establish them.

\clearpage
\section{Sensitivity to the time weights}\label{supp:sec:sensitivity}
\setcounter{table}{0}\setcounter{figure}{0}

Theorem~\ref{supp:thm:main} is proved for the endpoint-completed midpoint weights $W_{i,j}$ of Eq.~\eqref{supp:eq:v}. The application uses a normalized variant of these weights, and the simulations use a cyclic variant. The variants differ only in how the unobserved time before the first record and after the last record of a day is allocated. This section establishes two results. The bound of Theorem~\ref{supp:thm:main} holds in the same form for any fixed division of each gap between its two neighboring observations, and it transfers to the two variants with one additional term, the mean endpoint mass, which is at most the largest gap $\Delta_n$ (Proposition~\ref{supp:prop:weights}). In the application, the choice among these time-based weights changes the polygon-based activity spaces very little and changes the ranking of road segments materially. The reason is that roads account for a small share of the time, so that a long endpoint gap can give a single record on a road a large weight. The last three subsections report these comparisons. Equal weights for all records define a different estimator, which estimates the frequency of observation and, under irregular sampling, need not estimate time use.

\subsection{Interpretation of the midpoint weights and other gap allocations}
The midpoint weights have a probabilistic interpretation. The weight $W_{i,j}$ is the expected time allocated to observation $j$ when the boundary between the time attributed to two consecutive observations is placed uniformly at random in the gap between them. To formalize this interpretation, condition on the observed timestamp vector $\mathbf{t}_i=(t_{i,1},\ldots,t_{i,m_i})$, with $m_i\ge2$. For $1\le j<m_i$, let $B_{i,j}\mid\mathbf{t}_i\sim{\sf Uniform}[t_{i,j},t_{i,j+1}]$ be an auxiliary time-allocation boundary, and set $B_{i,0}=0$ and $B_{i,m_i}=1$. The duration allocated to observation $j$ is $D_{i,j}=B_{i,j}-B_{i,j-1}$. For $1<j<m_i$, linearity of conditional expectation gives
\[
\begin{aligned}
\E(D_{i,j}\mid\mathbf{t}_i)
&=\E(B_{i,j}\mid\mathbf{t}_i)-\E(B_{i,j-1}\mid\mathbf{t}_i),\\
&=\frac{t_{i,j}+t_{i,j+1}}{2}-\frac{t_{i,j-1}+t_{i,j}}{2}
=\frac{t_{i,j+1}-t_{i,j-1}}{2}=W_{i,j}.
\end{aligned}
\]
At the endpoints, $\E(D_{i,1}\mid\mathbf{t}_i)=(t_{i,1}+t_{i,2})/2$ and $\E(D_{i,m_i}\mid\mathbf{t}_i)=1-(t_{i,m_i-1}+t_{i,m_i})/2$, recovering the same endpoint-completed weights $W_{i,j}$. Independence among the auxiliary boundaries is not needed for these identities. These boundaries model time allocation, not the participant's actual activity-transition times, and the observed timestamps need not be uniform. The estimator uses the deterministic expected durations, rather than sampled boundaries, so its weights and the baseline conditional proof are unchanged. Geometrically, these weights also equal temporal Voronoi-cell lengths, obtained by allocating each instant to its nearest observed timestamp with endpoint completion.

The equal split of each gap is a convention, and the order of the bound does not depend on it. Allocate a fraction $\lambda_{i,j}\in[0,1]$ of the gap $(t_{i,j},t_{i,j+1})$ to its left observation and the rest to its right observation, while keeping endpoint completion. Midpoint weights use $\lambda_{i,j}=1/2$. Left and right allocation use $1$ and $0$. For deterministic, time-design-based fractions, the conditional noise proof is unchanged with the new weights. Under detectability, constant-label gaps are integrated exactly, and the error on a changing-label gap remains bounded by its length. As a result, the bound on $R_{e,n}$ in Lemma~\ref{supp:lem:cross} holds for every such allocation. Their maximum weights are at most $2\Delta_n$, so the same temporal-resolution order holds. The result covers this explicit class of time-based weights. It does not cover arbitrary weights.

\subsection{Transfer to the implemented normalized weights}
The application uses $t_{i,0}=0$, $t_{i,m_i+1}=1$ and the normalized truncated midpoint weights
\[
 \begin{aligned}u_{i,j}&=(t_{i,j+1}-t_{i,j-1})/2,\quad
 \nu_i =\frac{t_{i,1}+1-t_{i,m_i}}2,\quad
 \\ \sum_j u_{i,j}&=1-\nu_i,\quad w^{\mathrm{imp}}_{i,j}=\frac{u_{i,j}}{1-\nu_i}.\end{aligned}
\]
Let $c_{i,j}$ be $t_{i,1}/2$ at the first observation, $(1-t_{i,m_i})/2$ at the last, and zero elsewhere. Then, writing $W_i$, $u_i$, $c_i$ and $w^{\mathrm{imp}}_i$ for the vectors of the corresponding daily weights, $W_i=u_i+c_i$, $\sum_jc_{i,j}=\nu_i$, and $w^{\mathrm{imp}}_i-W_i=\nu_i w^{\mathrm{imp}}_i-c_i$.
\begin{proposition}[Endpoint and general weight transfer]\label{supp:prop:weights}
For any assigned-label indicators $y_{i,j}\in\{0,1\}$,
\begin{equation}\label{supp:eq:weight-transfer}
 \left|\frac1n\sum_{i,j}(w^{\mathrm{imp}}_{i,j}-W_{i,j})y_{i,j}\right|
 \le\frac1n\sum_i \nu_i\le\Delta_n.
\end{equation}
For any other nonnegative daily weights $\widetilde W_i$ summing to one,
\begin{equation}\label{supp:eq:TV-transfer}
 \left|\frac1n\sum_{i,j}(\widetilde W_{i,j}-W_{i,j})y_{i,j}\right|
 \le\frac1{2n}\sum_{i,j}|\widetilde W_{i,j}-W_{i,j}|.
\end{equation}
\end{proposition}
\begin{proof}
Both $\nu_i\sum_jw^{\mathrm{imp}}_{i,j}y_{i,j}$ and $\sum_jc_{i,j}y_{i,j}$ lie in $[0,\nu_i]$, giving a difference bounded by $\nu_i$. Each endpoint gap is at most $\Delta_n$, proving Eq.~\eqref{supp:eq:weight-transfer}. For the second assertion, $\widetilde W_i-W_i$ has zero sum, so its positive and negative masses are both half its $\ell_1$ norm. The sum over any indicator subset is bounded by that mass. Averaging over days gives the bound.
\end{proof}
Eq.~\eqref{supp:eq:weight-transfer} transfers Theorem~\ref{supp:thm:main} to the weights used in the application. The bound of Eq.~\eqref{supp:eq:HP} holds for the implemented estimator with the additional term $n^{-1}\sum_i\nu_i$, the mean endpoint mass. The two estimators need not coincide in a finite sample, and the additional term bounds the difference between them. The temporal-resolution condition can also be stated with the implemented weights, because $\Delta_n\le2\max w^{\mathrm{imp}}_{i,j}$: each gap contributes at least half its length to an unnormalized adjacent weight, and normalization only increases that weight. A day with a single record ($m_i=1$) receives weight one on that record under either convention. Such days cannot occur eventually when the maximum weight tends to zero uniformly, and every day of the application has multiple records.

The simulation uses a different, cyclic endpoint convention:
$w^{\mathrm{cyc}}_{i,1}=(1+t_{i,2}-t_{i,m_i})/2$ and
$w^{\mathrm{cyc}}_{i,m_i}=(1+t_{i,1}-t_{i,m_i-1})/2$, with the same interior midpoint weights.
Relative to $W_i$, only the two endpoints differ, by opposite amounts
$(1-t_{i,m_i}-t_{i,1})/2$. Hence
$\frac12\sum_j|w^{\mathrm{cyc}}_{i,j}-W_{i,j}|=|1-t_{i,m_i}-t_{i,1}|/2\le \nu_i$,
so the general transfer bound also controls this convention. The simulation and
application conventions are stated separately. They are not assumed identical.

\subsection{Finite-sample comparison on the analysis sample}
In the application, the time-based weight conventions give similar average time-use proportions, and equal record weights do not. Table~\ref{supp:tab:weight-check} reports the changes relative to the endpoint-completed midpoint weights. The largest change in an average entity proportion is 0.7152 percentage points for the implemented weights and 0.1750 points for left or right allocation, against 11.3589 points for equal weights. The comparison uses all 7,218 records across the 25 days and holds the consistency-adjusted, individual-entity assignments fixed. The adjustment uses only same-day, inside-window neighbors and preserves outside labels. The table includes the outside label and applies no layer or inside-window renormalization, so that it isolates the choice of weights from a change of target. All entries are \emph{percentage points}. ``Pooled TV'' is half the $\ell_1$ difference of the averaged entity distributions. ``Mean daily TV'' averages that quantity across days. The next subsection repeats the comparison with the within-window and layer normalization of the application, and its values are not comparable with those of this full-day table.
\begin{table}[htbp]
\centering
\begin{tabular}{lrrr}\toprule
Weights & Max. entity change & Pooled TV & Mean daily TV \\ \midrule
midpoint & 0.0000 & 0.0000 & 0.0000 \\
implemented & 0.7152 & 2.3541 & 3.9073 \\
left & 0.1750 & 0.8764 & 2.4722 \\
right & 0.1750 & 0.8764 & 2.4722 \\
equal & 11.3589 & 16.3738 & 24.4600 \\
\bottomrule\end{tabular}
\caption{Changes in the full-day entity time-use proportions under alternative weights, in percentage points relative to the endpoint-completed midpoint weights, with the assignments held fixed.}\label{supp:tab:weight-check}
\end{table}
The agreement holds for averages over days and not for single days. For the implemented convention, the largest single-day entity change is $12.6720$ percentage points. The mean endpoint-mass bound of Eq.~\eqref{supp:eq:weight-transfer} is $7.0917$ percentage points, with maximum $20.5556$ percentage points, so the endpoint gaps are not negligible in these data. Section~\ref{supp:sec:long-endpoint-sensitivity} examines their effect.

Equal record weights define a different estimator, which estimates the frequency of observation. Under irregular sampling it need not estimate time use. For example, with $t_j=\sqrt{j/(m+1)}$ and a true entity occupied on $[0,1/2)$, equal weights converge to $1/4$ whereas the true time is $1/2$, although the mesh vanishes.

\subsection{Within-window and layer-specific weight sensitivity}
With the normalization used in the application, the choice of weights has little effect on the polygon profile and a large effect on the road profile. Keeping the consistency-adjusted aggregated assignments fixed, we recomputed the within-window profiles using alternative weights and the same daily-window then mean-layer normalization as the application. Relative to endpoint-completed midpoint weights, the implemented weights change the within-window joint distribution by 0.9510 percentage points in total variation. The polygon-conditional change is 0.4632 points and the road-conditional change is 11.6295 points. Maximum entity changes are 0.5809, 0.4590 and 6.7738 points, respectively. Left/right allocation changes the within-window joint profile by approximately 0.199 points, while the corresponding road-conditional changes are 2.145 and 2.032 points. The road profile is sensitive because roads account for a small share of the time, and normalizing within a layer of small mass amplifies differences. The choice of weights is therefore not negligible for the road-based activity space.

\subsection{Sensitivity to long endpoint gaps}\label{supp:sec:long-endpoint-sensitivity}

Long intervals before the first GPS record or after the last record can give a single endpoint observation a large time weight. This subsection shows that the allocation of these intervals materially affects the ranking of road segments and the estimated road-based activity spaces, and that it leaves the polygon-based activity spaces nearly unchanged. We compare nine allocation scenarios while holding the 7,218 records, 25 days, 6,832 within-window records, consistency-adjusted assignments, aggregated polygons and road segments fixed. Only the allocation of endpoint gaps changes. The midpoint allocation of intervals between actual observations is unchanged. As in the application, we normalize the weights over each full day, normalize each day's within-window profile, average the daily profiles, and normalize within the polygon and road layers. Days with zero road time remain in the average.

\paragraph{Allocation scenarios}
For $m_i\ge2$, let $g_{i,L}=t_{i,1}$ and $g_{i,R}=1-t_{i,m_i}$ be the two endpoint gaps. Write $u^{(0)}_{i,j}$ for the midpoint weight contributed only by intervals between actual observations:
\[
u^{(0)}_{i,j}=\begin{cases}
(t_{i,2}-t_{i,1})/2, & j=1,\\
(t_{i,j+1}-t_{i,j-1})/2, & 1<j<m_i,\\
(t_{i,m_i}-t_{i,m_i-1})/2, & j=m_i.
\end{cases}
\]
For a gap cap $h$, expressed as a fraction of a day, define
\[
\begin{aligned}
u^{(h)}_{i,j}&=u^{(0)}_{i,j}
 +\tfrac12\min(g_{i,L},h)\ind\{j=1\}
 +\tfrac12\min(g_{i,R},h)\ind\{j=m_i\},\\
w^{(h)}_{i,j}&=u^{(h)}_{i,j}/\sum_k u^{(h)}_{i,k}.
\end{aligned}
\]
The implemented convention corresponds to $h=\infty$. We consider caps of 30, 60, 120 and 240 minutes, converting minutes to fractions of a day. These caps act on the gap before its half-weight allocation: a 60-minute cap leaves at most 30 minutes of unnormalized endpoint weight. Setting $h=0$ removes endpoint extrapolation. Full endpoint completion instead adds $g_{i,L}$ and $g_{i,R}$, rather than half of each, to the first and last observations and recovers the theorem's weights $W_{i,j}$.

We also consider a 60-minute cap with redistribution: the removed half-gap weight is distributed across the day's observations in proportion to $u^{(0)}_{i,j}$, preserving the implemented total unnormalized weight. This scenario assumes that the removed endpoint time follows the allocation observed between the first and last records. A separate diagnostic caps only the initial gap on day 24 at 60 minutes. It measures the influence of that endpoint and is not a proposed rule for selectively treating one day.

For each scenario, the estimated activity space is formed by ranking entities in descending order of their mean time shares and selecting them until their cumulative mass first exceeds the requested coverage, with deterministic entity-ID tie-breaking.

\paragraph{Why day 24 matters}
The first record on day 24 follows a 457-minute unobserved interval, while the next record is only one minute later (Table~\ref{supp:tab:endpoint-weight-sensitivity} gives its weight under each scenario). This is not the longest such interval in the data. The 547-minute interval mentioned in the main text occurs on another day. Under the implemented convention, this first record receives 18.93\% of the full-day normalized weight and accounts for 94.82\% of the time assigned to its road segment on that day. That segment becomes the leading road when day 24 is included. Full endpoint completion increases the first record's weight to 31.77\%. A 60-minute cap reduces it to 3.02\%, and no extrapolation reduces it to 0.05\%. Its road-layer rank changes from first under the implemented weights to fourth with the 60-minute cap and seventh without extrapolation. A different road segment receives substantial endpoint weight on day 4, whose last observation precedes a 356-minute gap.

\paragraph{Weight of the first record on day 24}
Table~\ref{supp:tab:endpoint-weight-sensitivity} reports, for each of the nine scenarios, the normalized full-day weight received by the first record on day 24, the endpoint observation whose weight is most affected by the allocation rule.

\begin{table}[htbp]
\centering
\small
\begin{tabular}{lr}\toprule
Allocation & \shortstack{First weight\\(\% of day 24)}\\\midrule
Implemented & 18.93 \\
Full completion & 31.77 \\
30 min cap & 1.56 \\
60 min cap & 3.02 \\
120 min cap & 5.81 \\
240 min cap & 10.94 \\
No extrapolation & 0.05 \\
Redistribution, 60 min & 2.53 \\
Day 24 start only & 3.02 \\
\bottomrule\end{tabular}
\caption{Endpoint-allocation scenarios with fixed assignments. The weight column is the first record's normalized full-day weight on day 24 before window conditioning. ``Day 24 start only'' applies a 60-minute cap to that endpoint alone. All other caps apply to both endpoints on every day.}\label{supp:tab:endpoint-weight-sensitivity}
\end{table}

\paragraph{Changes in the estimated profiles and interpretation}
Endpoint allocation changes the estimated profiles. Relative to the implemented weights, full completion, the 60-minute cap and no extrapolation change the road distribution by 11.63, 20.36 and 26.63 percentage points in total variation, respectively, where total variation is half the $\ell_1$ distance between the normalized distributions. The corresponding polygon changes are 0.46, 0.43 and 0.69 points. For example, the 60-minute cap increases the size of the 95\% road-based activity-space estimate from 85 to 98 segments. Across all scenarios, the 90\% and 95\% polygon-based activity-space estimates are unchanged. At 99\%, full completion excludes one marginal polygon.

The caps are sensitivity scenarios and are not thresholds calibrated against true activity labels. Removing endpoint extrapolation summarizes the allocation between the first and last recorded observations. It changes the treatment of unobserved time, and it does not estimate the full-day target. Redistribution requires an additional assumption about that time. The analysis isolates endpoint allocation. The internal sampling gaps and the assignment uncertainty are the same in every scenario.

\clearpage
\section{Scope of the theorem in the application}\label{supp:sec:scope}
\setcounter{table}{0}\setcounter{figure}{0}

Theorem~\ref{supp:thm:main} is proved for a fixed map, a pointwise assignment of each observation, the weights $W_{i,j}$, and full-day proportions. The application departs from this setting in four ways. It adjusts the assigned labels by neighbor consistency, it uses normalized weights, it normalizes time within the observation window and within the polygon and road layers, and it constructs the map from the GPS records of the participant. This section states, for each departure, what carries over from the theorem and what does not. The weights are treated in Section~\ref{supp:sec:sensitivity}. The label adjustment adds a term that is computed from the data and equals 1.8 percentage points in the application. Normalization after averaging over days is covered by a ratio bound, whereas normalization of each day before averaging defines a different target and needs a further condition. The theorem gives no guarantee for a map selected from the same records.

\subsection{Neighbor-consistency adjustment}
The neighbor-consistency adjustment changes the assigned label of an observation according to the labels of its neighbors. The adjusted labels are therefore dependent even when the raw measurement errors are conditionally independent, and the conditional independence argument of Theorem~\ref{supp:thm:main} applies only to the basic pointwise assignment. The adjusted estimator is nevertheless within a computable distance of the unadjusted one. For adjusted labels $\widetilde\Lambda_{i,j}$ and any common nonnegative weights $w_i$ summing to one,
\begin{equation}\label{supp:eq:adjust}
 |\widehat T_e^{\mathrm{adj},w}-\widehat T_e^{\mathrm{raw},w}|
 \le H_n^w:=\frac1n\sum_{i,j}w_{i,j}
          \ind\{\widetilde\Lambda_{i,j}\ne \widehat\Lambda_{i,j}\}.
\end{equation}
The inequality holds because the difference of the two entity indicators is at most the indicator of a changed label. Combining Eq.~\eqref{supp:eq:HP}, Eq.~\eqref{supp:eq:weight-transfer}, and Eq.~\eqref{supp:eq:adjust} gives a bound for the adjusted normalized-weight estimator, with the additional terms $n^{-1}\sum_i \nu_i +H_n^w$. The rate of Theorem~\ref{supp:thm:main} can be claimed for the adjusted estimator when $H_n^w$ is of that order, or when a separate argument handles the dependence that the adjustment introduces. The bound does not show that the adjustment improves accuracy.

In the analysis sample, the adjustment on individual entities changes 181 labels, and $H_n^w=0.0180027$ for the implemented weights. No averaged entity proportion therefore changes by more than $1.8003$ percentage points. This figure bounds the change caused by the adjustment and is not a measured error. The sequential update used in the application can propagate dependence along a day, and no fixed dependency radius is assumed here.

\subsection{Outside time and normalization}
The application normalizes time use in two ways, and the theorem relates differently to each. The polygon and road proportions are normalized after averaging over days. This is a ratio of two estimated means, and it is covered by the bound in Eq.~\eqref{supp:eq:ratio} below. The within-window shares are normalized on each day before averaging. This defines a different target and requires an additional condition on the daily denominators.

Both normalizations presuppose a rule for time spent outside the map. To account for the full day, include a distinct outside label, with an explicit rule for the true label and for the observed label. The categorical argument of Theorem~\ref{supp:thm:main} then applies, provided that its assumptions hold and that outside time is treated as a category of the distribution. A point outside the PN support is not necessarily outside the selected rectangular window, and the rule must state which of the two defines the outside label. The baseline theorem assumes that the latent path lies in the PN support. The within-window analysis of the application states its outside-time and conditioning conventions explicitly.

For an entity subset $J$ (inside a window, polygons, or roads), define $T_J=\sum_{e\in J}T_e>0$ and $T^J_e=T_e/T_J$. If $\widehat T_J=\sum_{e\in J}\widehat T_e\ge T_J/2$, then, since $T_e\le T_J$,
\begin{equation}\label{supp:eq:ratio}
 \left|\frac{\widehat T_e}{\widehat T_J}-\frac{T_e}{T_J}\right|
 \le\frac{2}{T_J}\bigl(|\widehat T_e-T_e|+|\widehat T_J-T_J|\bigr).
\end{equation}
This follows by adding and subtracting $T_e/\widehat T_J$. For a fixed finite number of entities, if the numerator estimates are consistent and $T_J$ is bounded away from zero, the event $\widehat T_J\ge T_J/2$ holds with probability tending to one. The normalized estimate then inherits the rates of the numerator and the denominator.

Normalizing \emph{each day before averaging} instead targets, when defined,
$\E(T_{e,i}/Q_i)$, where $Q_i=\sum_{e\in J}T_{e,i}$, rather than $\E T_{e,i}/\E Q_i$. These targets generally differ. A bound for this target needs control of the daily denominators (for example $Q_i\ge\underline{Q}>0$ and estimated denominators at least $\underline{Q}/2$), followed by an averaging argument for the daily ratios. Theorem~\ref{supp:thm:main} alone covers neither normalization: the first needs Eq.~\eqref{supp:eq:ratio}, and the second needs the condition on the daily denominators. A day with zero within-window time needs an explicit eligibility rule, because deleting it changes the target population.

\subsection{Data-derived maps and other analyses}
The theorem assumes a map and an assignment rule that are fixed in advance, or constructed independently of the measurement errors to which the conditional argument is applied. The application does not satisfy this assumption, because its PN map and its bounding window were selected using the same GPS records. Conditioning on the selected map does not resolve the difficulty, since the selection can make the errors dependent. The results of the application are therefore conditional on the chosen map, and the theorem provides no post-selection guarantee for them. Such a guarantee would require a separate argument about the selection.

Theorem~\ref{supp:thm:main} concerns the time-use proportions only. It does not establish the correctness of the cluster memberships or of the classification of visits, and it gives no privacy guarantee for the display. These are examined, with their own limits, in Section~\ref{supp:sec:application-comparisons}.

\end{document}